\documentclass[prl,aps,twocolumn,reprint,nofootinbib,superscriptaddress,floatfix,
               nofootinbib,amsmath,amssymb]{revtex4-2}

\usepackage{amsmath}
\usepackage{amssymb}
\usepackage{mathtools}
\usepackage{mathrsfs}
\usepackage{bm}
\usepackage{dsfont}            
\usepackage{bbm}               
\usepackage{braket}
\renewcommand{\ket}{\rangle}   

\usepackage{empheq}
\allowdisplaybreaks[4]

\usepackage{array}
\usepackage{dcolumn}
\usepackage{hhline}
\usepackage{blkarray}
\usepackage{multirow}
\usepackage{longtable}

\usepackage[dvipsnames]{xcolor} 
\usepackage{graphicx}
\usepackage{tikz}
\usetikzlibrary{decorations.pathmorphing}
\usepackage{tcolorbox}

\usepackage{textcomp}
\usepackage{comment}
\usepackage[normalem]{ulem}
\usepackage{lineno}
\usepackage{lipsum}

\usepackage{algorithm}
\usepackage{algpseudocode}

\usepackage{url}
\usepackage{hyperref}
\hypersetup{
  colorlinks=true,
  linkcolor=blue,
  citecolor=blue,
  urlcolor=blue
}

\newcommand{\prlsec}[1]{\emph{\textcolor{blue}{#1}} ---}

\newcommand{\lp}[1]{\left#1}
\newcommand{\rp}[1]{\right#1}
\let\originalmiddle=\middle
\def\middle#1{\mathrel{}\originalmiddle#1\mathrel{}}

\newcommand{\diagramcenter}[1]{%
  \begin{tikzpicture}[baseline={(current bounding box.center)}]
    #1
  \end{tikzpicture}%
}
\newcommand{\diagrambase}[1]{%
  \begin{tikzpicture}[baseline={(base)}]
    \coordinate (base) at (0,0);
    #1
  \end{tikzpicture}%
}
\newcommand{\drawcylinder}[1]{
    \draw[thick] (0,2*#1) ellipse [x radius=#1, y radius=0.25*#1];
    \draw[thick] (1*#1,-2*#1) arc [x radius=#1, y radius=0.25*#1, start angle=0, end angle=-180];
    \draw[thick, dashed] (1*#1,-2*#1) arc[x radius=#1, y radius=0.25*#1, start angle=0, end angle=180];
    \draw[thick] (1*#1,2*#1) -- (1*#1,-2*#1);
    \draw[thick] (-1*#1,2*#1) -- (-1*#1,-2*#1);
}

\begin{document}

\title{Sequential circuits for topological defect line junctions}

\author{Kane Fanning}
\affiliation{Center for Quantum Phenomena, Department of Physics, New York University, 726 Broadway, New York, New York 10003, USA}

\author{Fei Yan}
\affiliation{Condensed Matter Physics and Materials Science Division,
Brookhaven National Laboratory, Upton, NY 11973, USA}

\author{Aditi Mitra}
\affiliation{Center for Quantum Phenomena, Department of Physics, New York University, 726 Broadway, New York, New York 10003, USA}

\date{\today}

\begin{abstract}
  Junctions of topological defect lines carry information beyond the fusion rules, since they are sensitive to the $F$-symbols of the underlying fusion category. For the Ising category on a qubit chain, we construct sequential circuits for all defect junctions and show that they depend explicitly on the junction handedness and resolution. We identify correlation functions that detect the handedness and resolution dynamically, thereby directly probing the $F$-symbols. The results require neither integrability nor proximity to a ground state, and are accessible on programmable quantum devices.
\end{abstract}

\maketitle

{\bf Introduction:} Generalized symmetries \cite{Gaiotto2015}, in particular symmetries described by fusion categories rather than groups \cite{Bhardwaj2018,Chang2019,Thorngren2019,Thorngren2021}, have reshaped our understanding of phases of matter. These symmetries and their anomalies constrain allowed gapped phases \cite{Thorngren2019,Seiberg2024}, and control the transitions and renormalization-group flows between phases \cite{Chang2019}. For reviews, see \cite{McGreevy2023,Shao2023,SchaferNameki2023,Bhardwaj2023,Cordova2022,Brennan2023,Luo2023}. A ubiquitous example is the Ising fusion category, a $\mathbb{Z}_2$ Tambara--Yamagami category \cite{Tambara1998}, which describes topological defect lines in $1+1$D conformal field theories \cite{Petkova2001,Frohlich2004,Frohlich2007}, admits braided refinements in $2+1$D \cite{Kitaev2006,Drinfeld2010,Rowell2009,Etingof2015}, and has analogues in the duality defects of $3+1$D gauge theories \cite{Kaidi2022,Choi2022}.

A fusion category is specified, up to gauge transformations, by its fusion rules and its $F$-symbols, with the $F$-symbols carrying physical information that the fusion rules alone do not. First, the $F$-symbols encode the 't Hooft anomaly \cite{tHooft1980,Else2014}. Already for $\mathbb{Z}_2$, the spin flip of the Ising chain and the edge symmetry of the Levin--Gu symmetry-protected topological phase \cite{LevinGu2012} share the same fusion rule and differ only in the sign of the $F$-symbol, where the sign encodes the anomaly, which forbids a symmetric, non-degenerate gapped edge.
Second, for non-invertible symmetries the $F$-symbols determine which gapped phases are allowed \cite{Thorngren2019}. For example, $\mathrm{Rep}(D_8)$, $\mathrm{Rep}(Q_8)$ and $\mathrm{Rep}(H_8)$ share the same fusion rules \cite{Tambara1998} yet admit different symmetric gapped phases \cite{Thorngren2019,Seifnashri2024}. Third, the $F$-symbols constrain the spin-selection rules in defect-twisted Hilbert spaces \cite{Chang2019}. For the Kramers--Wannier defect $\sigma$, for example, the allowed spins depend on its Frobenius--Schur indicator, which distinguishes the Ising category from the $SU(2)_2$-type category with identical fusion rules \cite{Kitaev2006,Shimizu2011}. Finally, the $F$-symbols relate the amplitudes for locally reconnecting defect lines and, together with the braiding data, determine the logical gates of topological quantum computation \cite{Nayak2008}. In all of these settings, the relevant data are contained in the $F$-symbols rather than in the fusion rules.

In anyonic chains \cite{Pasquier1987,Feiguin2007,Trebst2008a,Trebst2008b,Gils2013,Buican2017} and height models \cite{Aasen2016,Aasen2020}, the $F$-symbols enter the construction of the Hilbert space and the Hamiltonian. These Hilbert spaces, however, are constrained as they are spanned by fusion paths rather than by local degrees of freedom, and lack a tensor-product structure. A tensor-product Hilbert space is what describes physical spin and qubit systems, including programmable quantum processors, and it is there that non-invertible symmetries acquire their characteristic lattice features, such as mixing with lattice translations and Lieb--Schultz--Mattis-type constraints \cite{Seiberg2023, Seiberg2024}. Realizations on tensor-product qubit Hilbert spaces \cite{Seiberg2023,Chen2024,Seiberg2024,Fechisin2023,Seifnashri2024,Gorantla2025} have so far concerned symmetry operators acting on the whole chain, studied one at a time or through their mutual fusion, largely in the context of ground states and low-energy properties (see however \cite{Tan22,Mitra23,Fei25}). Their algebra is governed by the fusion rules, dressed by lattice translations, and the $F$-symbols do not appear in it directly. Configurations in which several defect lines meet at junctions have not been realized on a tensor-product Hilbert space.

Here we show that the $F$-symbols become directly observable in the quantum dynamics of lattice models when several defect lines meet at junctions. A four-valent junction can be resolved into two trivalent junctions joined by an intermediate defect line, whose simple-object label $\epsilon$ specifies the fusion channel:
\begin{equation}
     \begin{tikzpicture}
        \def\myrad{0.3}
        \def\rad{0.4}
        \def\sa{7*\rad}
        \def\sb{14*\rad}
        \draw[very thick, dashed, gray] (0,0) circle (\myrad cm);
        \draw[very thick] (0,\myrad) -- (0,2*\rad);
        \draw[very thick] (0,-\myrad) -- (0,-2*\rad);
        \draw[very thick] (-2.25*\rad,0) -- (-\myrad,0);
        \draw[very thick] (\myrad,0) -- (2.25*\rad,0);

        \node at (3.5*\rad,0) {$\rightarrow$};

        \draw[very thick] (\sa+0.1,2*\rad) .. controls (\sa+0.1,0.1) .. (\sa+2*\rad,0.1) node[pos=0.5, name=ur] {};
        \draw[very thick] (\sa-0.1,-2*\rad) .. controls (\sa-0.1,-0.1) .. (\sa-2*\rad,-0.1) node[pos=0.5, name=ll] {};
        \draw[very thick] (ur.center) -- (ll.center) node[pos=0.25, left] {$\epsilon$};

        \node at (\sa*0.5 + \sb*0.5, 0) {or};

        \draw[very thick] (\sb-0.1,2*\rad) .. controls (\sb-0.1,0.1) .. (\sb-2*\rad,0.1) node[pos=0.5, name=ul] {};
        \draw[very thick] (\sb+0.1,-2*\rad) .. controls (\sb+0.1,-0.1) .. (\sb+2*\rad,-0.1) node[pos=0.5, name=lr] {};
        \draw[very thick] (ul.center) -- (lr.center) node[pos=0.25, right] {$\epsilon$};
    \end{tikzpicture}\label{eq:scheme}.
\end{equation}
The $F$-symbols relate the different resolutions shown on the right, which we refer to respectively as right- (RH) and left-handed (LH). Taking the Ising fusion category as an example, we construct sequential circuits on a qubit chain that realize these junctions and their resolutions, and reproduce all the $F$-symbols of the category. In the duality-twisted sector, i.e., with a $\sigma$ defect inserted, these circuits are unitary, so they can be inserted directly into quantum dynamics. We identify correlation functions that detect both the fusion channel $\epsilon$ and the handedness of the junction, and show that the $F$-symbols appear in their dynamics even at infinite temperature, thus far from the ground state. Our results do not rely on integrability or self-duality. They apply equally to Hamiltonians and Floquet unitaries whose local operators are projectors onto fusion channels of the Ising category with arbitrary coefficients \cite{Fei25}, thus generic choices are non-integrable.

{\bf Ising fusion category:} The Ising fusion category has three simple objects, $1$, $\psi$ and $\sigma$, with fusion rules $\psi\times\psi=1$, $\psi\times\sigma=\sigma\times\psi=\sigma$, and $\sigma\times\sigma=1+\psi$. Here $\psi$ is the invertible spin-flip symmetry, and $\sigma$ is the Kramers--Wannier duality operator \cite{Kramers1941}, which annihilates spin-flip-odd states in the untwisted sector and is therefore non-invertible. The fusion rules alone do not fix the category. In particular, the pentagon equation admits two inequivalent sets of $F$-symbols, distinguished by the Frobenius--Schur indicator $\kappa=\pm1$ of $\sigma$ \cite{Kitaev2006,Bonderson2007,Ng2007,Shimizu2011}. In the Tambara--Yamagami gauge, with rows and columns labeled by the intermediate channel $(1,\psi)$,
\begin{equation}
F^{\sigma\sigma\sigma}_{\sigma}=\frac{\kappa}{\sqrt{2}}\begin{pmatrix}1&1\\1&-1\end{pmatrix},\qquad \kappa=\pm1. \label{eq:Fm1}
\end{equation}
The Ising category has $\kappa=+1$, while $\kappa=-1$ gives the fusion category underlying $SU(2)_2$. In this paper, we work exclusively with $\kappa=+1$. The only additional non-trivial $F$-symbols in this gauge are
\begin{equation}
F^{\sigma\psi\sigma}_{\psi}=F^{\psi\sigma\psi}_{\sigma}=-1, \label{eq:Fm2}
\end{equation}
and both \eqref{eq:Fm1} and \eqref{eq:Fm2} are probed by the defect junction operators constructed below.

{\bf Anyon chain and tensor-product Hilbert spaces:} 
We start with an anyon chain with periodic boundary conditions, with $L$ qubits on the odd links, labeled by $h_{2i-1}\in\{0,1\}$ for $i=1,\ldots,L$, where $0$ and $1$ correspond to the simple objects $1$ and $\psi$, while the even links carry the fixed label $\sigma$. Sums of labels are taken mod 2 throughout. Topological defect junctions correspond to the configuration with one simple object ($a\in\{1,\psi,\sigma\}$) in the time-like direction creating a twisted Hilbert space $\mathcal{H}_{a}^{b}$, and another simple object along the space-like direction. We choose to 
introduce the twist between qubits $h_{2r-1}$ and $h_{2r+1}$, i.e., on
an even or $\sigma$ link of the untwisted Hilbert space. A state in $\mathcal{H}_\sigma^b$, for example, is
\begin{equation}
    |\phi\ket^b_{\sigma} =
    \diagrambase
    {
        \def\x{10mm}
        \def\y{7.5mm}
        \draw[very thick, dotted] (-0.25*\x,0) -- (0*\x, 0);
        \draw[very thick] (0*\x,0) -- (1*\x,0) node[midway, above] {$\sigma$};
        \draw[very thick] (1*\x,0) -- (1*\x,1*\y);
        \draw[very thick] (1*\x,0) -- (2*\x,0) node[midway, above] {$h_{2r-1}$};
        \draw[very thick] (2*\x,0) -- (2*\x,1*\y);
        \draw[very thick] (2*\x,0) -- (3*\x,0) node[midway, above] {$\sigma$};
        \draw[very thick] (3*\x,0) -- (4*\x,0) node[midway, above] {$h_{2r+1}$};
        \draw[very thick] (4*\x,0) -- (4*\x,1*\y);
        \draw[very thick] (4*\x,0) -- (5*\x,0) node[midway, above] {$\sigma$};
        \draw[very thick, dotted] (5*\x,0) -- (5.25*\x,0);
        \draw[very thick, blue] (3*\x,0) -- (3*\x,-1*\y) node[midway, left] {$\sigma$};
    } \, \, .
    \label{eq:ph-sigmab}
\end{equation}
The space-like defects corresponding to simple objects $1,\psi,\sigma$ in a $a$-twisted Hilbert space are denoted by $\mathbbm{1}_a,\psi_{a}, \sigma_{a}$ respectively. The dual Hilbert space, in which the qubits sit on the even links and the odd links carry $\sigma$, is denoted by $\mathcal{H}_{a}^d$. A state in $\mathcal{H}_{\sigma}^d$, obtained from acting on a state in $\mathcal{H}_{\sigma}^b$ by $\sigma_\sigma$ is
\begin{equation}
    |\phi\ket^d_{\sigma} =
    \diagrambase
    {
        \def\x{10mm}
        \def\y{7.5mm}
        \draw[very thick, dotted] (-0.25*\x,0) -- (0*\x, 0);
        \draw[very thick] (0*\x,0) -- (1*\x,0) node[midway, above] {$h_{2r-2}$};
        \draw[very thick] (1*\x,0) -- (1*\x,1*\y);
        \draw[very thick] (1*\x,0) -- (2*\x,0) node[midway, above] {$\sigma$};
        \draw[very thick] (2*\x,0) -- (2*\x,1*\y);
        \draw[very thick] (2*\x,0) -- (3*\x,0) node[midway, above] {$h_{2r}$};
        \draw[very thick] (3*\x,0) -- (4*\x,0) node[midway, above] {$\sigma$};
        \draw[very thick] (4*\x,0) -- (4*\x,1*\y);
        \draw[very thick] (4*\x,0) -- (5*\x,0) node[midway, above] {$h_{2r+2}$};
        \draw[very thick, dotted] (5*\x,0) -- (5.25*\x,0);
        \draw[very thick, blue] (3*\x,0) -- (3*\x,-1*\y) node[midway, left] {$\sigma$};
    } \, \, .
    \label{eq:phi-sigmad}
\end{equation}
Our approach is to employ  the anyon chain formalism to determine the matrix elements of the operators and junctions, and then construct the corresponding circuits in the tensor-product Hilbert space which reproduce these matrix elements, where states in the tensor-product Hilbert space are $|h_1,h_2,\ldots,h_L\rangle_{\text{TP}}$, with $h_i\in\{0,1\}$ and $Z_j|h_1,\ldots,h_L\rangle_{\text{TP}}=(-1)^{h_j}|h_1,\ldots,h_L\rangle_{\text{TP}}$. A translation operator will be needed to establish the map between the anyon chain and the tensor-product Hilbert space due to the toggling between the base and the dual Hilbert space each time a duality operator $\sigma_a$ is applied. The non-trivial junctions appear in the duality-twisted Hilbert space and in what follows we focus on this case. The results for junctions in all three twisted sectors are presented in \cite{SM} for completeness, with the results for the trivial junctions agreeing with previous studies \cite{Seiberg2024}.

{\bf Defect junctions in the anyon chain:} Since $\sigma\times\sigma=1+\psi$, the intermediate line of a resolved $\sigma\text{-}\sigma$ junction carries the label $\epsilon\in\{0,1\}$, with $\epsilon=0$ for the identity and $\epsilon=1$ for the spin flip $\psi$. A $\sigma\text{-}\sigma$ junction can thus be of four kinds: left-handed ($\mathsf{LH}$) or right-handed ($\mathsf{RH}$), each with $\epsilon=0$ or $1$, with labels such as $1+\epsilon$ understood as mod 2.
An example of a $\mathsf{LH}$ $\sigma\text{-}\sigma$ junction formed out of a space-like and a time-like duality defect acting on a state $|\phi\ket_\sigma^b$ in $\mathcal{H}^b_{\sigma}$, and giving rise to a linear combination of states in $\mathcal{H}^d_{\sigma}$ is illustrated below:
\begin{align}
&\sigma_{\sigma,\mathsf{LH},\epsilon}^b|\phi\ket_\sigma^b =
    \diagrambase
    {
        \def\x{10.5mm}
        \def\y{7.5mm}
        \draw[very thick, dotted] (-0.25*\x,0) -- (0*\x, 0);
        \draw[very thick] (0*\x,0) -- (1*\x,0) node[midway, above] {$\sigma$};
        \draw[very thick] (1*\x,0) -- (1*\x,1*\y);
        \draw[very thick] (1*\x,0) -- (2*\x,0) node[midway, above] {$h_{2r-1}$};
        \draw[very thick] (2*\x,0) -- (2*\x,1*\y);
        \draw[very thick] (2*\x,0) -- (3*\x,0) node[midway, above] {$\sigma$};
        \draw[very thick] (3*\x,0) -- (4*\x,0) node[midway, above] {$h_{2r+1}$};
        \draw[very thick] (4*\x,0) -- (4*\x,1*\y);
        \draw[very thick] (4*\x,0) -- (5*\x,0) node[midway, above] {$\sigma$};
        \draw[very thick, dotted] (5*\x,0) -- (5.25*\x,0);
        \draw[very thick, blue] (3*\x,0) -- (3*\x,-0.5*\y);
        \draw[very thick, brown] (3*\x,-0.5*\y) -- (3*\x,-1*\y) node[midway, right] {$\epsilon$};
        \draw[very thick, blue] (3*\x,-1*\y) -- (3*\x,-1.5*\y) node[near end, right] {$\sigma$};
        \draw[very thick, blue] (3*\x,-1*\y) -- (5*\x,-1*\y) node[midway, below] {$\sigma$};
        \draw[very thick, dotted, blue] (5*\x,-1*\y) -- (5.25*\x,-1*\y);
        \draw[very thick, blue] (0*\x,-0.5*\y) -- (3*\x,-0.5*\y) node[midway, below] {$\sigma$};
        \draw[very thick, dotted, blue] (-0.25*\x,-0.5*\y) -- (0*\x,-0.5*\y);
    } \nonumber\\[0.5em]
&= \sum_{\substack{h_\text{even}; \\ h_{2r}=\epsilon+h_{2r+1}}}
   (-1)^{\sum_{j\neq r} h_{2j}(h_{2j-1} + h_{2j+1})+h_{2r-1}(\epsilon+h_{2r+1})} \nonumber \\
&\quad\times\frac{1}{\sqrt{2}^{L-1}}
    \diagrambase
    {
        \def\x{10.5mm}
        \def\y{7.5mm}
        \draw[very thick, dotted] (-0.25*\x,0) -- (0*\x, 0);
        \draw[very thick] (0*\x,0) -- (1*\x,0) node[midway, above] {$h_{2r-2}$};
        \draw[very thick] (1*\x,0) -- (1*\x,1*\y);
        \draw[very thick] (1*\x,0) -- (2*\x,0) node[midway, above] {$\sigma$};
        \draw[very thick] (2*\x,0) -- (2*\x,1*\y);
        \draw[very thick] (2*\x,0) -- (3*\x,0) node[midway, above, xshift=1.5mm] {\scriptsize $\epsilon+h_{2r+1}$};
        \draw[very thick] (3*\x,0) -- (4*\x,0) node[midway, above] {$\sigma$};
        \draw[very thick] (4*\x,0) -- (4*\x,1*\y);
        \draw[very thick] (4*\x,0) -- (5*\x,0) node[midway, above] {$h_{2r+2}$};
        \draw[very thick, dotted] (5*\x,0) -- (5.25*\x,0);
        \draw[very thick, blue] (3*\x,0) -- (3*\x,-1*\y) node[midway, left] {$\sigma$};
    }
\end{align}
The fusion of two $\sigma$ operators involves two successive $\sigma\text{-}\sigma$ junctions, resulting in 16 different possibilities \cite{SM}. As an example, two left-handed $\epsilon=1$ junctions in succession give
\begin{align}
\diagramcenter{\begin{scope}[scale=0.55]
    \def\l{10mm}
    \drawcylinder{\l}
    \draw[thick, dashed, gray!50] (-\l,\l) .. controls (0,\l) and (0,0.5*\l) .. (\l,0.5*\l);
    \draw[thick, dashed, gray!50] (-\l,-0.5*\l) .. controls (0,-0.5*\l) and (0,-\l) .. (\l,-\l);
    \draw[thick] (0,1.75*\l) .. controls (0,1*\l) .. (-1*\l,1*\l) coordinate[pos=0.5] (A);
    \draw[thick] (\l,0.5*\l) .. controls (0,0.5*\l) .. (0,0) coordinate[pos=0.5] (B) .. controls (0,-0.5*\l) .. (-\l,-0.5*\l) coordinate[pos=0.5] (C);
    \draw[thick] (\l,-\l) .. controls (0,-\l) .. (0,-2.25*\l) coordinate[pos=0.5] (D);
    \draw[thick, decorate, decoration={snake,segment length=4pt,amplitude=1.5pt}] (A) -- (B);
    \draw[thick, decorate, decoration={snake,segment length=4pt,amplitude=1.5pt}] (C) -- (D);
\end{scope}} = -\frac{1}{\sqrt{2}}\bigl[\mathbbm{1}_\sigma + \psi^b_{\sigma,\mathsf{LH}}\bigr].
\end{align}
The fusion of $\psi$ with $\sigma$ in the duality-twisted sector necessitates a change in the junction resolution \cite{SM}:

\begin{align}
    &\psi^d_{\sigma,\mathsf{RH}}\sigma^b_{\sigma,\mathsf{RH},\epsilon}|\phi\ket^b_\sigma =
    \diagrambase
    {
        \def\x{10mm}
        \def\y{7.5mm}
        \draw[very thick, dotted] (-0.25*\x,0) -- (0*\x, 0);
        \draw[very thick] (0*\x,0) -- (1*\x,0) node[midway, above] {$\sigma$};
        \draw[very thick] (1*\x,0) -- (1*\x,1*\y);
        \draw[very thick] (1*\x,0) -- (2*\x,0) node[midway, above] {$h_{2r-1}$};
        \draw[very thick] (2*\x,0) -- (2*\x,1*\y);
        \draw[very thick] (2*\x,0) -- (3*\x,0) node[midway, above] {$\sigma$};
        \draw[very thick] (3*\x,0) -- (4*\x,0) node[midway, above] {$h_{2r+1}$};
        \draw[very thick] (4*\x,0) -- (4*\x,1*\y);
        \draw[very thick] (4*\x,0) -- (5*\x,0) node[midway, above] {$\sigma$};
        \draw[very thick, dotted] (5*\x,0) -- (5.25*\x,0);
        \draw[very thick, blue] (3*\x,0) -- (3*\x,-0.5*\y);
        \draw[very thick, brown] (3*\x,-0.5*\y) -- (3*\x,-1*\y) node[midway, left] {\scriptsize $\epsilon$};
        \draw[very thick, blue] (3*\x,-1*\y) -- (3*\x,-1.5*\y) node[midway, right] {\scriptsize $\sigma$};
        \draw[very thick, blue] (3*\x,-0.5*\y) -- (5*\x,-0.5*\y) node[midway, below] {$\sigma$};
        \draw[very thick, dotted, blue] (5*\x,-0.5*\y) -- (5.25*\x,-0.5*\y);
        \draw[very thick, blue] (0*\x,-1*\y) -- (3*\x,-1*\y) node[midway, below] {$\sigma$};
        \draw[very thick, dotted, blue] (-0.25*\x,-1*\y) -- (0*\x,-1*\y);
        \draw[very thick, purple] (3*\x,-1.5*\y) -- (5*\x,-1.5*\y) node[midway, below] {$\psi$};
        \draw[very thick, dotted, purple] (5*\x,-1.5*\y) -- (5.25*\x,-1.5*\y);
        \draw[very thick, purple] (0,-2*\y) -- (3*\x,-2*\y) node[midway, below] {$\psi$};
        \draw[very thick, dotted, purple] (-0.25*\x,-2*\y) -- (0*\x,-2*\y);
        \draw[very thick, blue] (3*\x,-1.5*\y) -- (3*\x,-2*\y) node[midway, left] {\scriptsize $\sigma$};
        \draw[very thick, blue] (3*\x,-2*\y) -- (3*\x,-2.5*\y) node[midway, right] {\scriptsize $\sigma$};
    } \nonumber\\[0.5em]
    &\quad= -(-1)^\epsilon\,
    \diagrambase
    {\begin{scope}[scale=0.8]
        \def\x{10mm}
        \def\y{7.5mm}
        \draw[very thick, dotted] (1.5*\x,0) -- (1.75*\x,0);
        \draw[very thick] (1.75*\x,0) -- (2*\x,0);;
        \draw[very thick] (2*\x,0) -- (2*\x,1*\y);
        \draw[very thick] (2*\x,0) -- (3*\x,0) node[midway, above] {$\sigma$};
        \draw[very thick] (3*\x,0) -- (4*\x,0) node[midway, above] {\scriptsize $h_{2r+1}$};
        \draw[very thick] (4*\x,0) -- (4*\x,1*\y);
        \draw[very thick] (4*\x,0) -- (4.25*\x,0);
        \draw[very thick, dotted] (4.25*\x,0) -- (4.6*\x,0);
        \draw[very thick, blue] (3*\x,0) -- (3*\x,-0.5*\y);
        \draw[very thick, brown] (3*\x,-0.5*\y) -- (3*\x,-1*\y) node[midway, left] {\scriptsize $1+\epsilon$};
        \draw[very thick, blue] (3*\x,-1*\y) -- (3*\x,-1.5*\y);
        \draw[very thick, blue] (3*\x,-0.5*\y) -- (4.25*\x,-0.5*\y) node[near end, below] {$\sigma$};
        \draw[very thick, blue, dotted] (4.25*\x,-0.5*\y) -- (4.6*\x,-0.5*\y);
        \draw[very thick, blue] (1.75*\x,-1*\y) -- (3*\x,-1*\y) node[near start, below] {$\sigma$};
        \draw[very thick, blue, dotted] (1.5*\x,-1*\y) -- (1.75*\x,-1*\y);
    \end{scope}}
    = -(-1)^\epsilon\, \sigma^b_{\sigma,\mathsf{RH},1+\epsilon}|\phi\ket^b_\sigma .\label{eq:psi-sig-a}
\end{align}

{\bf Sequential circuits:} We now provide results for the sequential circuits in the duality-twisted Hilbert space that capture all junction types. We define the following unitaries: $\eta_\sigma$ which will be related, up to a sign, to the spin-flip symmetry in the duality-twisted sector $\psi_\sigma$: 
\begin{equation}
    \eta_\sigma = Z_r(X_1 X_2 \cdots X_r \cdots X_L),\,\, \eta_\sigma^2=-1,
\end{equation}
and the single-site left and right translation operators
\begin{align}
  T_{\rightarrow}O_jT_{\rightarrow}^{-1} = O_{j+1},   \,\,
   T_{\leftarrow}O_jT_{\leftarrow}^{-1} = O_{j-1}.
\end{align}
A key ingredient for the $\sigma$-defect junctions will be a series of Hadamard (H) and controlled-Z (CZ) gates applied sequentially from the site of the twist $r$, and going rightwards (leftwards) $D_{\mathsf{RH}}(r)$ ($D_{\mathsf{LH}}(r)$):
\begin{align}
&    D_{\mathsf{RH}}(r) = \nonumber\\ 
&(H_{r-1} CZ_{r-1, r-2})(H_{r-2} CZ_{r-2, r-3})\cdots(H_{r+1}CZ_{r+1, r}), \\
&  D_{\mathsf{LH}}(r) = \nonumber \\
&(H_{r+1}CZ_{r+1,r+2})(H_{r+2}CZ_{r+2,r+3})\cdots(H_{r-1}CZ_{r-1,r})\, .
\end{align}
We find the following sequential circuit representations of the junction operators
\begin{subequations}
    \begin{align}
    \psi_{\sigma,\mathsf{RH}}^b &= \eta_\sigma, \label{eq:a}\\
    \psi_{\sigma,\mathsf{LH}}^b &= -\eta_\sigma =(\eta_\sigma)^\dagger, \label{eq:b} \\
    \psi_{\sigma,\mathsf{RH}}^d &= -\eta_\sigma =(\eta_\sigma)^\dagger, \\
    \psi_{\sigma,\mathsf{LH}}^d &= \eta_\sigma, \\
    \sigma_{\sigma,\mathsf{RH},\epsilon}^b &= T_\rightarrow Z_{r-1}^\epsilon D_{\mathsf{RH}}(r)H_rZ_r^\epsilon, \\
    \sigma_{\sigma,\mathsf{LH},\epsilon}^b &= Z_{r+1}^\epsilon CZ_{r,r+1}D_{\mathsf{LH}}(r)X_r^\epsilon, \\
    \sigma_{\sigma,\mathsf{RH},\epsilon}^d &= Z_{r-1}^\epsilon CZ_{r,r-1} D_{\mathsf{RH}}(r)X_r^\epsilon, \\
    \sigma_{\sigma,\mathsf{LH},\epsilon}^d &= T_\leftarrow Z_{r+1}^\epsilon D_{\mathsf{LH}}(r)H_r Z_r^\epsilon.
\end{align}
\end{subequations}

The circuits correspond to the following operator algebra \cite{SM}, where $\mathsf{H}_{1,2}$ denotes the choice of handedness: 

\begin{subequations}
\begin{equation}\label{eq:psi-psi}
    \psi^b_{\sigma,\mathsf{H}_2} \psi^b_{\sigma,\mathsf{H}_1} = 
    \begin{cases}
        -\mathbbm{1}_\sigma\, ,  &\mathsf{H}_1 = \mathsf{H}_2 \\
        +\mathbbm{1}_\sigma\, ,  &\mathsf{H}_1 \neq \mathsf{H}_2
    \end{cases} 
\end{equation}

\begin{equation}\label{eq:psi-sig}
    \begin{aligned}
        \psi^d_{\sigma,\mathsf{H}_2} \sigma^b_{\sigma,\mathsf{H}_1,\epsilon} &= \sigma^b_{\sigma,\mathsf{H}_1,\epsilon} \psi^b_{\sigma,\mathsf{H}_2}  \\
        &=
        \begin{cases}
            -(-1)^\epsilon \sigma^b_{\sigma,\mathsf{H}_1,1+\epsilon}\, , &\mathsf{H}_1 = \mathsf{H}_2 \\
            +(-1)^\epsilon \sigma^b_{\sigma,\mathsf{H}_1,1+\epsilon}\, , &\mathsf{H}_1 \neq \mathsf{H}_2 \, ,
        \end{cases} 
    \end{aligned}
\end{equation}

\begin{multline}\label{eq:sig-sig}
    \sigma^d_{\sigma,\mathsf{H}_2,\epsilon_2} \sigma^b_{\sigma,\mathsf{H}_1,\epsilon_1} \\
    =
    \begin{cases}
        \frac{1}{\sqrt{2}}(-1)^{\epsilon_1 \epsilon_2}\lp[\mathbbm{1}_\sigma + (-1)^{\epsilon_1 + \epsilon_2} \psi^b_{\sigma,\mathsf{H}_1}\rp] , & \mathsf{H}_1 = \mathsf{H}_2 \\ 
        (\psi^b_{\sigma,\mathsf{H}_2})^{\epsilon_1 - \epsilon_1 \epsilon_2} + (\psi^b_{\sigma,\mathsf{H}_1})^{\epsilon_2 - \epsilon_1 \epsilon_2} - \mathbbm{1}_\sigma \, , & \mathsf{H}_1 \neq \mathsf{H}_2 \, . 
    \end{cases}
\end{multline}
\end{subequations}
For trivial resolutions ($\epsilon_i=0$), the circuits agree with Ref.~\cite{Seiberg2024}. The $\psi\times\sigma$ fusion \eqref{eq:psi-sig}, however, has no such counterpart, since $\psi$ always changes the junction resolution (see \eqref{eq:psi-sig-a}). Since $\eta_\sigma$ has eigenvalues $\pm i$, \eqref{eq:sig-sig} shows that $\sigma_\sigma$ is invertible in the duality-twisted sector, with eigenvalues $\pm e^{\pm i\pi/8}$, the lattice counterpart of the spin selection rule $s\in\pm\tfrac{1}{16}+\tfrac{1}{2}\mathbb{Z}$ in the duality defect Hilbert space of the Ising conformal field theory \cite{Aasen2016,Chang2019,Seiberg2024,Tan22}. 

Further, the sign in \eqref{eq:Fm2} is directly manifest in \eqref{eq:a} and \eqref{eq:b}, i.e., the net sign difference in the spin-flip defect of the two different handedness. In addition, with $\epsilon,\epsilon'=0,1$ labeling the rows and columns $(1,\psi)$ of \eqref{eq:Fm1}, the $F$-matrix appears directly as
\begin{align}
\sigma^b_{\sigma,\mathsf{RH},\epsilon}=\sum_{\epsilon'}\bigl[F^{\sigma\sigma\sigma}_{\sigma}\bigr]_{\epsilon\epsilon'}\,\sigma^b_{\sigma,\mathsf{LH},\epsilon'}.
\end{align}

We now discuss how the circuits act on operators. Away from the twist, all four sequential circuits for the duality junction, regardless of handedness and junction resolution $\epsilon$, implement the standard Kramers--Wannier duality, with $\sigma^b$ and $\sigma^d$ being mirror images of each other:
\begin{subequations}
  \begin{align}
 &   \sigma^b X_j = Z_j Z_{j+1}\sigma^b, \,\, \sigma^d X_j = Z_{j-1} Z_{j}\sigma^d,  \,\, j \neq r,\\
&    \sigma^b Z_{j-1} Z_{j} = X_{j} \sigma^b, \,\, \sigma^d Z_{j} Z_{j+1} = X_{j} \sigma^d ,\,\,  j \neq r.
\end{align}  
\end{subequations}
At the defect site an example of an operator transformation that is sensitive to both the handedness and the junction resolution $\epsilon$ is:
\begin{subequations}\label{eq:ZrH}
\begin{align}
\sigma^b_{\sigma,\mathsf{RH},\epsilon}\, Z_r &= (-1)^\epsilon (Z_r \eta_\sigma)\,  \sigma^b_{\sigma,\mathsf{RH},\epsilon}, \label{eq:ZrR}\\
\sigma^b_{\sigma,\mathsf{LH},\epsilon}\,  Z_r &= (-1)^\epsilon Z_r\, \sigma^b_{\sigma,\mathsf{LH},\epsilon} \label{eq:ZrL}.
\end{align}
\end{subequations}

{\bf Dynamics:}
With tensor-product representations of the junction operators in hand, we construct time-evolution protocols that are sensitive to the junction resolution and handedness. Let $\mathcal{O}^-$ be any operator that anticommutes with $\eta_\sigma$, and consider time evolution by $H_\sigma^b$ followed, at $t_0$, by two applications of the duality junction operator. Thus $U(t\leq t_0)=e^{-iH^b_\sigma t}$, while
\begin{align}
    U(t>t_0)&=e^{-iH_\sigma^b (t-t_0)}(\sigma_{\sigma,\mathsf{RH},\epsilon_2}^d\sigma_{\sigma,\mathsf{RH},\epsilon_1}^b)e^{-iH_\sigma^b t_0} \nonumber \\
    &= \lp(\frac{1}{\sqrt{2}}(-1)^{\epsilon_1\epsilon_2}[\mathbbm{1}+(-1)^{\epsilon_1+\epsilon_2}\eta_\sigma]\rp)e^{-iH^b_\sigma t}.
\end{align}
When built from anyon-chain projectors, $H_\sigma^b$ need only commute with $\eta_\sigma$, and it need not be self-dual or integrable \cite{Fei25}. The cross-correlation between $\eta_\sigma\mathcal{O}^-$ and $\mathcal{O}^-$ is then
\begin{equation} \label{eq:C1}
    \begin{aligned}
        &C^{\infty}_{\sigma \sigma}(t) = \frac{1}{2^L}\text{Tr}[U(t)^{\dagger}\eta_\sigma\mathcal{O}^-U(t)\mathcal{O}^-]\\
         &   =(-1)^{\epsilon_1+\epsilon_2}\frac{1}{2^L}\text{Tr}[e^{iH^b_\sigma t}\mathcal{O}^- e^{-iH^b_\sigma t}\mathcal{O}^-], {\text{for}\, }\, t>t_0 \, .
    \end{aligned}
\end{equation}
Therefore, quite generally, the ratio of the cross-correlation between $\eta_\sigma \mathcal{O}^-$ and $\mathcal{O}^-$ with the action of $\sigma^2$, and the autocorrelation of $\mathcal{O}^-$ without the action of $\sigma^2$ is given by $(-1)^{\epsilon_1+\epsilon_2}$. For numerical demonstrations later, we choose $\mathcal{O}^-=Z_r$. 

It is also straightforward to detect the junction handedness by noting that $Z_r$ conjugated by the right-handed duality junction leads to a string operator $(-1)^\epsilon X_1\ldots X_L$, \eqref{eq:ZrR},
while when conjugated by the left-handed duality junction stays local, \eqref{eq:ZrL}. We therefore consider the autocorrelation of $Z_r$ under evolution by $H^b_\sigma$, with a space-like duality junction $\sigma^b_{\sigma,\mathsf{H},\epsilon}$ inserted at $t_0$,
\begin{subequations}\label{eq:C2}
\begin{align}
A_{Z_r}^{\infty}(t < t_0) &=\frac{1}{2^L}\text{Tr}\bigl[e^{i H^b_{\sigma}t}Z_r e^{-i H^b_\sigma t} Z_r\bigr], \label{eq:C2a}\\
A_{Z_r}^{\infty}(t\geq t_0) &=\frac{1}{2^L}\text{Tr}\bigl[\tilde{U}^{\dagger}(t)Z_r \tilde{U}(t) Z_r\bigr], \label{eq:C2b}
\end{align}
\end{subequations}
with $\tilde{U}(t)=e^{-i H^b_\sigma (t-t_0)}\sigma_{\sigma,\mathsf{H},\epsilon}^be^{-iH^b_\sigma t_0}$. Using cyclicity of the trace and defining the dual Hamiltonian $H^d_\sigma=\sigma^b_{\sigma,\mathsf{H},\epsilon}H^b_\sigma\sigma^{b\dagger}_{\sigma,\mathsf{H},\epsilon}$, the correlator after the insertion becomes
\begin{equation}
A_{Z_r}^{\infty}(t\geq t_0)=\frac{1}{2^L}\operatorname{Tr}\bigl[\mathcal{X}\,U_d\,\sigma^b_{\sigma,\mathsf{H},\epsilon}Z_r\sigma^{b\dagger}_{\sigma,\mathsf{H},\epsilon}\,U_d^\dagger\bigr],
\label{eq:A-rewritten}
\end{equation}
where $\mathcal{X}=U_b^\dagger Z_rU_b$, $U_b=e^{-iH^b_\sigma(t-t_0)}$ and $U_d=e^{-iH^d_\sigma t_0}$. Using \eqref{eq:ZrH} and $[U_d,\eta_\sigma]=0$, and defining $\mathcal{Y}=U_dZ_rU_d^\dagger$,
\begin{equation}
A_{Z_r}^{\infty}(t\geq t_0)=\frac{(-1)^\epsilon}{2^L}\times
\begin{cases}
\operatorname{Tr}[\mathcal{X}\mathcal{Y}\eta_\sigma], & \mathsf{H}=\mathsf{RH},\\
\operatorname{Tr}[\mathcal{X}\mathcal{Y}], & \mathsf{H}=\mathsf{LH}.
\end{cases}
\label{eq:A-RHLH}
\end{equation}
All traces run over the full Hilbert space, so the signatures are not tied to the ground state. They are also gauge invariant because a gauge transformation rescales each junction operator by a phase, which cancels in the conjugations entering \eqref{eq:C1} and \eqref{eq:A-rewritten}. In particular, the relative sign $(-1)^{\epsilon_1+\epsilon_2}$ and the local versus string-like junction action of the two handednesses on $Z_r$ are independent of the gauge.

For the numerics we take the duality-twisted transverse-field Ising model,
\begin{equation}\label{eq:Hbsigma}
    H^b_\sigma =-J \sum_{\substack{j=1 \\ j\neq r}}^{L} Z_{j-1}Z_j - g \sum_{\substack{j=1 \\ j\neq r}}^{L} X_j - J_r Z_{r-1} X_r,
\end{equation}
whose dual is
\begin{equation}\label{eq:Hdsigma}
    H^d_\sigma = -J \sum_{\substack{j=1 \\ j\neq r}}^{L} X_j - g \sum_{\substack{j=1 \\ j\neq r}}^{L} Z_j Z_{j+1} - J_r X_r Z_{r+1}.
\end{equation}
Unlike the correlators, $H^d_\sigma$ itself is independent of the junction handedness and resolution.

\begin{figure}[t]
    \centering
    \includegraphics[width=\linewidth]{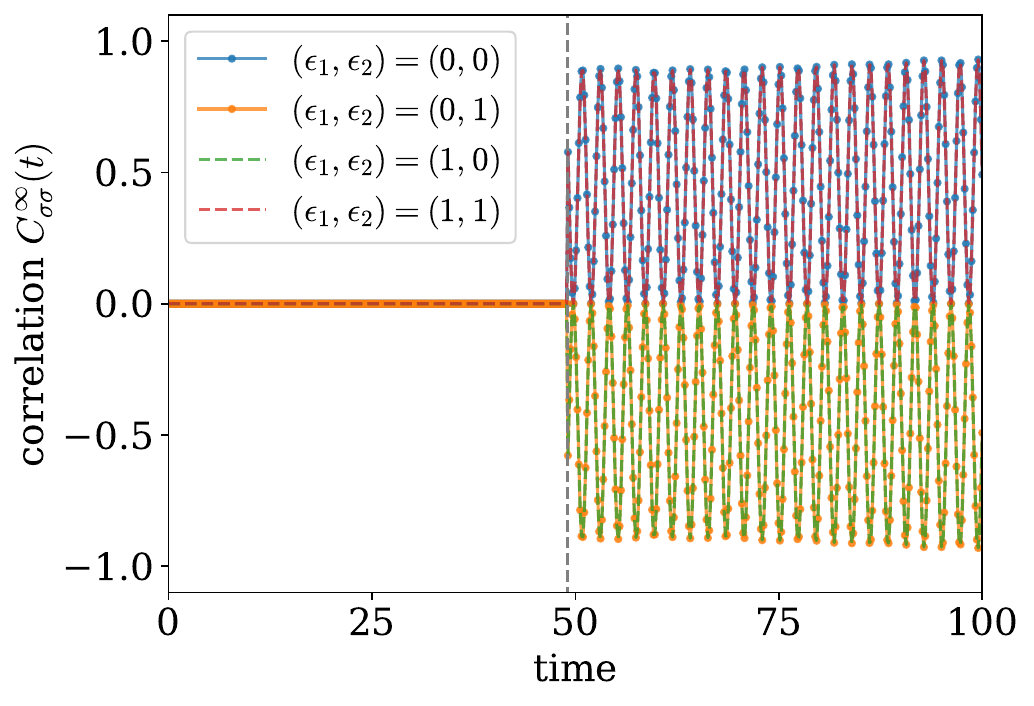}
    \caption{Infinite-temperature cross-correlation $C^\infty_{\sigma\sigma}(t)$ of \eqref{eq:C1}, with $\mathcal{O}^-=Z_r$, evolved with $e^{-iH^b_\sigma t}$ for $t\le t_0=49$ and with $(\sigma^d_{\sigma,\mathsf{RH},\epsilon_2}\sigma^b_{\sigma,\mathsf{RH},\epsilon_1})e^{-iH^b_\sigma t}$ for $t>t_0$, where the curves differ by the sign $(-1)^{\epsilon_1+\epsilon_2}$. Parameters: $J=J_r=1$, $g=0.1$, $L=12$, $r=3$.}
    \label{fig:eps-dependence}
\end{figure}

In Figure~\ref{fig:eps-dependence}, we demonstrate the dynamical signature of the junction resolution using the cross-correlation function $C_{\sigma\sigma}^\infty(t)$ in \eqref{eq:C1}. For $t\leq t_0$, the cross-correlation function between $\eta_\sigma Z_r$ and $Z_r$ vanishes.\footnote{Using $[U,\eta_\sigma]=0$, the trace cyclicity, and the transposition properties $U^T=U$, $Z_r^T=Z_r$, $\eta_\sigma^T=-\eta_\sigma$, we have $2^LC(t)=\operatorname{Tr}\big[U^\dagger Z_rU Z_r\eta_\sigma\big]=-\operatorname{Tr}\big[U^\dagger Z_rUZ_r\eta_\sigma\big]=0 .$} After the application of $\sigma^2$ at $t_0$, depending on the parity of $\epsilon_1+\epsilon_2$, $C_{\sigma\sigma}^\infty(t)$ reduces to plus/minus the autocorrelation of $Z_r$, which oscillates about a non-zero offset. The offset arises because the antiunitary $\Theta=\eta_\sigma K$, with $K$ complex conjugation in the $Z$ basis, commutes with $H^b_\sigma$ and satisfies $\Theta^2=-1$. Therefore the eigenstates form Kramers doublets \cite{Aasen2016}, within which the $\Theta$-odd $Z_r$ has non-zero matrix elements. For $g\ll J,J_r$, the oscillation frequency $\approx2\sqrt{J^2+J_r^2}$ is set by the twist strength.

\begin{figure}[tb]
    \centering
    \includegraphics[width=\linewidth]{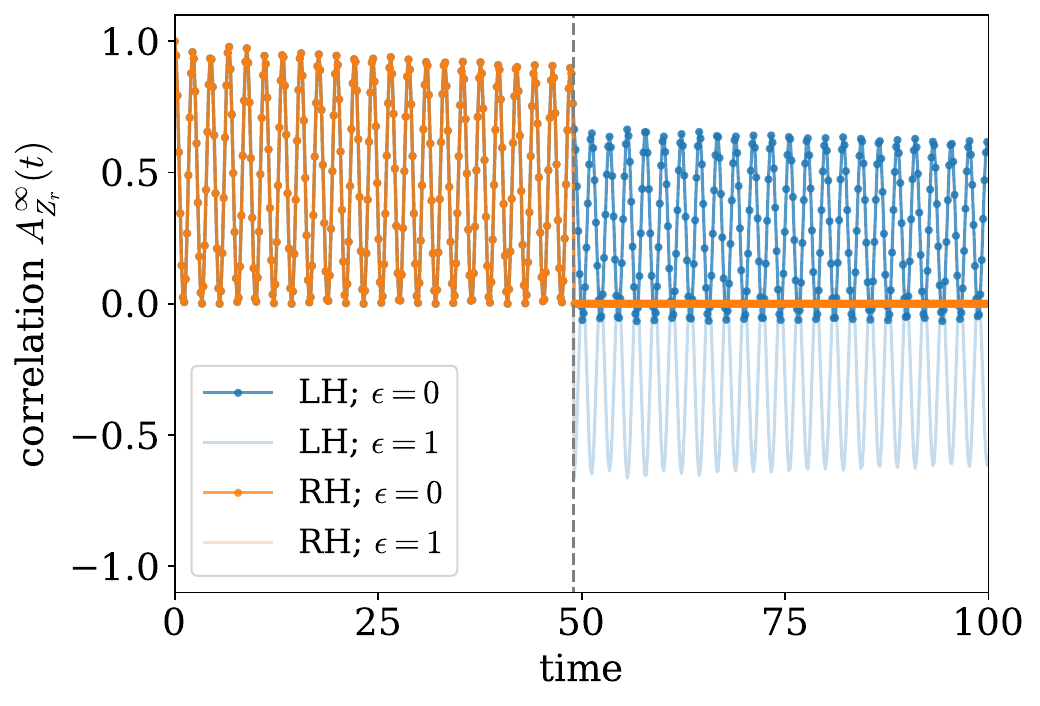}
    \caption{Infinite-temperature autocorrelation of $Z_r$, evolved with $e^{-iH^b_\sigma t}$ for $t\le t_0=49$ (no dependence on $(\mathsf{H},\epsilon)$) and with $\tilde U(t)=e^{-iH^b_\sigma(t-t_0)}\sigma^b_{\sigma,\mathsf{H},\epsilon}e^{-iH^b_\sigma t_0}$ for $t>t_0$, where it depends on both $\mathsf{H}$ and $\epsilon$.
    The $\mathsf{RH},\epsilon=0,1$ plots overlap. 
    Parameters: $J=J_r=1$, $g=0.1$, $L=12$, $r=3$.}
    \label{fig:placeholder}
\end{figure}

In Figure~\ref{fig:placeholder}, we show the dynamical detection of the junction handedness $\mathsf{H}$ and resolution $\epsilon$ using \eqref{eq:A-RHLH}. For $t\leq t_0$, the autocorrelation $A_{Z_r}^\infty$ for all four choices of $(\mathsf{H},\epsilon)$ coincide and oscillate around a non-zero offset. After the application of the defect junction at $t_0$, for the choice of $\mathsf{H}=\mathsf{RH}$, $A_{Z_r}^\infty$ vanishes for a chain with even $L$,\footnote{For even $L$, as in our numerics, $A_{Z_r}^\infty(t>t_0)$ vanishes because the sublattice operator $G=\prod_{k=0}^{L/2-1}Y_{r+2k}Z_{r+2k+1}$ anticommutes with $H^b_\sigma$, $H^d_\sigma$, $Z_r$ and $\eta_\sigma$, so that $G\mathcal{X}G^\dagger=-\mathcal{X}^T$, $G\mathcal{Y}G^\dagger=-\mathcal{Y}^T$, and $\operatorname{Tr}[\mathcal{X}\mathcal{Y}\eta_\sigma]=-\operatorname{Tr}[\mathcal{X}^T\mathcal{Y}^T\eta_\sigma]=-\operatorname{Tr}[\mathcal{X}\mathcal{Y}\eta_\sigma]$.} while for the left-handed choice $\mathsf{H}=\mathsf{LH}$ it survives and oscillates around a positive (negative) offset for $\epsilon=0$ ($\epsilon=1$).

{\bf Summary:} We have shown that junctions of topological defect lines, together with their resolutions, give access to properties of non-invertible symmetries beyond the fusion rules. We have constructed sequential circuits for these junctions that reproduce both the fusion rules and the $F$-symbols of the Ising category. Since these are operator identities, they are not tied to the ground state. Finally, we have identified infinite-temperature correlation functions that are sensitive to both the resolution and the handedness of the junction.
Because the construction requires neither integrability nor self-duality, these signatures should be accessible in generic lattice models. These signatures are also experimentally accessible because the circuits are sequential, with depth linear in $L$ and built from Hadamard, controlled-$Z$, and Pauli gates, with the lattice translation implemented by relabeling qubits, and the infinite-temperature correlators can be obtained by averaging over random initial product states, so that no ground-state preparation is required.

Several directions remain open. A natural next step is the $SU(2)_2$-type category, which shares the fusion rules of the Ising category but differs in its $F$-symbols. Another is fusion categories beyond the Tambara–Yamagami class, such as Fibonacci. It would also be interesting to extend the junction circuits to adaptive circuits with measurement and feedback, in which the Kramers--Wannier transformation can be implemented in constant depth \cite{TTVV2021,TVV2023,STduality2025}, and to higher spatial dimensions where non-invertible dualities have tensor-product lattice realizations \cite{Gorantla2025}.

\prlsec{Acknowledgments}
The results and derivations are the authors' own. The AI assistant Claude Opus 5.5 (Anthropic) was used for compiling references and proofreading the manuscript. All suggestions were independently verified by the authors. This work was supported by the U.S. National Science Foundation under Grant No. NSF DMR-2316598 (K.F., A.M.), and by the U.S. Department of Energy, Office of Basic Energy Sciences, under Contract No. DE-SC0012704 (F.Y.).

%





\clearpage
\onecolumngrid

\begin{center}
	\textbf{\large Supplementary Material for ``Sequential circuits for topological defect line junctions''}\\[1em]
	Kane Fanning$^1$, Fei Yan$^{2}$, Aditi Mitra$^{1}$ \\[.1cm]
	{\itshape \small ${}^1$ Center for Quantum Phenomena, Department of Physics, New York University, 726 Broadway, New York, New York 10003, USA \\
	${}^2$Condensed Matter Physics and Materials Science Division,
	Brookhaven National Laboratory, Upton, NY 11973, USA \\}
	(Dated: \today)\\[1cm]
	\thispagestyle{titlepage}
\end{center}

\setcounter{equation}{0}
\setcounter{figure}{0}
\setcounter{table}{0}
\setcounter{page}{1}
\setcounter{section}{0}
\setcounter{secnumdepth}{3}
\setcounter{tocdepth}{1}
\renewcommand{\theequation}{S\arabic{equation}}
\renewcommand{\thesection}{S.\Roman{section}}
\renewcommand{\thetable}{S\arabic{table}}
\renewcommand{\thefigure}{S\arabic{figure}}
\renewcommand{\theHequation}{Supplement.\theequation}
\renewcommand{\theHsection}{Supplement.\thesection}
\renewcommand{\theHtable}{Supplement.\thetable}
\renewcommand{\theHfigure}{Supplement.\thefigure}

\tableofcontents
\newpage

\section{Summary of Results}\label{sm:summary}
In this section, we list all possible anyon-chain junction resolutions of each space-like symmetry operator for all three twisted Hilbert spaces ($\mathcal{H}_1,\mathcal{H}_\psi,\mathcal{H}_\sigma$), followed by the corresponding sequential circuit that reproduces the same matrix element in a tensor-product Hilbert space. The operator algebra within the relevant Hilbert space is then listed, followed by an example Hamiltonian in both the base and dual space. 

\subsection{$1$-twisted Hilbert space ($\mathcal{H}_1$)}

\subsubsection{$\mathcal{H}_1$ anyon chain junction resolutions}

\begin{equation}
    |\phi\ket^b_1 = 
    \diagrambase
    {
        \def\x{15mm}
        \def\y{7.5mm}
        \draw[very thick, dotted] (-0.25*\x,0) -- (0*\x, 0);
        \draw[very thick] (0*\x,0) -- (1*\x,0) node[midway, above] {$\sigma$};
        \draw[very thick] (1*\x,0) -- (1*\x,1*\y);
        \draw[very thick] (1*\x,0) -- (2*\x,0) node[midway, above] {$h_{2i-1}$};
        \draw[very thick] (2*\x,0) -- (2*\x,1*\y);
        \draw[very thick] (2*\x,0) -- (3*\x,0) node[midway, above] {$\sigma$};
        \draw[very thick] (3*\x,0) -- (3*\x,1*\y);
        \draw[very thick] (3*\x,0) -- (4*\x,0) node[midway, above] {$h_{2i+1}$};
        \draw[very thick] (4*\x,0) -- (4*\x,1*\y);
        \draw[very thick] (4*\x,0) -- (5*\x,0) node[midway, above] {$\sigma$};
        \draw[very thick, dotted] (5*\x,0) -- (5.25*\x,0);
    } 
\end{equation}

\begin{equation}
    |\phi\ket^d_1 = 
    \diagrambase
    {
        \def\x{15mm}
        \def\y{7.5mm}
        \draw[very thick, dotted] (-0.25*\x,0) -- (0*\x, 0);
        \draw[very thick] (0*\x,0) -- (1*\x,0) node[midway, above] {$h_{2i-2}$};
        \draw[very thick] (1*\x,0) -- (1*\x,1*\y);
        \draw[very thick] (1*\x,0) -- (2*\x,0) node[midway, above] {$\sigma$};
        \draw[very thick] (2*\x,0) -- (2*\x,1*\y);
        \draw[very thick] (2*\x,0) -- (3*\x,0) node[midway, above] {$h_{2i}$};
        \draw[very thick] (3*\x,0) -- (3*\x,1*\y);
        \draw[very thick] (3*\x,0) -- (4*\x,0) node[midway, above] {$\sigma$};
        \draw[very thick] (4*\x,0) -- (4*\x,1*\y);
        \draw[very thick] (4*\x,0) -- (5*\x,0) node[midway, above] {$h_{2i+2}$};
        \draw[very thick, dotted] (5*\x,0) -- (5.25*\x,0);
    } 
\end{equation}

\begin{equation} \label{eq:anyon_psi-1b}
    \begin{aligned}
        \psi^b_1|\phi\ket^b_1 &=  
        \diagramcenter
        {
            \def\x{15mm}
            \def\y{7.5mm}
            \draw[very thick, dotted] (-0.25*\x,0) -- (0*\x, 0);
            \draw[very thick] (0*\x,0) -- (1*\x,0) node[midway, above] {$\sigma$};
            \draw[very thick] (1*\x,0) -- (1*\x,1*\y);
            \draw[very thick] (1*\x,0) -- (2*\x,0) node[midway, above] {$h_{2i-1}$};
            \draw[very thick] (2*\x,0) -- (2*\x,1*\y);
            \draw[very thick] (2*\x,0) -- (3*\x,0) node[midway, above] {$\sigma$};
            \draw[very thick] (3*\x,0) -- (3*\x,1*\y);
            \draw[very thick] (3*\x,0) -- (4*\x,0) node[midway, above] {$h_{2i+1}$};
            \draw[very thick] (4*\x,0) -- (4*\x,1*\y);
            \draw[very thick] (4*\x,0) -- (5*\x,0) node[midway, above] {$\sigma$};
            \draw[very thick, dotted] (5*\x,0) -- (5.25*\x,0);
            \draw[very thick, dotted, purple] (-0.25*\x,-1*\y) -- (0*\x,-1*\y);
            \draw[very thick, purple] (0*\x,-1*\y) -- (5*\x,-1*\y) node[midway, below] {$\psi$};
            \draw[very thick, dotted, purple] (5*\x,-1*\y) -- (5.25*\x,-1*\y);
        }  \\
        &=
        \diagrambase
        {
            \def\x{15mm}
            \def\y{7.5mm}
            \draw[very thick, dotted] (-0.25*\x,0) -- (0*\x, 0);
            \draw[very thick] (0*\x,0) -- (1*\x,0) node[midway, above] {$\sigma$};
            \draw[very thick] (1*\x,0) -- (1*\x,1*\y);
            \draw[very thick] (1*\x,0) -- (2*\x,0) node[midway, above] {\scriptsize $1+h_{2i-1}$};
            \draw[very thick] (2*\x,0) -- (2*\x,1*\y);
            \draw[very thick] (2*\x,0) -- (3*\x,0) node[midway, above] {$\sigma$};
            \draw[very thick] (3*\x,0) -- (3*\x,1*\y);
            \draw[very thick] (3*\x,0) -- (4*\x,0) node[midway, above] {\scriptsize $1+h_{2i+1}$};
            \draw[very thick] (4*\x,0) -- (4*\x,1*\y);
            \draw[very thick] (4*\x,0) -- (5*\x,0) node[midway, above] {$\sigma$};
            \draw[very thick, dotted] (5*\x,0) -- (5.25*\x,0);
        }
    \end{aligned}
\end{equation}

\begin{equation} \label{eq:anyon_psi-1d}
    \begin{aligned}
        \psi^d_1|\phi\ket^d_1 &=  
        \diagramcenter
        {
            \def\x{15mm}
            \def\y{7.5mm}
            \draw[very thick, dotted] (-0.25*\x,0) -- (0*\x, 0);
            \draw[very thick] (0*\x,0) -- (1*\x,0) node[midway, above] {$h_{2i-2}$};
            \draw[very thick] (1*\x,0) -- (1*\x,1*\y);
            \draw[very thick] (1*\x,0) -- (2*\x,0) node[midway, above] {$\sigma$};
            \draw[very thick] (2*\x,0) -- (2*\x,1*\y);
            \draw[very thick] (2*\x,0) -- (3*\x,0) node[midway, above] {$h_{2i}$};
            \draw[very thick] (3*\x,0) -- (3*\x,1*\y);
            \draw[very thick] (3*\x,0) -- (4*\x,0) node[midway, above] {$\sigma$};
            \draw[very thick] (4*\x,0) -- (4*\x,1*\y);
            \draw[very thick] (4*\x,0) -- (5*\x,0) node[midway, above] {$h_{2i+2}$};
            \draw[very thick, dotted] (5*\x,0) -- (5.25*\x,0);
            \draw[very thick, dotted, purple] (-0.25*\x,-1*\y) -- (0*\x,-1*\y);
            \draw[very thick, purple] (0*\x,-1*\y) -- (5*\x,-1*\y) node[midway, below] {$\psi$};
            \draw[very thick, dotted, purple] (5*\x,-1*\y) -- (5.25*\x,-1*\y);
        }  \\
        &=
        \diagrambase
        {
            \def\x{15mm}
            \def\y{7.5mm}
            \draw[very thick, dotted] (-0.25*\x,0) -- (0*\x, 0);
            \draw[very thick] (0*\x,0) -- (1*\x,0) node[midway, above] {\scriptsize $1+h_{2i-2}$};
            \draw[very thick] (1*\x,0) -- (1*\x,1*\y);
            \draw[very thick] (1*\x,0) -- (2*\x,0) node[midway, above] {$\sigma$};
            \draw[very thick] (2*\x,0) -- (2*\x,1*\y);
            \draw[very thick] (2*\x,0) -- (3*\x,0) node[midway, above] {\scriptsize $1+h_{2i}$};
            \draw[very thick] (3*\x,0) -- (3*\x,1*\y);
            \draw[very thick] (3*\x,0) -- (4*\x,0) node[midway, above] {$\sigma$};
            \draw[very thick] (4*\x,0) -- (4*\x,1*\y);
            \draw[very thick] (4*\x,0) -- (5*\x,0) node[midway, above] {\scriptsize $1+h_{2i+2}$};
            \draw[very thick, dotted] (5*\x,0) -- (5.25*\x,0);
        } 
    \end{aligned}
\end{equation}

\begin{equation} \label{eq:anyon_sigma-1b}
    \begin{aligned}
        \sigma^b_1|\phi\ket^b_1 &=  
        \diagramcenter
        {
            \def\x{15mm}
            \def\y{7.5mm}
            \draw[very thick, dotted] (-0.25*\x,0) -- (0*\x, 0);
            \draw[very thick] (0*\x,0) -- (1*\x,0) node[midway, above] {$\sigma$};
            \draw[very thick] (1*\x,0) -- (1*\x,1*\y);
            \draw[very thick] (1*\x,0) -- (2*\x,0) node[midway, above] {$h_{2i-1}$};
            \draw[very thick] (2*\x,0) -- (2*\x,1*\y);
            \draw[very thick] (2*\x,0) -- (3*\x,0) node[midway, above] {$\sigma$};
            \draw[very thick] (3*\x,0) -- (3*\x,1*\y);
            \draw[very thick] (3*\x,0) -- (4*\x,0) node[midway, above] {$h_{2i+1}$};
            \draw[very thick] (4*\x,0) -- (4*\x,1*\y);
            \draw[very thick] (4*\x,0) -- (5*\x,0) node[midway, above] {$\sigma$};
            \draw[very thick, dotted] (5*\x,0) -- (5.25*\x,0);
            \draw[very thick, dotted, blue] (-0.25*\x,-1*\y) -- (0*\x,-1*\y);
            \draw[very thick, blue] (0*\x,-1*\y) -- (5*\x,-1*\y) node[midway, below] {$\sigma$};
            \draw[very thick, dotted, blue] (5*\x,-1*\y) -- (5.25*\x,-1*\y);
        }  \\
        &= \frac{1}{\sqrt{2}^L}\sum_{h_\text{even}}(-1)^{\sum^L_{j=1}h_{2j}(h_{2j-1}+h_{2j+1})}
        \diagrambase
        {
            \def\x{15mm}
            \def\y{7.5mm}
            \draw[very thick, dotted] (-0.25*\x,0) -- (0*\x, 0);
            \draw[very thick] (0*\x,0) -- (1*\x,0) node[midway, above] {$h_{2i-2}$};
            \draw[very thick] (1*\x,0) -- (1*\x,1*\y);
            \draw[very thick] (1*\x,0) -- (2*\x,0) node[midway, above] {$\sigma$};
            \draw[very thick] (2*\x,0) -- (2*\x,1*\y);
            \draw[very thick] (2*\x,0) -- (3*\x,0) node[midway, above] {$h_{2i}$};
            \draw[very thick] (3*\x,0) -- (3*\x,1*\y);
            \draw[very thick] (3*\x,0) -- (4*\x,0) node[midway, above] {$\sigma$};
            \draw[very thick] (4*\x,0) -- (4*\x,1*\y);
            \draw[very thick] (4*\x,0) -- (5*\x,0) node[midway, above] {$h_{2i+2}$};
            \draw[very thick, dotted] (5*\x,0) -- (5.25*\x,0);
        } 
    \end{aligned}
\end{equation}

\begin{equation} \label{eq:anyon_sigma-1d}
    \begin{aligned}
        \sigma^d_1|\phi\ket^d_1 &=  
        \diagramcenter
        {
            \def\x{15mm}
            \def\y{7.5mm}
            \draw[very thick, dotted] (-0.25*\x,0) -- (0*\x, 0);
            \draw[very thick] (0*\x,0) -- (1*\x,0) node[midway, above] {$h_{2i-2}$};
            \draw[very thick] (1*\x,0) -- (1*\x,1*\y);
            \draw[very thick] (1*\x,0) -- (2*\x,0) node[midway, above] {$\sigma$};
            \draw[very thick] (2*\x,0) -- (2*\x,1*\y);
            \draw[very thick] (2*\x,0) -- (3*\x,0) node[midway, above] {$h_{2i}$};
            \draw[very thick] (3*\x,0) -- (3*\x,1*\y);
            \draw[very thick] (3*\x,0) -- (4*\x,0) node[midway, above] {$\sigma$};
            \draw[very thick] (4*\x,0) -- (4*\x,1*\y);
            \draw[very thick] (4*\x,0) -- (5*\x,0) node[midway, above] {$h_{2i+2}$};
            \draw[very thick, dotted] (5*\x,0) -- (5.25*\x,0);
            \draw[very thick, dotted, blue] (-0.25*\x,-1*\y) -- (0*\x,-1*\y);
            \draw[very thick, blue] (0*\x,-1*\y) -- (5*\x,-1*\y) node[midway, below] {$\sigma$};
            \draw[very thick, dotted, blue] (5*\x,-1*\y) -- (5.25*\x,-1*\y);
        }  \\
        &= \frac{1}{\sqrt{2}^L}\sum_{h_\text{odd}}(-1)^{\sum_{j=1}^{L} h_{2j+1}(h_{2j}+h_{2j+2})}
        \diagrambase
        {
            \def\x{15mm}
            \def\y{7.5mm}
            \draw[very thick, dotted] (-0.25*\x,0) -- (0*\x, 0);
            \draw[very thick] (0*\x,0) -- (1*\x,0) node[midway, above] {$\sigma$};
            \draw[very thick] (1*\x,0) -- (1*\x,1*\y);
            \draw[very thick] (1*\x,0) -- (2*\x,0) node[midway, above] {$h_{2i-1}$};
            \draw[very thick] (2*\x,0) -- (2*\x,1*\y);
            \draw[very thick] (2*\x,0) -- (3*\x,0) node[midway, above] {$\sigma$};
            \draw[very thick] (3*\x,0) -- (3*\x,1*\y);
            \draw[very thick] (3*\x,0) -- (4*\x,0) node[midway, above] {$h_{2i+1}$};
            \draw[very thick] (4*\x,0) -- (4*\x,1*\y);
            \draw[very thick] (4*\x,0) -- (5*\x,0) node[midway, above] {$\sigma$};
            \draw[very thick, dotted] (5*\x,0) -- (5.25*\x,0);
        } 
    \end{aligned}
\end{equation}

\subsubsection{$\mathcal{H}_1$ tensor-product Hilbert space sequential circuits}

\begin{equation}
    \eta_1 = X_1 X_2 \cdots X_L
\end{equation}

\begin{equation}
    \psi_1^b = \psi_1^d = \psi_1 = \eta_1
\end{equation}

\begin{equation}
    \sigma_1^b = \sqrt{2} e^{i\frac{\pi}{4}} e^{-i\frac{\pi}{4}Z_1}(H_1 CZ_{1,2} H_2 CZ_{2,3}\cdots CZ_{L-1,L} H_L)e^{-i\frac{\pi}{4}Z_L}\lp(\frac{\mathbbm{1}+\eta_1}{2}\rp) 
\end{equation}

\begin{equation}
    \sigma_1^d = \sqrt{2} e^{-i\frac{\pi}{4}} e^{i\frac{\pi}{4}Z_L}(H_L CZ_{L,L-1} \cdots CZ_{3,2} H_2 CZ_{2,1} H_1)e^{i\frac{\pi}{4}Z_1}\lp(\frac{\mathbbm{1}+\eta_1}{2}\rp)
\end{equation}

\subsubsection{$\mathcal{H}_1$ operator algebra}

\begin{equation}
    (\psi_1)^2 =(\eta_1)^2 = \mathbbm{1}_1 
\end{equation}

\begin{equation}
    \psi_1 \sigma^b_1 = \sigma^b_1 \psi_1 = \sigma^b_1 
\end{equation}

\begin{equation}
    \sigma^d_1 \sigma^b_1 = \mathbbm{1}_1 + \psi^b_1
\end{equation}

\subsubsection{$\mathcal{H}_1$ example Hamiltonians}

\begin{equation}\label{eq:H-1b}
    H^b_1 = -\sum_{j=1}^{L} J_j Z_{j-1}Z_j - \sum_{j=1}^{L} g_j X_j
\end{equation}

\begin{equation}\label{eq:H-1d}
    H^d_1 = -\sum_{j=1}^{L} J_j X_j - \sum_{j=1}^{L} g_j Z_j Z_{j+1}
\end{equation}

\begin{equation}
    [H^b_1, \eta_1] = [H^d_1, \eta_1] = 0
\end{equation}

\subsection{$\psi$-twisted Hilbert space ($\mathcal{H}_\psi$)}

\subsubsection{$\mathcal{H}_\psi$ anyon chain junction resolutions}
\begin{equation}\label{eq:anyon_phi-psib}
    |\phi\ket^b_\psi = 
    \diagrambase
    {
        \def\x{15mm}
        \def\y{7.5mm}
        \draw[very thick, purple] (2.5*\x,0) -- (2.5*\x,-1*\y) node[midway, left] {$\psi$};
        \draw[very thick, dotted] (-0.25*\x,0) -- (0*\x, 0);
        \draw[very thick] (0*\x,0) -- (1*\x,0) node[midway, above] {$\sigma$};
        \draw[very thick] (1*\x,0) -- (1*\x,1*\y);
        \draw[very thick] (1*\x,0) -- (2*\x,0) node[midway, above] {$h_{2r-1}$};
        \draw[very thick] (2*\x,0) -- (2*\x,1*\y);
        \draw[very thick] (2*\x,0) -- (2.5*\x,0) node[midway, above] {$\sigma$};
        \draw[very thick] (2.5*\x,0) -- (3*\x,0) node[midway, above] {$\sigma$};
        \draw[very thick] (3*\x,0) -- (3*\x,1*\y);
        \draw[very thick] (3*\x,0) -- (4*\x,0) node[midway, above] {$h_{2r+1}$};
        \draw[very thick] (4*\x,0) -- (4*\x,1*\y);
        \draw[very thick] (4*\x,0) -- (5*\x,0) node[midway, above] {$\sigma$};
        \draw[very thick, dotted] (5*\x,0) -- (5.25*\x,0);
    }
\end{equation}

\begin{equation}\label{eq:anyon_phi-psid}
    |\phi\ket^d_\psi = 
    \diagrambase
    {
        \def\x{15mm}
        \def\y{7.5mm}
        \draw[very thick, purple] (3.5*\x,0) -- (3.5*\x,-1*\y) node[midway, left] {$\psi$};
        \draw[very thick, dotted] (-0.25*\x,0) -- (0*\x, 0);
        \draw[very thick] (0*\x,0) -- (1*\x,0) node[midway, above] {$h_{2r-2}$};
        \draw[very thick] (1*\x,0) -- (1*\x,1*\y);
        \draw[very thick] (1*\x,0) -- (2*\x,0) node[midway, above] {$\sigma$};
        \draw[very thick] (2*\x,0) -- (2*\x,1*\y);
        \draw[very thick] (2*\x,0) -- (3*\x,0) node[midway, above] {$h_{2r}$};
        \draw[very thick] (3*\x,0) -- (3*\x,1*\y);
        \draw[very thick] (3*\x,0) -- (3.5*\x,0) node[midway, above] {$\sigma$};
        \draw[very thick] (3.5*\x,0) -- (4*\x,0) node[midway, above] {$\sigma$};
        \draw[very thick] (4*\x,0) -- (4*\x,1*\y);
        \draw[very thick] (4*\x,0) -- (5*\x,0) node[midway, above] {$h_{2r+2}$};
        \draw[very thick, dotted] (5*\x,0) -- (5.25*\x,0);
    }
\end{equation}

\begin{equation} \label{eq:anyon_psi-psirhb}
    \begin{aligned}
        \psi_{\psi,\mathsf{RH}}^b |\phi\ket_\psi^b &= 
        \diagramcenter
        {
            \def\x{15mm}
            \def\y{7.5mm}
            \draw[very thick, dotted] (-0.25*\x,0) -- (0*\x, 0);
            \draw[very thick] (0*\x,0) -- (1*\x,0) node[midway, above] {$\sigma$};
            \draw[very thick] (1*\x,0) -- (1*\x,1*\y);
            \draw[very thick] (1*\x,0) -- (2*\x,0) node[midway, above] {$h_{2r-1}$};
            \draw[very thick] (2*\x,0) -- (2*\x,1*\y);
            \draw[very thick] (2*\x,0) -- (2.5*\x,0) node[midway, above] {$\sigma$};
            \draw[very thick] (2.5*\x,0) -- (3*\x,0) node[midway, above] {$\sigma$};
            \draw[very thick] (3*\x,0) -- (3*\x,1*\y);
            \draw[very thick] (3*\x,0) -- (4*\x,0) node[midway, above] {$h_{2r+1}$};
            \draw[very thick] (4*\x,0) -- (4*\x,1*\y);
            \draw[very thick] (4*\x,0) -- (5*\x,0) node[midway, above] {$\sigma$};
            \draw[very thick, dotted] (5*\x,0) -- (5.25*\x,0);
            \draw[very thick, purple] (2.5*\x,0) -- (2.5*\x,-0.5*\y);
            \draw[very thick, purple] (2.5*\x,-0.5*\y) -- (5*\x,-0.5*\y) node[midway, below] {$\psi$};
            \draw[very thick, purple] (0*\x,-1*\y) -- (2.5*\x,-1*\y) node[midway, below] {$\psi$};
            \draw[very thick, purple] (2.5*\x,-1*\y) -- (2.5*\x,-1.5*\y);
            \draw[very thick, dotted, purple] (-0.25*\x,-1*\y) -- (0*\x,-1*\y);
            \draw[very thick, dotted, purple] (5*\x,-0.5*\y) -- (5.25*\x,-0.5*\y);
        }  \\
        &=
        \diagrambase
        {
            \def\x{15mm}
            \def\y{7.5mm}
            \draw[very thick, dotted] (-0.25*\x,0) -- (0*\x, 0);
            \draw[very thick] (0*\x,0) -- (1*\x,0) node[midway, above] {$\sigma$};
            \draw[very thick] (1*\x,0) -- (1*\x,1*\y);
            \draw[very thick] (1*\x,0) -- (2*\x,0) node[midway, above] {\scriptsize $1+h_{2r-1}$};
            \draw[very thick] (2*\x,0) -- (2*\x,1*\y);
            \draw[very thick] (2*\x,0) -- (2.5*\x,0) node[midway, above] {$\sigma$};
            \draw[very thick, purple] (2.5*\x,0) -- (2.5*\x,-1*\y) node[midway, left] {$\psi$};
            \draw[very thick] (2.5*\x,0) -- (3*\x,0) node[midway, above] {$\sigma$};
            \draw[very thick] (3*\x,0) -- (3*\x,1*\y);
            \draw[very thick] (3*\x,0) -- (4*\x,0) node[midway, above] {\scriptsize $1+h_{2r+1}$};
            \draw[very thick] (4*\x,0) -- (4*\x,1*\y);
            \draw[very thick] (4*\x,0) -- (5*\x,0) node[midway, above] {$\sigma$};
            \draw[very thick, dotted] (5*\x,0) -- (5.25*\x,0);
        }
    \end{aligned}
\end{equation}

\begin{equation} \label{eq:anyon_psi-psirhd}
    \begin{aligned}
        \psi_{\psi,\mathsf{RH}}^d |\phi\ket_\psi^d &= 
        \diagramcenter
        {
            \def\x{15mm}
            \def\y{7.5mm}
            \draw[very thick, dotted] (-0.25*\x,0) -- (0*\x, 0);
            \draw[very thick] (0*\x,0) -- (1*\x,0) node[midway, above] {$h_{2r-2}$};
            \draw[very thick] (1*\x,0) -- (1*\x,1*\y);
            \draw[very thick] (1*\x,0) -- (2*\x,0) node[midway, above] {$\sigma$};
            \draw[very thick] (2*\x,0) -- (2*\x,1*\y);
            \draw[very thick] (2*\x,0) -- (3*\x,0) node[midway, above] {$h_{2r}$};
            \draw[very thick] (3*\x,0) -- (3*\x,1*\y);
            \draw[very thick] (3*\x,0) -- (3.5*\x,0) node[midway, above] {$\sigma$};
            \draw[very thick] (3.5*\x,0) -- (4*\x,0) node[midway, above] {$\sigma$};
            \draw[very thick] (4*\x,0) -- (4*\x,1*\y);
            \draw[very thick] (4*\x,0) -- (5*\x,0) node[midway, above] {$h_{2r+2}$};
            \draw[very thick, dotted] (5*\x,0) -- (5.25*\x,0);
            \draw[very thick, purple] (3.5*\x,0) -- (3.5*\x,-0.5*\y);
            \draw[very thick, purple] (3.5*\x,-1*\y) -- (3.5*\x,-1.5*\y);
            \draw[very thick, purple] (3.5*\x,-0.5*\y) -- (5*\x,-0.5*\y) node[midway, below] {$\psi$};
            \draw[very thick, dotted, purple] (5*\x,-0.5*\y) -- (5.25*\x,-0.5*\y);
            \draw[very thick, purple] (0*\x,-1*\y) -- (3.5*\x,-1*\y) node[midway, below] {$\psi$};
            \draw[very thick, dotted, purple] (-0.25*\x,-1*\y) -- (0*\x,-1*\y);
        }  \\
        &= 
        \diagrambase
        {
            \def\x{15mm}
            \def\y{7.5mm}
            \draw[very thick, dotted] (-0.25*\x,0) -- (0*\x, 0);
            \draw[very thick] (0*\x,0) -- (1*\x,0) node[midway, above] {\scriptsize $1+h_{2r-2}$};
            \draw[very thick] (1*\x,0) -- (1*\x,1*\y);
            \draw[very thick] (1*\x,0) -- (2*\x,0) node[midway, above] {$\sigma$};
            \draw[very thick] (2*\x,0) -- (2*\x,1*\y);
            \draw[very thick] (2*\x,0) -- (3*\x,0) node[midway, above] {\scriptsize $1+h_{2r}$};
            \draw[very thick] (3*\x,0) -- (3*\x,1*\y);
            \draw[very thick] (3*\x,0) -- (3.5*\x,0) node[midway, above] {$\sigma$};
            \draw[very thick, purple] (3.5*\x,0) -- (3.5*\x,-1*\y) node[midway, left] {$\psi$};
            \draw[very thick] (3.5*\x,0) -- (4*\x,0) node[midway, above] {$\sigma$};
            \draw[very thick] (4*\x,0) -- (4*\x,1*\y);
            \draw[very thick] (4*\x,0) -- (5*\x,0) node[midway, above] {\scriptsize $1+h_{2r+2}$};
            \draw[very thick, dotted] (5*\x,0) -- (5.25*\x,0);
        }
    \end{aligned}
\end{equation}

\begin{equation} \label{eq:anyon_psi-psilhd}
    \begin{aligned}
        \psi_{\psi,\mathsf{LH}}^d |\phi\ket_\psi^d &= 
        \diagramcenter
        {
            \def\x{15mm}
            \def\y{7.5mm}
            \draw[very thick, dotted] (-0.25*\x,0) -- (0*\x, 0);
            \draw[very thick] (0*\x,0) -- (1*\x,0) node[midway, above] {$h_{2r-2}$};
            \draw[very thick] (1*\x,0) -- (1*\x,1*\y);
            \draw[very thick] (1*\x,0) -- (2*\x,0) node[midway, above] {$\sigma$};
            \draw[very thick] (2*\x,0) -- (2*\x,1*\y);
            \draw[very thick] (2*\x,0) -- (3*\x,0) node[midway, above] {$h_{2r}$};
            \draw[very thick] (3*\x,0) -- (3*\x,1*\y);
            \draw[very thick] (3*\x,0) -- (3.5*\x,0) node[midway, above] {$\sigma$};
            \draw[very thick] (3.5*\x,0) -- (4*\x,0) node[midway, above] {$\sigma$};
            \draw[very thick] (4*\x,0) -- (4*\x,1*\y);
            \draw[very thick] (4*\x,0) -- (5*\x,0) node[midway, above] {$h_{2r+2}$};
            \draw[very thick, dotted] (5*\x,0) -- (5.25*\x,0);
            \draw[very thick, purple] (3.5*\x,0) -- (3.5*\x,-0.5*\y);
            \draw[very thick, purple] (3.5*\x,-1*\y) -- (3.5*\x,-1.5*\y);
            \draw[very thick, purple] (3.5*\x,-1*\y) -- (5*\x,-1*\y) node[midway, below] {$\psi$};
            \draw[very thick, dotted, purple] (5*\x,-1*\y) -- (5.25*\x,-1*\y);
            \draw[very thick, purple] (0*\x,-0.5*\y) -- (3.5*\x,-0.5*\y) node[midway, below] {$\psi$};
            \draw[very thick, dotted, purple] (-0.25*\x,-0.5*\y) -- (0*\x,-0.5*\y);
        } \\
        &= 
        \diagrambase
        {
            \def\x{15mm}
            \def\y{7.5mm}
            \draw[very thick, dotted] (-0.25*\x,0) -- (0*\x, 0);
            \draw[very thick] (0*\x,0) -- (1*\x,0) node[midway, above] {\scriptsize $1+h_{2r-2}$};
            \draw[very thick] (1*\x,0) -- (1*\x,1*\y);
            \draw[very thick] (1*\x,0) -- (2*\x,0) node[midway, above] {$\sigma$};
            \draw[very thick] (2*\x,0) -- (2*\x,1*\y);
            \draw[very thick] (2*\x,0) -- (3*\x,0) node[midway, above] {\scriptsize $1+h_{2r}$};
            \draw[very thick] (3*\x,0) -- (3*\x,1*\y);
            \draw[very thick] (3*\x,0) -- (3.5*\x,0) node[midway, above] {$\sigma$};
            \draw[very thick, purple] (3.5*\x,0) -- (3.5*\x,-1*\y) node[midway, left] {$\psi$};
            \draw[very thick] (3.5*\x,0) -- (4*\x,0) node[midway, above] {$\sigma$};
            \draw[very thick] (4*\x,0) -- (4*\x,1*\y);
            \draw[very thick] (4*\x,0) -- (5*\x,0) node[midway, above] {\scriptsize $1+h_{2r+2}$};
            \draw[very thick, dotted] (5*\x,0) -- (5.25*\x,0);
        }
    \end{aligned}
\end{equation}

\begin{equation} \label{eq:anyon_sigma-psirhb} 
    \begin{aligned}
        \sigma_{\psi,\mathsf{RH}}^b|\phi\ket_\psi^b &= 
        \diagramcenter
        {
            \def\x{15mm}
            \def\y{7.5mm}
            \draw[very thick, dotted] (-0.25*\x,0) -- (0*\x, 0);
            \draw[very thick] (0*\x,0) -- (1*\x,0) node[midway, above] {$\sigma$};
            \draw[very thick] (1*\x,0) -- (1*\x,1*\y);
            \draw[very thick] (1*\x,0) -- (2*\x,0) node[midway, above] {$h_{2r-1}$};
            \draw[very thick] (2*\x,0) -- (2*\x,1*\y);
            \draw[very thick] (2*\x,0) -- (2.5*\x,0) node[midway, above] {$\sigma$};
            \draw[very thick] (2.5*\x,0) -- (3*\x,0) node[midway, above] {$\sigma$};
            \draw[very thick] (3*\x,0) -- (3*\x,1*\y);
            \draw[very thick] (3*\x,0) -- (4*\x,0) node[midway, above] {$h_{2r+1}$};
            \draw[very thick] (4*\x,0) -- (4*\x,1*\y);
            \draw[very thick] (4*\x,0) -- (5*\x,0) node[midway, above] {$\sigma$};
            \draw[very thick, dotted] (5*\x,0) -- (5.25*\x,0);
            \draw[very thick, purple] (2.5*\x,0) -- (2.5*\x,-0.5*\y);
            \draw[very thick, blue] (2.5*\x,-0.5*\y) -- (2.5*\x,-1*\y);
            \draw[very thick, purple] (2.5*\x,-1*\y) -- (2.5*\x,-1.5*\y);
            \draw[very thick, blue] (2.5*\x,-0.5*\y) -- (5*\x,-0.5*\y) node[midway, below] {$\sigma$};
            \draw[very thick, dotted, blue] (5*\x,-0.5*\y) -- (5.25*\x,-0.5*\y);
            \draw[very thick, blue] (0*\x,-1*\y) -- (2.5*\x,-1*\y) node[midway, below] {$\sigma$};
            \draw[very thick, dotted, blue] (-0.25*\x,-1*\y) -- (0*\x,-1*\y);
        } \\
        &= \frac{1}{\sqrt{2}^L}\sum_{h_\text{even}} (-1)^{\sum_{j=1}^L h_{2j}(h_{2j-1} + h_{2j+1})}(-1)^{1+h_{2r+1}+h_{2r}} \\
        &\qquad \qquad \times 
        \diagrambase
        {
            \def\x{15mm}
            \def\y{7.5mm}
            \draw[very thick, dotted] (-0.25*\x,0) -- (0*\x, 0);
            \draw[very thick] (0*\x,0) -- (1*\x,0) node[midway, above] {$h_{2r-2}$};
            \draw[very thick] (1*\x,0) -- (1*\x,1*\y);
            \draw[very thick] (1*\x,0) -- (2*\x,0) node[midway, above] {$\sigma$};
            \draw[very thick] (2*\x,0) -- (2*\x,1*\y);
            \draw[very thick] (2*\x,0) -- (3*\x,0) node[midway, above] {$h_{2r}$};
            \draw[very thick] (3*\x,0) -- (3*\x,1*\y);
            \draw[very thick] (3*\x,0) -- (3.5*\x,0) node[midway, above] {$\sigma$};
            \draw[very thick, purple] (3.5*\x,0) -- (3.5*\x,-1*\y) node[midway, left] {$\psi$};
            \draw[very thick] (3.5*\x,0) -- (4*\x,0) node[midway, above] {$\sigma$};
            \draw[very thick] (4*\x,0) -- (4*\x,1*\y);
            \draw[very thick] (4*\x,0) -- (5*\x,0) node[midway, above] {$h_{2r+2}$};
            \draw[very thick, dotted] (5*\x,0) -- (5.25*\x,0);
        }
    \end{aligned}
\end{equation}

\begin{equation} \label{eq:anyon_sigma-psilhb}
    \begin{aligned}
        \sigma_{\psi,\mathsf{LH}}^b|\phi\ket_\psi^b &= 
        \diagramcenter
        {
            \def\x{15mm}
            \def\y{7.5mm}
            \draw[very thick, dotted] (-0.25*\x,0) -- (0*\x, 0);
            \draw[very thick] (0*\x,0) -- (1*\x,0) node[midway, above] {$\sigma$};
            \draw[very thick] (1*\x,0) -- (1*\x,1*\y);
            \draw[very thick] (1*\x,0) -- (2*\x,0) node[midway, above] {$h_{2r-1}$};
            \draw[very thick] (2*\x,0) -- (2*\x,1*\y);
            \draw[very thick] (2*\x,0) -- (2.5*\x,0) node[midway, above] {$\sigma$};
            \draw[very thick] (2.5*\x,0) -- (3*\x,0) node[midway, above] {$\sigma$};
            \draw[very thick] (3*\x,0) -- (3*\x,1*\y);
            \draw[very thick] (3*\x,0) -- (4*\x,0) node[midway, above] {$h_{2r+1}$};
            \draw[very thick] (4*\x,0) -- (4*\x,1*\y);
            \draw[very thick] (4*\x,0) -- (5*\x,0) node[midway, above] {$\sigma$};
            \draw[very thick, dotted] (5*\x,0) -- (5.25*\x,0);
            \draw[very thick, purple] (2.5*\x,0) -- (2.5*\x,-0.5*\y);
            \draw[very thick, blue] (2.5*\x,-0.5*\y) -- (2.5*\x,-1*\y);
            \draw[very thick, purple] (2.5*\x,-1*\y) -- (2.5*\x,-1.5*\y);
            \draw[very thick, blue] (2.5*\x,-1*\y) -- (5*\x,-1*\y) node[midway, below] {$\sigma$};
            \draw[very thick, dotted, blue] (5*\x,-1*\y) -- (5.25*\x,-1*\y);
            \draw[very thick, blue] (0*\x,-0.5*\y) -- (2.5*\x,-0.5*\y) node[midway, below] {$\sigma$};
            \draw[very thick, dotted, blue] (-0.25*\x,-0.5*\y) -- (0*\x,-0.5*\y);
        } \\
        &= \frac{1}{\sqrt{2}^L}\sum_{h_\text{even}} (-1)^{\sum_{j=1}^L h_{2j}(h_{2j-1} + h_{2j+1})}(-1)^{1+h_{2r+1}+h_{2r}} \\
        &\qquad \qquad \times 
        \diagrambase
        {
            \def\x{15mm}
            \def\y{7.5mm}
            \draw[very thick, dotted] (-0.25*\x,0) -- (0*\x, 0);
            \draw[very thick] (0*\x,0) -- (1*\x,0) node[midway, above] {$h_{2r-2}$};
            \draw[very thick] (1*\x,0) -- (1*\x,1*\y);
            \draw[very thick] (1*\x,0) -- (1.5*\x,0) node[midway, above] {$\sigma$};
            \draw[very thick, purple] (1.5*\x,0) -- (1.5*\x,-1*\y) node[midway, left] {$\psi$};
            \draw[very thick] (1.5*\x,0) -- (2*\x,0) node[midway, above] {$\sigma$};
            \draw[very thick] (2*\x,0) -- (2*\x,1*\y);
            \draw[very thick] (2*\x,0) -- (3*\x,0) node[midway, above] {$h_{2r}$};
            \draw[very thick] (3*\x,0) -- (3*\x,1*\y);
            \draw[very thick] (3*\x,0) -- (4*\x,0) node[midway, above] {$\sigma$};
            \draw[very thick] (4*\x,0) -- (4*\x,1*\y);
            \draw[very thick] (4*\x,0) -- (5*\x,0) node[midway, above] {$h_{2r+2}$};
            \draw[very thick, dotted] (5*\x,0) -- (5.25*\x,0);
        }
    \end{aligned}
\end{equation}

\begin{equation} \label{eq:anyon_sigma-psirhd}
    \begin{aligned}
        \sigma_{\psi,\mathsf{RH}}^d |\phi\ket_\psi^d &= 
        \diagramcenter
        {
            \def\x{15mm}
            \def\y{7.5mm}
            \draw[very thick, dotted] (-0.25*\x,0) -- (0*\x, 0);
            \draw[very thick] (0*\x,0) -- (1*\x,0) node[midway, above] {$h_{2r-2}$};
            \draw[very thick] (1*\x,0) -- (1*\x,1*\y);
            \draw[very thick] (1*\x,0) -- (2*\x,0) node[midway, above] {$\sigma$};
            \draw[very thick] (2*\x,0) -- (2*\x,1*\y);
            \draw[very thick] (2*\x,0) -- (3*\x,0) node[midway, above] {$h_{2r}$};
            \draw[very thick] (3*\x,0) -- (3*\x,1*\y);
            \draw[very thick] (3*\x,0) -- (3.5*\x,0) node[midway, above] {$\sigma$};
            \draw[very thick] (3.5*\x,0) -- (4*\x,0) node[midway, above] {$\sigma$};
            \draw[very thick] (4*\x,0) -- (4*\x,1*\y);
            \draw[very thick] (4*\x,0) -- (5*\x,0) node[midway, above] {$h_{2r+2}$};
            \draw[very thick, dotted] (5*\x,0) -- (5.25*\x,0);
            \draw[very thick, purple] (3.5*\x,0) -- (3.5*\x,-0.5*\y);
            \draw[very thick, blue] (3.5*\x,-0.5*\y) -- (3.5*\x,-1.5*\y);
            \draw[very thick, purple] (3.5*\x,-1*\y) -- (3.5*\x,-1.5*\y);
            \draw[very thick, blue] (3.5*\x,-0.5*\y) -- (5*\x,-0.5*\y) node[midway, below] {$\sigma$};
            \draw[very thick, dotted, blue] (5*\x,-0.5*\y) -- (5.25*\x,-0.5*\y);
            \draw[very thick, blue] (0*\x,-1*\y) -- (3.5*\x,-1*\y) node[midway, below] {$\sigma$};
            \draw[very thick, dotted, blue] (-0.25*\x,-1*\y) -- (0*\x,-1*\y);
        } \\
        &= \frac{1}{\sqrt{2}^L} \sum_{h_\text{odd}}(-1)^{\sum_{j=1}^L h_{2j+1}(h_{2j}+h_{2j+2})} (-1)^{1+h_{2r+2}+h_{2r+1}} \\
        &\qquad \qquad \times 
        \diagrambase
        {
            \def\x{15mm}
            \def\y{7.5mm}
            \draw[very thick, dotted] (-0.25*\x,0) -- (0*\x, 0);
            \draw[very thick] (0*\x,0) -- (1*\x,0) node[midway, above] {$\sigma$};
            \draw[very thick] (1*\x,0) -- (1*\x,1*\y);
            \draw[very thick] (1*\x,0) -- (2*\x,0) node[midway, above] {$h_{2r-1}$};
            \draw[very thick] (2*\x,0) -- (2*\x,1*\y);
            \draw[very thick] (2*\x,0) -- (3*\x,0) node[midway, above] {$\sigma$};
            \draw[very thick] (3*\x,0) -- (3*\x,1*\y);
            \draw[very thick] (3*\x,0) -- (4*\x,0) node[midway, above] {$h_{2r+1}$};
            \draw[very thick] (4*\x,0) -- (4*\x,1*\y);
            \draw[very thick] (4*\x,0) -- (4.5*\x,0) node[midway, above] {$\sigma$};
            \draw[very thick, purple] (4.5*\x,0) -- (4.5*\x,-1*\y) node[midway, left] {$\psi$};
            \draw[very thick] (4.5*\x,0) -- (5*\x,0) node[midway, above] {$\sigma$};
            \draw[very thick, dotted] (5*\x,0) -- (5.25*\x,0);
        }
    \end{aligned}
\end{equation}

\begin{equation} \label{eq:anyon_sigma-psilhd}
    \begin{aligned}
        \sigma_{\psi,\mathsf{LH}}^d |\phi\ket_\psi^d &= 
        \diagramcenter
        {
            \def\x{15mm}
            \def\y{7.5mm}
            \draw[very thick, dotted] (-0.25*\x,0) -- (0*\x, 0);
            \draw[very thick] (0*\x,0) -- (1*\x,0) node[midway, above] {$h_{2r-2}$};
            \draw[very thick] (1*\x,0) -- (1*\x,1*\y);
            \draw[very thick] (1*\x,0) -- (2*\x,0) node[midway, above] {$\sigma$};
            \draw[very thick] (2*\x,0) -- (2*\x,1*\y);
            \draw[very thick] (2*\x,0) -- (3*\x,0) node[midway, above] {$h_{2r}$};
            \draw[very thick] (3*\x,0) -- (3*\x,1*\y);
            \draw[very thick] (3*\x,0) -- (3.5*\x,0) node[midway, above] {$\sigma$};
            \draw[very thick] (3.5*\x,0) -- (4*\x,0) node[midway, above] {$\sigma$};
            \draw[very thick] (4*\x,0) -- (4*\x,1*\y);
            \draw[very thick] (4*\x,0) -- (5*\x,0) node[midway, above] {$h_{2r+2}$};
            \draw[very thick, dotted] (5*\x,0) -- (5.25*\x,0);
            \draw[very thick, purple] (3.5*\x,0) -- (3.5*\x,-0.5*\y);
            \draw[very thick, blue] (3.5*\x,-0.5*\y) -- (3.5*\x,-1.5*\y);
            \draw[very thick, purple] (3.5*\x,-1*\y) -- (3.5*\x,-1.5*\y);
            \draw[very thick, blue] (3.5*\x,-1*\y) -- (5*\x,-1*\y) node[midway, below] {$\sigma$};
            \draw[very thick, dotted, blue] (5*\x,-1*\y) -- (5.25*\x,-1*\y);
            \draw[very thick, blue] (0*\x,-0.5*\y) -- (3.5*\x,-0.5*\y) node[midway, below] {$\sigma$};
            \draw[very thick, dotted, blue] (-0.25*\x,-0.5*\y) -- (0*\x,-0.5*\y);
        } \\
        &= \frac{1}{\sqrt{2}^L} \sum_{h_\text{odd}}(-1)^{\sum_{j=1}^L h_{2j-1}(h_{2j-2}+h_{2j})} (-1)^{1+h_{2r}+h_{2r+1}} \\
        &\qquad \qquad \times 
        \diagrambase
        {
            \def\x{15mm}
            \def\y{7.5mm}
            \draw[very thick, dotted] (-0.25*\x,0) -- (0*\x, 0);
            \draw[very thick] (0*\x,0) -- (1*\x,0) node[midway, above] {$\sigma$};
            \draw[very thick] (1*\x,0) -- (1*\x,1*\y);
            \draw[very thick] (1*\x,0) -- (2*\x,0) node[midway, above] {$h_{2r-1}$};
            \draw[very thick] (2*\x,0) -- (2*\x,1*\y);
            \draw[very thick] (2*\x,0) -- (2.5*\x,0) node[midway, above] {$\sigma$};
            \draw[very thick, purple] (2.5*\x,0) -- (2.5*\x,-1*\y) node[midway, left] {$\psi$};
            \draw[very thick] (2.5*\x,0) -- (3*\x,0) node[midway, above] {$\sigma$};
            \draw[very thick] (3*\x,0) -- (3*\x,1*\y);
            \draw[very thick] (3*\x,0) -- (4*\x,0) node[midway, above] {$h_{2r+1}$};
            \draw[very thick] (4*\x,0) -- (4*\x,1*\y);
            \draw[very thick] (4*\x,0) -- (4.5*\x,0) node[midway, above] {$\sigma$};
            \draw[very thick] (4.5*\x,0) -- (5*\x,0) node[midway, above] {$\sigma$};
            \draw[very thick, dotted] (5*\x,0) -- (5.25*\x,0);
        }
    \end{aligned}
\end{equation}

\subsubsection{$\mathcal{H}_\psi$ tensor-product Hilbert space sequential circuits}

\begin{equation}
    \eta_\psi = X_1 X_2 \cdots X_L
\end{equation}

\begin{equation} \label{eq:tphs_psi-psirhb}
    \psi^b_{\psi,\mathsf{RH}} = \psi^b_{\psi,\mathsf{LH}} = \psi^d_{\psi,\mathsf{RH}} =\psi^d_{\psi,\mathsf{LH}} = \psi_\psi =\eta_\psi 
\end{equation}

\begin{equation} \label{eq:tphs_sigma-psirhb}
    \sigma^b_{\psi,\mathsf{RH}} = -Z_r(\sigma^b_\mathbbm{1})Z_r 
\end{equation}

\begin{equation} \label{eq:tphs_sigma-psilhb}
    \sigma^b_{\psi,\mathsf{LH}} = Z_r(\sigma^b_\mathbbm{1})Z_r 
\end{equation}

\begin{equation} \label{eq:tphs_sigma-psirhd}
    \sigma^d_{\psi,\mathsf{RH}} = Z_r(\sigma^d_\mathbbm{1})Z_r 
\end{equation}

\begin{equation} \label{eq:tphs_sigma-psilhd}
    \sigma^d_{\psi,\mathsf{LH}} = -Z_r(\sigma^d_\mathbbm{1})Z_r 
\end{equation}

\subsubsection{$\mathcal{H}_\psi$ operator algebra}

\begin{equation}
    (\psi_\psi)^2 = \mathbbm{1}_\psi
\end{equation}

\begin{equation}
    \psi_\psi \sigma^b_{\psi,\mathsf{H}} = \sigma^b_{\psi,\mathsf{H}} \psi_\psi = -\sigma^b_{\psi,\mathsf{H}}
\end{equation}

\begin{equation}
    \sigma^d_{\psi,\mathsf{H_2}} \sigma^b_{\psi,\mathsf{H}_1} = 
    \begin{cases}
        -(\mathbbm{1}_\psi-\psi_\psi)\, , & \mathsf{H}_1 = \mathsf{H}_2 \\
        +(\mathbbm{1}_\psi-\psi_\psi)\, , & \mathsf{H}_1 \neq \mathsf{H}_2
    \end{cases} 
\end{equation}

\begin{equation}
    \sigma^b_{\psi,\mathsf{RH}}=-(\sigma^b_{\psi,\mathsf{RH}})^\dagger=-\sigma^b_{\psi,\mathsf{LH}}
\end{equation}


\subsubsection{$\mathcal{H}_\psi$ example Hamiltonians}
\begin{equation}\label{eq:H-psib}
    H^b_\psi = -\sum_{\substack{j=1 \\ j\neq r}}^{L} J_j Z_{j-1}Z_j - \sum_{j=1}^{L} g_j X_j + J_r Z_{r-1} Z_r
\end{equation}

\begin{equation}\label{eq:H-psid}
    H^d_\psi = -\sum_{\substack{j=1 \\ j\neq r}}^{L} J_j X_j - J_rX_r-\sum_{\substack{j=1 \\ j\neq r}}^{L} g_j Z_j Z_{j+1} + g_r Z_r Z_{r+1}\\
\end{equation}

\begin{equation}
    [H^b_\psi, \eta_\psi] = [H^d_\psi, \eta_\psi] = 0
\end{equation}

\subsection{$\sigma$-twisted Hilbert space ($\mathcal{H}_\sigma$)}

\subsubsection{$\mathcal{H}_\sigma$ anyon chain junction resolutions}

\begin{equation} \label{anyon_phi-sigmab} 
    |\phi\ket^b_{\sigma} = 
    \diagrambase
    {
        \def\x{15mm}
        \def\y{7.5mm}
        \draw[very thick, dotted] (-0.25*\x,0) -- (0*\x, 0);
        \draw[very thick] (0*\x,0) -- (1*\x,0) node[midway, above] {$\sigma$};
        \draw[very thick] (1*\x,0) -- (1*\x,1*\y);
        \draw[very thick] (1*\x,0) -- (2*\x,0) node[midway, above] {$h_{2r-1}$};
        \draw[very thick] (2*\x,0) -- (2*\x,1*\y);
        \draw[very thick] (2*\x,0) -- (3*\x,0) node[midway, above] {$\sigma$};
        \draw[very thick] (3*\x,0) -- (4*\x,0) node[midway, above] {$h_{2r+1}$};
        \draw[very thick] (4*\x,0) -- (4*\x,1*\y);
        \draw[very thick] (4*\x,0) -- (5*\x,0) node[midway, above] {$\sigma$};
        \draw[very thick, dotted] (5*\x,0) -- (5.25*\x,0);
        \draw[very thick, blue] (3*\x,0) -- (3*\x,-1*\y) node[midway, left] {$\sigma$};
    } 
\end{equation}

\begin{equation} \label{anyon_phi-sigmad}
    |\phi\ket^d_{\sigma} = 
    \diagrambase
    {
        \def\x{15mm}
        \def\y{7.5mm}
        \draw[very thick, dotted] (-0.25*\x,0) -- (0*\x, 0);
        \draw[very thick] (0*\x,0) -- (1*\x,0) node[midway, above] {$h_{2r-2}$};
        \draw[very thick] (1*\x,0) -- (1*\x,1*\y);
        \draw[very thick] (1*\x,0) -- (2*\x,0) node[midway, above] {$\sigma$};
        \draw[very thick] (2*\x,0) -- (2*\x,1*\y);
        \draw[very thick] (2*\x,0) -- (3*\x,0) node[midway, above] {$h_{2r}$};
        \draw[very thick] (3*\x,0) -- (4*\x,0) node[midway, above] {$\sigma$};
        \draw[very thick] (4*\x,0) -- (4*\x,1*\y);
        \draw[very thick] (4*\x,0) -- (5*\x,0) node[midway, above] {$h_{2r+2}$};
        \draw[very thick, dotted] (5*\x,0) -- (5.25*\x,0);
        \draw[very thick, blue] (3*\x,0) -- (3*\x,-1*\y) node[midway, left] {$\sigma$};
    } 
\end{equation}

\begin{equation} \label{eq:anyon_psi-sigmarhb} 
    \begin{aligned}
        \psi_{\sigma,\mathsf{RH}}^b|\phi\ket_\sigma^b &= 
        \diagramcenter
        {
            \def\x{15mm}
            \def\y{7.5mm}
            \draw[very thick, dotted] (-0.25*\x,0) -- (0*\x, 0);
            \draw[very thick] (0*\x,0) -- (1*\x,0) node[midway, above] {$\sigma$};
            \draw[very thick] (1*\x,0) -- (1*\x,1*\y);
            \draw[very thick] (1*\x,0) -- (2*\x,0) node[midway, above] {$h_{2r-1}$};
            \draw[very thick] (2*\x,0) -- (2*\x,1*\y);
            \draw[very thick] (2*\x,0) -- (3*\x,0) node[midway, above] {$\sigma$};
            \draw[very thick] (3*\x,0) -- (4*\x,0) node[midway, above] {$h_{2r+1}$};
            \draw[very thick] (4*\x,0) -- (4*\x,1*\y);
            \draw[very thick] (4*\x,0) -- (5*\x,0) node[midway, above] {$\sigma$};
            \draw[very thick, dotted] (5*\x,0) -- (5.25*\x,0);
            \draw[very thick, blue] (3*\x,0) -- (3*\x,-0.5*\y);
            \draw[very thick, blue] (3*\x,-0.5*\y) -- (3*\x,-1*\y);
            \draw[very thick, blue] (3*\x,-1*\y) -- (3*\x,-1.5*\y) node[near end, right] {$\sigma$};
            \draw[very thick, purple] (3*\x,-0.5*\y) -- (5*\x,-0.5*\y) node[midway, below] {$\psi$};
            \draw[very thick, dotted, purple] (5*\x,-0.5*\y) -- (5.25*\x,-0.5*\y);
            \draw[very thick, purple] (0*\x,-1*\y) -- (3*\x,-1*\y) node[midway, below] {$\psi$};
            \draw[very thick, dotted, purple] (-0.25*\x,-1*\y) -- (0*\x,-1*\y);
        } \\
        &= (-1)^{1+h_{2r+1}} 
        \diagrambase
        {
            \def\x{15mm}
            \def\y{7.5mm}
            \draw[very thick, dotted] (-0.25*\x,0) -- (0*\x, 0);
            \draw[very thick] (0*\x,0) -- (1*\x,0) node[midway, above] {$\sigma$};
            \draw[very thick] (1*\x,0) -- (1*\x,1*\y);
            \draw[very thick] (1*\x,0) -- (2*\x,0) node[midway, above] {\scriptsize $1+h_{2r-1}$};
            \draw[very thick] (2*\x,0) -- (2*\x,1*\y);
            \draw[very thick] (2*\x,0) -- (3*\x,0) node[midway, above] {$\sigma$};
            \draw[very thick] (3*\x,0) -- (4*\x,0) node[midway, above] {\scriptsize $1+h_{2r+1}$};
            \draw[very thick] (4*\x,0) -- (4*\x,1*\y);
            \draw[very thick] (4*\x,0) -- (5*\x,0) node[midway, above] {$\sigma$};
            \draw[very thick, dotted] (5*\x,0) -- (5.25*\x,0);
            \draw[very thick, blue] (3*\x,0) -- (3*\x,-1*\y) node[midway, left] {$\sigma$};
        }
    \end{aligned}
\end{equation}

\begin{equation} \label{eq:anyon_psi-sigmalhb}
    \begin{aligned}
        \psi_{\sigma,\mathsf{LH}}^b|\phi\ket_\sigma^b &= 
        \diagramcenter
        {
            \def\x{15mm}
            \def\y{7.5mm}
            \draw[very thick, dotted] (-0.25*\x,0) -- (0*\x, 0);
            \draw[very thick] (0*\x,0) -- (1*\x,0) node[midway, above] {$\sigma$};
            \draw[very thick] (1*\x,0) -- (1*\x,1*\y);
            \draw[very thick] (1*\x,0) -- (2*\x,0) node[midway, above] {$h_{2r-1}$};
            \draw[very thick] (2*\x,0) -- (2*\x,1*\y);
            \draw[very thick] (2*\x,0) -- (3*\x,0) node[midway, above] {$\sigma$};
            \draw[very thick] (3*\x,0) -- (4*\x,0) node[midway, above] {$h_{2r+1}$};
            \draw[very thick] (4*\x,0) -- (4*\x,1*\y);
            \draw[very thick] (4*\x,0) -- (5*\x,0) node[midway, above] {$\sigma$};
            \draw[very thick, dotted] (5*\x,0) -- (5.25*\x,0);
            \draw[very thick, blue] (3*\x,0) -- (3*\x,-0.5*\y);
            \draw[very thick, blue] (3*\x,-0.5*\y) -- (3*\x,-1*\y);
            \draw[very thick, blue] (3*\x,-1*\y) -- (3*\x,-1.5*\y) node[near end, right] {$\sigma$};
            \draw[very thick, purple] (3*\x,-1*\y) -- (5*\x,-1*\y) node[midway, below] {$\psi$};
            \draw[very thick, dotted, purple] (5*\x,-1*\y) -- (5.25*\x,-1*\y);
            \draw[very thick, purple] (0*\x,-0.5*\y) -- (3*\x,-0.5*\y) node[midway, below] {$\psi$};
            \draw[very thick, dotted, purple] (-0.25*\x,-0.5*\y) -- (0*\x,-0.5*\y);
        } \\
        &= (-1)^{h_{2r+1}} 
        \diagrambase
        {
            \def\x{15mm}
            \def\y{7.5mm}
            \draw[very thick, dotted] (-0.25*\x,0) -- (0*\x, 0);
            \draw[very thick] (0*\x,0) -- (1*\x,0) node[midway, above] {$\sigma$};
            \draw[very thick] (1*\x,0) -- (1*\x,1*\y);
            \draw[very thick] (1*\x,0) -- (2*\x,0) node[midway, above] {\scriptsize $1+h_{2r-1}$};
            \draw[very thick] (2*\x,0) -- (2*\x,1*\y);
            \draw[very thick] (2*\x,0) -- (3*\x,0) node[midway, above] {$\sigma$};
            \draw[very thick] (3*\x,0) -- (4*\x,0) node[midway, above] {\scriptsize $1+h_{2r+1}$};
            \draw[very thick] (4*\x,0) -- (4*\x,1*\y);
            \draw[very thick] (4*\x,0) -- (5*\x,0) node[midway, above] {$\sigma$};
            \draw[very thick, dotted] (5*\x,0) -- (5.25*\x,0);
            \draw[very thick, blue] (3*\x,0) -- (3*\x,-1*\y) node[midway, left] {$\sigma$};
        }
    \end{aligned}
\end{equation}

\begin{equation} \label{eq:anyon_psi-sigmarhd}
    \begin{aligned}
        \psi_{\sigma,\mathsf{RH}}^d|\phi\ket_\sigma^d &= 
        \diagramcenter
        {
            \def\x{15mm}
            \def\y{7.5mm}
            \draw[very thick, dotted] (-0.25*\x,0) -- (0*\x, 0);
            \draw[very thick] (0*\x,0) -- (1*\x,0) node[midway, above] {$h_{2r-2}$};
            \draw[very thick] (1*\x,0) -- (1*\x,1*\y);
            \draw[very thick] (1*\x,0) -- (2*\x,0) node[midway, above] {$\sigma$};
            \draw[very thick] (2*\x,0) -- (2*\x,1*\y);
            \draw[very thick] (2*\x,0) -- (3*\x,0) node[midway, above] {$h_{2r}$};
            \draw[very thick] (3*\x,0) -- (4*\x,0) node[midway, above] {$\sigma$};
            \draw[very thick] (4*\x,0) -- (4*\x,1*\y);
            \draw[very thick] (4*\x,0) -- (5*\x,0) node[midway, above] {$h_{2r+2}$};
            \draw[very thick, dotted] (5*\x,0) -- (5.25*\x,0);
            \draw[very thick, blue] (3*\x,0) -- (3*\x,-0.5*\y);
            \draw[very thick, blue] (3*\x,-0.5*\y) -- (3*\x,-1*\y);
            \draw[very thick, blue] (3*\x,-1*\y) -- (3*\x,-1.5*\y) node[near end, right] {$\sigma$};
            \draw[very thick, purple] (3*\x,-0.5*\y) -- (5*\x,-0.5*\y) node[midway, below] {$\psi$};
            \draw[very thick, dotted, purple] (5*\x,-0.5*\y) -- (5.25*\x,-0.5*\y);
            \draw[very thick, purple] (0*\x,-1*\y) -- (3*\x,-1*\y) node[midway, below] {$\psi$};
            \draw[very thick, dotted, purple] (-0.25*\x,-1*\y) -- (0*\x,-1*\y);
        } \\
        &= (-1)^{h_{2r}} 
        \diagrambase
        {
            \def\x{15mm}
            \def\y{7.5mm}
            \draw[very thick, dotted] (-0.25*\x,0) -- (0*\x, 0);
            \draw[very thick] (0*\x,0) -- (1*\x,0) node[midway, above] {\scriptsize $1+h_{2r-2}$};
            \draw[very thick] (1*\x,0) -- (1*\x,1*\y);
            \draw[very thick] (1*\x,0) -- (2*\x,0) node[midway, above] {$\sigma$};
            \draw[very thick] (2*\x,0) -- (2*\x,1*\y);
            \draw[very thick] (2*\x,0) -- (3*\x,0) node[midway, above] {\scriptsize $1+h_{2r}$};
            \draw[very thick] (3*\x,0) -- (4*\x,0) node[midway, above] {$\sigma$};
            \draw[very thick] (4*\x,0) -- (4*\x,1*\y);
            \draw[very thick] (4*\x,0) -- (5*\x,0) node[midway, above] {\scriptsize $1+h_{2r+2}$};
            \draw[very thick, dotted] (5*\x,0) -- (5.25*\x,0);
            \draw[very thick, blue] (3*\x,0) -- (3*\x,-1*\y) node[midway, left] {$\sigma$};
        }
    \end{aligned}
\end{equation}

\begin{equation} \label{eq:anyon_psi-sigmalhd}
    \begin{aligned}
        \psi_{\sigma,\mathsf{LH}}^d|\phi\ket_\sigma^d &= 
        \diagramcenter
        {
            \def\x{15mm}
            \def\y{7.5mm}
            \draw[very thick, dotted] (-0.25*\x,0) -- (0*\x, 0);
            \draw[very thick] (0*\x,0) -- (1*\x,0) node[midway, above] {$h_{2r-2}$};
            \draw[very thick] (1*\x,0) -- (1*\x,1*\y);
            \draw[very thick] (1*\x,0) -- (2*\x,0) node[midway, above] {$\sigma$};
            \draw[very thick] (2*\x,0) -- (2*\x,1*\y);
            \draw[very thick] (2*\x,0) -- (3*\x,0) node[midway, above] {$h_{2r}$};
            \draw[very thick] (3*\x,0) -- (4*\x,0) node[midway, above] {$\sigma$};
            \draw[very thick] (4*\x,0) -- (4*\x,1*\y);
            \draw[very thick] (4*\x,0) -- (5*\x,0) node[midway, above] {$h_{2r+2}$};
            \draw[very thick, dotted] (5*\x,0) -- (5.25*\x,0);
            \draw[very thick, blue] (3*\x,0) -- (3*\x,-0.5*\y);
            \draw[very thick, blue] (3*\x,-0.5*\y) -- (3*\x,-1*\y);
            \draw[very thick, blue] (3*\x,-1*\y) -- (3*\x,-1.5*\y) node[near end, right] {$\sigma$};
            \draw[very thick, purple] (3*\x,-1*\y) -- (5*\x,-1*\y) node[midway, below] {$\psi$};
            \draw[very thick, dotted, purple] (5*\x,-1*\y) -- (5.25*\x,-1*\y);
            \draw[very thick, purple] (0*\x,-0.5*\y) -- (3*\x,-0.5*\y) node[midway, below] {$\psi$};
            \draw[very thick, dotted, purple] (-0.25*\x,-0.5*\y) -- (0*\x,-0.5*\y);
        } \\
        &= (-1)^{1+h_{2r}} 
        \diagrambase
        {
            \def\x{15mm}
            \def\y{7.5mm}
            \draw[very thick, dotted] (-0.25*\x,0) -- (0*\x, 0);
            \draw[very thick] (0*\x,0) -- (1*\x,0) node[midway, above] {\scriptsize $1+h_{2r-2}$};
            \draw[very thick] (1*\x,0) -- (1*\x,1*\y);
            \draw[very thick] (1*\x,0) -- (2*\x,0) node[midway, above] {$\sigma$};
            \draw[very thick] (2*\x,0) -- (2*\x,1*\y);
            \draw[very thick] (2*\x,0) -- (3*\x,0) node[midway, above] {\scriptsize $1+h_{2r}$};
            \draw[very thick] (3*\x,0) -- (4*\x,0) node[midway, above] {$\sigma$};
            \draw[very thick] (4*\x,0) -- (4*\x,1*\y);
            \draw[very thick] (4*\x,0) -- (5*\x,0) node[midway, above] {\scriptsize $1+h_{2r+2}$};
            \draw[very thick, dotted] (5*\x,0) -- (5.25*\x,0);
            \draw[very thick, blue] (3*\x,0) -- (3*\x,-1*\y) node[midway, left] {$\sigma$};
        }
    \end{aligned}
\end{equation}

\begin{equation} \label{eq:anyon_sigma-sigmarhb}
    \begin{aligned}
        \sigma_{\sigma,\mathsf{RH},\epsilon}^b|\phi\ket_\sigma^b &= 
        \diagramcenter
        {
            \def\x{15mm}
            \def\y{7.5mm}
            \draw[very thick, dotted] (-0.25*\x,0) -- (0*\x, 0);
            \draw[very thick] (0*\x,0) -- (1*\x,0) node[midway, above] {$\sigma$};
            \draw[very thick] (1*\x,0) -- (1*\x,1*\y);
            \draw[very thick] (1*\x,0) -- (2*\x,0) node[midway, above] {$h_{2r-1}$};
            \draw[very thick] (2*\x,0) -- (2*\x,1*\y);
            \draw[very thick] (2*\x,0) -- (3*\x,0) node[midway, above] {$\sigma$};
            \draw[very thick] (3*\x,0) -- (4*\x,0) node[midway, above] {$h_{2r+1}$};
            \draw[very thick] (4*\x,0) -- (4*\x,1*\y);
            \draw[very thick] (4*\x,0) -- (5*\x,0) node[midway, above] {$\sigma$};
            \draw[very thick, dotted] (5*\x,0) -- (5.25*\x,0);
            \draw[very thick, blue] (3*\x,0) -- (3*\x,-0.5*\y);
            \draw[very thick, brown] (3*\x,-0.5*\y) -- (3*\x,-1*\y) node[midway, right] {$\epsilon$};
            \draw[very thick, blue] (3*\x,-1*\y) -- (3*\x,-1.5*\y) node[near end, right] {$\sigma$};
            \draw[very thick, blue] (3*\x,-0.5*\y) -- (5*\x,-0.5*\y) node[midway, below] {$\sigma$};
            \draw[very thick, dotted, blue] (5*\x,-0.5*\y) -- (5.25*\x,-0.5*\y);
            \draw[very thick, blue] (0*\x,-1*\y) -- (3*\x,-1*\y) node[midway, below] {$\sigma$};
            \draw[very thick, dotted, blue] (-0.25*\x,-1*\y) -- (0*\x,-1*\y);
        } \\
        &= \frac{1}{\sqrt{2}^L}\sum_{h_\text{even}}(-1)^{\sum_{j=1;j\neq r}^L h_{2j}(h_{2j-1} + h_{2j+1})}(-1)^{h_{2r}h_{2r-1}}(-1)^{\epsilon(h_{2r+1}+h_{2r})} \\
        &\qquad \qquad \times
        \diagrambase
        {
            \def\x{15mm}
            \def\y{7.5mm}
            \draw[very thick, dotted] (-0.25*\x,0) -- (0*\x, 0);
            \draw[very thick] (0*\x,0) -- (1*\x,0) node[midway, above] {$h_{2r-2}$};
            \draw[very thick] (1*\x,0) -- (1*\x,1*\y);
            \draw[very thick] (1*\x,0) -- (2*\x,0) node[midway, above] {$\sigma$};
            \draw[very thick] (2*\x,0) -- (2*\x,1*\y);
            \draw[very thick] (2*\x,0) -- (3*\x,0) node[midway, above] {$h_{2r}$};
            \draw[very thick] (3*\x,0) -- (4*\x,0) node[midway, above] {$\sigma$};
            \draw[very thick] (4*\x,0) -- (4*\x,1*\y);
            \draw[very thick] (4*\x,0) -- (5*\x,0) node[midway, above] {$h_{2r+2}$};
            \draw[very thick, dotted] (5*\x,0) -- (5.25*\x,0);
            \draw[very thick, blue] (3*\x,0) -- (3*\x,-1*\y) node[midway, left] {$\sigma$};
        }
    \end{aligned}
\end{equation}

\begin{equation} \label{eq:anyon_sigma-sigmalhb}
    \begin{aligned}
        \sigma_{\sigma,\mathsf{LH},\epsilon}^b|\phi\ket_\sigma^b &= 
        \diagramcenter
        {
            \def\x{15mm}
            \def\y{7.5mm}
            \draw[very thick, dotted] (-0.25*\x,0) -- (0*\x, 0);
            \draw[very thick] (0*\x,0) -- (1*\x,0) node[midway, above] {$\sigma$};
            \draw[very thick] (1*\x,0) -- (1*\x,1*\y);
            \draw[very thick] (1*\x,0) -- (2*\x,0) node[midway, above] {$h_{2r-1}$};
            \draw[very thick] (2*\x,0) -- (2*\x,1*\y);
            \draw[very thick] (2*\x,0) -- (3*\x,0) node[midway, above] {$\sigma$};
            \draw[very thick] (3*\x,0) -- (4*\x,0) node[midway, above] {$h_{2r+1}$};
            \draw[very thick] (4*\x,0) -- (4*\x,1*\y);
            \draw[very thick] (4*\x,0) -- (5*\x,0) node[midway, above] {$\sigma$};
            \draw[very thick, dotted] (5*\x,0) -- (5.25*\x,0);
            \draw[very thick, blue] (3*\x,0) -- (3*\x,-0.5*\y);
            \draw[very thick, brown] (3*\x,-0.5*\y) -- (3*\x,-1*\y) node[midway, right] {$\epsilon$};
            \draw[very thick, blue] (3*\x,-1*\y) -- (3*\x,-1.5*\y) node[near end, right] {$\sigma$};
            \draw[very thick, blue] (3*\x,-1*\y) -- (5*\x,-1*\y) node[midway, below] {$\sigma$};
            \draw[very thick, dotted, blue] (5*\x,-1*\y) -- (5.25*\x,-1*\y);
            \draw[very thick, blue] (0*\x,-0.5*\y) -- (3*\x,-0.5*\y) node[midway, below] {$\sigma$};
            \draw[very thick, dotted, blue] (-0.25*\x,-0.5*\y) -- (0*\x,-0.5*\y);
        }  \\
        &= \frac{1}{\sqrt{2}^{L-1}}\sum_{\substack{h_\text{even}; \\ h_{2r}=\epsilon+h_{2r+1}}}(-1)^{\sum_{j=1;j\neq r}^L h_{2j}(h_{2j-1} + h_{2j+1})}(-1)^{h_{2r-1}(\epsilon+h_{2r+1})} \\
        &\qquad \qquad \times
        \diagrambase
        {
            \def\x{15mm}
            \def\y{7.5mm}
            \draw[very thick, dotted] (-0.25*\x,0) -- (0*\x, 0);
            \draw[very thick] (0*\x,0) -- (1*\x,0) node[midway, above] {$h_{2r-2}$};
            \draw[very thick] (1*\x,0) -- (1*\x,1*\y);
            \draw[very thick] (1*\x,0) -- (2*\x,0) node[midway, above] {$\sigma$};
            \draw[very thick] (2*\x,0) -- (2*\x,1*\y);
            \draw[very thick] (2*\x,0) -- (3*\x,0) node[midway, above] {\scriptsize $\epsilon+h_{2r+1}$};
            \draw[very thick] (3*\x,0) -- (4*\x,0) node[midway, above] {$\sigma$};
            \draw[very thick] (4*\x,0) -- (4*\x,1*\y);
            \draw[very thick] (4*\x,0) -- (5*\x,0) node[midway, above] {$h_{2r+2}$};
            \draw[very thick, dotted] (5*\x,0) -- (5.25*\x,0);
            \draw[very thick, blue] (3*\x,0) -- (3*\x,-1*\y) node[midway, left] {$\sigma$};
        }
    \end{aligned}
\end{equation}

\begin{equation} \label{eq:anyon_sigma-sigmarhd}
    \begin{aligned}
        \sigma_{\sigma,\mathsf{RH},\epsilon}^d|\phi\ket_\sigma^d &= 
        \diagramcenter
        {
            \def\x{15mm}
            \def\y{7.5mm}
            \draw[very thick, dotted] (-0.25*\x,0) -- (0*\x, 0);
            \draw[very thick] (0*\x,0) -- (1*\x,0) node[midway, above] {$h_{2r-2}$};
            \draw[very thick] (1*\x,0) -- (1*\x,1*\y);
            \draw[very thick] (1*\x,0) -- (2*\x,0) node[midway, above] {$\sigma$};
            \draw[very thick] (2*\x,0) -- (2*\x,1*\y);
            \draw[very thick] (2*\x,0) -- (3*\x,0) node[midway, above] {$h_{2r}$};
            \draw[very thick] (3*\x,0) -- (4*\x,0) node[midway, above] {$\sigma$};
            \draw[very thick] (4*\x,0) -- (4*\x,1*\y);
            \draw[very thick] (4*\x,0) -- (5*\x,0) node[midway, above] {$h_{2r+2}$};
            \draw[very thick, dotted] (5*\x,0) -- (5.25*\x,0);
            \draw[very thick, blue] (3*\x,0) -- (3*\x,-0.5*\y);
            \draw[very thick, brown] (3*\x,-0.5*\y) -- (3*\x,-1*\y) node[midway, right] {$\epsilon$};
            \draw[very thick, blue] (3*\x,-1*\y) -- (3*\x,-1.5*\y) node[near end, right] {$\sigma$};
            \draw[very thick, blue] (3*\x,-0.5*\y) -- (5*\x,-0.5*\y) node[midway, below] {$\sigma$};
            \draw[very thick, dotted, blue] (5*\x,-0.5*\y) -- (5.25*\x,-0.5*\y);
            \draw[very thick, blue] (0*\x,-1*\y) -- (3*\x,-1*\y) node[midway, below] {$\sigma$};
            \draw[very thick, dotted, blue] (-0.25*\x,-1*\y) -- (0*\x,-1*\y);
        } \\
        &= \frac{1}{\sqrt{2}^{L-1}}\sum_{\substack{h_\text{odd}; \\ h_{2r+1}=\epsilon+h_{2r}}}(-1)^{\sum_{j=1;j\neq r}^{L} h_{2j+1}(h_{2j}+h_{2j+2})}(-1)^{h_{2r+2}(\epsilon+h_{2r})} \\
        &\qquad \quad \times 
        \diagrambase
        {
            \def\x{15mm}
            \def\y{7.5mm}
            \draw[very thick, dotted] (-0.25*\x,0) -- (0*\x, 0);
            \draw[very thick] (0*\x,0) -- (1*\x,0) node[midway, above] {$\sigma$};
            \draw[very thick] (1*\x,0) -- (1*\x,1*\y);
            \draw[very thick] (1*\x,0) -- (2*\x,0) node[midway, above] {$h_{2r-1}$};
            \draw[very thick] (2*\x,0) -- (2*\x,1*\y);
            \draw[very thick] (2*\x,0) -- (3*\x,0) node[midway, above] {$\sigma$};
            \draw[very thick] (3*\x,0) -- (4*\x,0) node[midway, above] {\scriptsize $\epsilon + h_{2r}$};
            \draw[very thick] (4*\x,0) -- (4*\x,1*\y);
            \draw[very thick] (4*\x,0) -- (5*\x,0) node[midway, above] {$\sigma$};
            \draw[very thick, dotted] (5*\x,0) -- (5.25*\x,0);
            \draw[very thick, blue] (3*\x,0) -- (3*\x,-1*\y) node[midway, left] {$\sigma$};
        }
    \end{aligned}
\end{equation}

\begin{equation} \label{eq:anyon_sigma-sigmalhd}
    \begin{aligned}
        \sigma_{\sigma,\mathsf{LH},\epsilon}^d|\phi\ket_\sigma^d &= 
        \diagramcenter
        {
            \def\x{15mm}
            \def\y{7.5mm}
            \draw[very thick, dotted] (-0.25*\x,0) -- (0*\x, 0);
            \draw[very thick] (0*\x,0) -- (1*\x,0) node[midway, above] {$h_{2r-2}$};
            \draw[very thick] (1*\x,0) -- (1*\x,1*\y);
            \draw[very thick] (1*\x,0) -- (2*\x,0) node[midway, above] {$\sigma$};
            \draw[very thick] (2*\x,0) -- (2*\x,1*\y);
            \draw[very thick] (2*\x,0) -- (3*\x,0) node[midway, above] {$h_{2r}$};
            \draw[very thick] (3*\x,0) -- (4*\x,0) node[midway, above] {$\sigma$};
            \draw[very thick] (4*\x,0) -- (4*\x,1*\y);
            \draw[very thick] (4*\x,0) -- (5*\x,0) node[midway, above] {$h_{2r+2}$};
            \draw[very thick, dotted] (5*\x,0) -- (5.25*\x,0);
            \draw[very thick, blue] (3*\x,0) -- (3*\x,-0.5*\y);
            \draw[very thick, brown] (3*\x,-0.5*\y) -- (3*\x,-1*\y) node[midway, right] {$\epsilon$};
            \draw[very thick, blue] (3*\x,-1*\y) -- (3*\x,-1.5*\y) node[near end, right] {$\sigma$};
            \draw[very thick, blue] (3*\x,-1*\y) -- (5*\x,-1*\y) node[midway, below] {$\sigma$};
            \draw[very thick, dotted, blue] (5*\x,-1*\y) -- (5.25*\x,-1*\y);
            \draw[very thick, blue] (0*\x,-0.5*\y) -- (3*\x,-0.5*\y) node[midway, below] {$\sigma$};
            \draw[very thick, dotted, blue] (-0.25*\x,-0.5*\y) -- (0*\x,-0.5*\y);
        } \\
        &= \frac{1}{\sqrt{2}^{L}}\sum_{h_\text{odd}}(-1)^{\sum_{j=1;j\neq r}^{L} h_{2j+1}(h_{2j}+h_{2j+2})}(-1)^{h_{2r+2}h_{2r+1} + \epsilon(h_{2r} + h_{2r+1})} \\
        &\qquad \quad \times 
        \diagrambase
        {
            \def\x{15mm}
            \def\y{7.5mm}
            \draw[very thick, dotted] (-0.25*\x,0) -- (0*\x, 0);
            \draw[very thick] (0*\x,0) -- (1*\x,0) node[midway, above] {$\sigma$};
            \draw[very thick] (1*\x,0) -- (1*\x,1*\y);
            \draw[very thick] (1*\x,0) -- (2*\x,0) node[midway, above] {$h_{2r-1}$};
            \draw[very thick] (2*\x,0) -- (2*\x,1*\y);
            \draw[very thick] (2*\x,0) -- (3*\x,0) node[midway, above] {$\sigma$};
            \draw[very thick] (3*\x,0) -- (4*\x,0) node[midway, above] {$h_{2r+1}$};
            \draw[very thick] (4*\x,0) -- (4*\x,1*\y);
            \draw[very thick] (4*\x,0) -- (5*\x,0) node[midway, above] {$\sigma$};
            \draw[very thick, dotted] (5*\x,0) -- (5.25*\x,0);
            \draw[very thick, blue] (3*\x,0) -- (3*\x,-1*\y) node[midway, left] {$\sigma$};
        }
    \end{aligned}
\end{equation}

\subsubsection{$\mathcal{H}_\sigma$ tensor-product Hilbert space sequential circuits}

\begin{equation}
    \eta_\sigma = Z_r(X_1 X_2 \cdots X_L)
\end{equation}

\begin{equation}
    \psi_{\sigma,\mathsf{RH}}^b = \eta_\sigma
\end{equation}

\begin{equation}
    \psi_{\sigma,\mathsf{LH}}^b = -\eta_\sigma =(\eta_\sigma)^\dagger
\end{equation}

\begin{equation}
    \psi_{\sigma,\mathsf{RH}}^d = -\eta_\sigma =(\eta_\sigma)^\dagger
\end{equation}

\begin{equation}
    \psi_{\sigma,\mathsf{LH}}^d = \eta_\sigma
\end{equation}

\begin{equation}
    \begin{aligned}
        \sigma_{\sigma,\mathsf{RH},\epsilon}^b &= T_\rightarrow Z_{r-1}^\epsilon (H_{r-1} CZ_{r-1, r-2})(H_{r-2} CZ_{r-2, r-3})\cdots(H_{r+1}CZ_{r+1, r})(H_r)Z_r^\epsilon \\
        &= T_\rightarrow Z_{r-1}^\epsilon D_\mathsf{RH}(r) H_r Z_r^\epsilon
    \end{aligned}
\end{equation}

\begin{equation}
    \begin{aligned}
        \sigma_{\sigma,\mathsf{LH},\epsilon}^b &= Z_{r+1}^\epsilon(CZ_{r,r+1})(H_{r+1}CZ_{r+1,r+2})(H_{r+2}CZ_{r+2,r+3})\cdots(H_{r-1}CZ_{r-1,r})X_r^\epsilon \\
        &= Z_{r+1}^\epsilon CZ_{r,r+1} D_\mathsf{LH}(r)X_r^\epsilon
    \end{aligned}
\end{equation}

\begin{equation}
    \begin{aligned}
        \sigma_{\sigma,\mathsf{RH},\epsilon}^d &= Z_{r-1}^\epsilon(CZ_{r,r-1})(H_{r-1}CZ_{r-1,r-2})\cdots(H_{r+2}CZ_{r+2,r+1})(H_{r+1}CZ_{r+1,r})X_r^\epsilon \\
        &= Z_{r-1}^\epsilon CZ_{r,r-1} D_\mathsf{RH}(r) X_r^\epsilon
    \end{aligned}
\end{equation}

\begin{equation}
    \begin{aligned}
        \sigma_{\sigma,\mathsf{LH},\epsilon}^d &= T_\leftarrow Z_{r+1}^\epsilon (H_{r+1}CZ_{r+1,r+2})(H_{r+2}CZ_{r+2,r+3})\cdots(H_{r-1}CZ_{r-1,r})(H_r)Z_r^\epsilon \\
        &= T_\leftarrow Z_{r+1}^\epsilon D_\mathsf{LH}(r) H_r Z_r^\epsilon
    \end{aligned}
\end{equation}

In the last four equations we use 

\begin{equation}
    D_{\mathsf{RH}}(r) = (H_{r-1} CZ_{r-1, r-2})(H_{r-2} CZ_{r-2, r-3})\cdots(H_{r+1}CZ_{r+1, r})
\end{equation}

\begin{equation}
    D_{\mathsf{LH}}(r) = (H_{r+1}CZ_{r+1,r+2})(H_{r+2}CZ_{r+2,r+3})\cdots(H_{r-1}CZ_{r-1,r})\, .
\end{equation}


\subsubsection{$\mathcal{H}_\sigma$ operator algebra and operator mapping}

\begin{equation}
    \psi^b_{\sigma,\mathsf{H}_2} \psi^b_{\sigma,\mathsf{H}_1} = 
    \begin{cases}
        -\mathbbm{1}_\sigma\, ,  &\mathsf{H}_1 = \mathsf{H}_2 \\
        +\mathbbm{1}_\sigma\, ,  &\mathsf{H}_1 \neq \mathsf{H}_2
    \end{cases}
\end{equation}

\begin{equation}
    \psi^d_{\sigma,\mathsf{H}_2} \sigma^b_{\sigma,\mathsf{H}_1,\epsilon} = \sigma^b_{\sigma,\mathsf{H}_1,\epsilon} \psi^b_{\sigma,\mathsf{H}_2} 
    =
    \begin{cases}
        -(-1)^\epsilon \sigma^b_{\sigma,\mathsf{H}_1,1+\epsilon}\, , &\mathsf{H}_1 = \mathsf{H}_2 \\
        +(-1)^\epsilon \sigma^b_{\sigma,\mathsf{H}_1,1+\epsilon}\, , &\mathsf{H}_1 \neq \mathsf{H}_2 \, ,
    \end{cases}
\end{equation}

\begin{equation}
    \sigma^d_{\sigma,\mathsf{H}_2,\epsilon_2} \sigma^b_{\sigma,\mathsf{H}_1,\epsilon_1} 
    =
    \begin{cases}
        \frac{1}{\sqrt{2}}(-1)^{\epsilon_1 \epsilon_2}\lp[\mathbbm{1}_\sigma + (-1)^{\epsilon_1 + \epsilon_2} \psi^b_{\sigma,\mathsf{H}_1}\rp] , & \mathsf{H}_1 = \mathsf{H}_2 \\ 
        (\psi^b_{\sigma,\mathsf{H}_2})^{\epsilon_1 - \epsilon_1 \epsilon_2} + (\psi^b_{\sigma,\mathsf{H}_1})^{\epsilon_2 - \epsilon_1 \epsilon_2} - \mathbbm{1}_\sigma \, , & \mathsf{H}_1 \neq \mathsf{H}_2 \, . 
    \end{cases}
\end{equation}

We also include the mapping of various Pauli operators under the $\sigma_\sigma$ operators: 
\begin{table}[H]
    \centering
    \renewcommand{\arraystretch}{1.2}
    \begin{tabular}{|c|c|c|c|c|c|c|} \hline
         \multirow{2}{*}{$\sigma$} & \multicolumn{2}{|c|}{BULK ($j\neq r$)} & \multicolumn{4}{|c|}{BOUNDARY} \\ \cline{2-7} 
         & $\sigma X_j \sigma^\dagger$ & $\sigma Z_{j-1} Z_j \sigma^\dagger$ & $\sigma X_r \sigma^\dagger$ & $\sigma Z_r \sigma^\dagger$ & $\sigma Z_{r-1} Z_r \sigma^\dagger$ & $\sigma Z_{r-1} X_r \sigma^\dagger$ \\ \hline
         $\sigma^b_{\sigma,\mathsf{RH},\epsilon}$ & $Z_j Z_{j+1}$ & $X_{j}$ & $(-1)^\epsilon Z_{r+1}$ & $(-1)^\epsilon Z_r \eta_\sigma$ & $-i Y_r \eta_\sigma$ & $X_r Z_{r+1}$ \\
         $\sigma^b_{\sigma,\mathsf{LH},\epsilon}$ & $Z_j Z_{j+1}$ & $X_{j}$ & $(-1)^\epsilon \eta_\sigma Z_{r+1}$ & $(-1)^\epsilon Z_r$ & $-i Y_r \eta_\sigma$ & $X_r Z_{r+1}$ \\ \hline
    \end{tabular}
    \caption{Operator map under $\sigma_\sigma^b$}
    \label{tab:tab1}
\end{table}

\begin{table}[H]
    \centering
    \renewcommand{\arraystretch}{1.2}
    \begin{tabular}{|c|c|c|c|c|c|c|} \hline
         \multirow{2}{*}{$\sigma$} & \multicolumn{2}{|c|}{BULK ($j\neq r$)} & \multicolumn{4}{|c|}{BOUNDARY} \\ \cline{2-7} 
         & $\sigma X_j \sigma^\dagger$ & $\sigma Z_j Z_{j+1} \sigma^\dagger$ & $\sigma X_r \sigma^\dagger$ & $\sigma Z_r \sigma^\dagger$ & $\sigma Z_r Z_{r+1} \sigma^\dagger$ & $\sigma X_r Z_{r+1} \sigma^\dagger$ \\ \hline
         $\sigma^d_{\sigma,\mathsf{RH},\epsilon}$ & $Z_{j-1} Z_j$ & $X_j$ & $(-1)^\epsilon \eta_\sigma Z_{r-1}$ & $(-1)^\epsilon Z_r $ & $-i Y_r \eta_\sigma$ & $Z_{r-1} X_r $ \\
         $\sigma^d_{\sigma,\mathsf{LH},\epsilon}$ & $Z_{j-1} Z_j$ & $X_j$ & $(-1)^\epsilon Z_{r-1}$ & $(-1)^\epsilon Z_r \eta_\sigma$ & $-i Y_r \eta_\sigma$ & $Z_{r-1} X_r $ \\ \hline
    \end{tabular}
    \caption{Operator map under $\sigma_\sigma^d$}
    \label{tab:table1}
\end{table}

\subsubsection{$\mathcal{H}_\sigma$ example Hamiltonians}
\begin{equation}\label{eq:HbsigmaS}
    H^b_\sigma =-\sum_{\substack{j=1 \\ j\neq r}}^{L} J_j Z_{j-1}Z_j - \sum_{\substack{j=1 \\ j\neq r}}^{L} g_j X_j - J_r Z_{r-1} X_r
\end{equation}

\begin{equation}\label{eq:HdsigmaS}
    H^d_\sigma = -\sum_{\substack{j=1 \\ j\neq r}}^{L} J_j X_j - \sum_{\substack{j=1 \\ j\neq r}}^{L} g_j Z_j Z_{j+1} - J_r X_r Z_{r+1}
\end{equation}
\begin{equation}
    [H^b_\sigma, \eta_\sigma] = [H^d_\sigma, \eta_\sigma] = 0
\end{equation}

\section{Representative Derivations}
\subsection{Derivation of $\sigma_{\sigma, \mathsf{RH},\epsilon}$ in $\mathcal{H}_\sigma^b$}

In this section and the next we provide an example of how we establish the correspondence between a given junction resolution on the anyon chain with a sequential circuit in a tensor-product Hilbert space.

Consider 
\begin{equation}
    \begin{aligned}
        \sigma_{\sigma,\mathsf{RH},\epsilon}^b|\phi\ket_\sigma^b &= 
        \diagramcenter
        {
            \def\x{15mm}
            \def\y{7.5mm}
            \draw[very thick, dotted] (-0.25*\x,0) -- (0*\x, 0);
            \draw[very thick] (0*\x,0) -- (1*\x,0) node[midway, above] {$\sigma$};
            \draw[very thick] (1*\x,0) -- (1*\x,1*\y);
            \draw[very thick] (1*\x,0) -- (2*\x,0) node[midway, above] {$h_{2r-1}$};
            \draw[very thick] (2*\x,0) -- (2*\x,1*\y);
            \draw[very thick] (2*\x,0) -- (3*\x,0) node[midway, above] {$\sigma$};
            \draw[very thick] (3*\x,0) -- (4*\x,0) node[midway, above] {$h_{2r+1}$};
            \draw[very thick] (4*\x,0) -- (4*\x,1*\y);
            \draw[very thick] (4*\x,0) -- (5*\x,0) node[midway, above] {$\sigma$};
            \draw[very thick, dotted] (5*\x,0) -- (5.25*\x,0);
            \draw[very thick, blue] (3*\x,0) -- (3*\x,-0.5*\y);
            \draw[very thick, brown] (3*\x,-0.5*\y) -- (3*\x,-1*\y) node[midway, right] {$\epsilon$};
            \draw[very thick, blue] (3*\x,-1*\y) -- (3*\x,-1.5*\y) node[near end, right] {$\sigma$};
            \draw[very thick, blue] (3*\x,-0.5*\y) -- (5*\x,-0.5*\y) node[midway, below] {$\sigma$};
            \draw[very thick, dotted, blue] (5*\x,-0.5*\y) -- (5.25*\x,-0.5*\y);
            \draw[very thick, blue] (0*\x,-1*\y) -- (3*\x,-1*\y) node[midway, below] {$\sigma$};
            \draw[very thick, dotted, blue] (-0.25*\x,-1*\y) -- (0*\x,-1*\y);
        } \\
        &= \frac{1}{\sqrt{2}^L}\sum_{h_\text{even}}(-1)^{\sum_{j=1;j\neq r}^L h_{2j}(h_{2j-1} + h_{2j+1})}(-1)^{h_{2r}h_{2r-1}}(-1)^{\epsilon(h_{2r+1}+h_{2r})}  \\
        &\qquad \qquad \times
        \diagrambase
        {
            \def\x{15mm}
            \def\y{7.5mm}
            \draw[very thick, dotted] (-0.25*\x,0) -- (0*\x, 0);
            \draw[very thick] (0*\x,0) -- (1*\x,0) node[midway, above] {$h_{2r-2}$};
            \draw[very thick] (1*\x,0) -- (1*\x,1*\y);
            \draw[very thick] (1*\x,0) -- (2*\x,0) node[midway, above] {$\sigma$};
            \draw[very thick] (2*\x,0) -- (2*\x,1*\y);
            \draw[very thick] (2*\x,0) -- (3*\x,0) node[midway, above] {$h_{2r}$};
            \draw[very thick] (3*\x,0) -- (4*\x,0) node[midway, above] {$\sigma$};
            \draw[very thick] (4*\x,0) -- (4*\x,1*\y);
            \draw[very thick] (4*\x,0) -- (5*\x,0) node[midway, above] {$h_{2r+2}$};
            \draw[very thick, dotted] (5*\x,0) -- (5.25*\x,0);
            \draw[very thick, blue] (3*\x,0) -- (3*\x,-1*\y) node[midway, left] {$\sigma$};
        } 
    \end{aligned}
\end{equation}
We shift the summed-over even degrees of freedom as $h_{2j}\to h'_{2j+1}$:
\begin{equation}
    \begin{aligned}
        \sigma_{\sigma,\mathsf{RH},\epsilon}^b|\phi\ket_\sigma^b &\to \frac{1}{\sqrt{2}^L}\sum_{h'}(-1)^{\sum_{j=1;j\neq r}^L h'_{2j+1}(h_{2j-1} + h_{2j+1})}(-1)^{h'_{2r+1}h_{2r-1}}(-1)^{\epsilon(h_{2r+1}+h'_{2r+1})} \\
        &\qquad \qquad \times
        \diagrambase
        {
            \def\x{15mm}
            \def\y{7.5mm}
            \draw[very thick, dotted] (-0.25*\x,0) -- (0*\x, 0);
            \draw[very thick] (0*\x,0) -- (1*\x,0) node[midway, above] {$\sigma$};
            \draw[very thick] (1*\x,0) -- (1*\x,1*\y);
            \draw[very thick] (1*\x,0) -- (2*\x,0) node[midway, above] {$h'_{2r-1}$};
            \draw[very thick] (2*\x,0) -- (2*\x,1*\y);
            \draw[very thick] (2*\x,0) -- (3*\x,0) node[midway, above] {$\sigma$};
            \draw[very thick] (3*\x,0) -- (4*\x,0) node[midway, above] {$h'_{2r+1}$};
            \draw[very thick] (4*\x,0) -- (4*\x,1*\y);
            \draw[very thick] (4*\x,0) -- (5*\x,0) node[midway, above] {$\sigma$};
            \draw[very thick, dotted] (5*\x,0) -- (5.25*\x,0);
            \draw[very thick, blue] (3*\x,0) -- (3*\x,-1*\y) node[midway, right] {$\sigma$};
        } 
    \end{aligned}
\end{equation}

The qubits on the lattice with $L$ sites are identified as $h_{2j+1}\to h_j$ everywhere:

\begin{equation}
    \sigma_{\sigma,\mathsf{RH},\epsilon}^b|\phi\ket_\sigma^b \to \frac{1}{\sqrt{2}^L}\sum_{h'}(-1)^{\sum_{j=1;j\neq r}^L h'_{j}(h_{j-1} + h_{j})}(-1)^{h'_{r}h_{r-1}}(-1)^{\epsilon(h_{r}+h'_{r})} |h'_1 h'_2\cdots h'_L\ket_\text{TP}
\end{equation}

We can show that the following sequential circuit has the same matrix elements: 

\begin{equation}
    \sigma^b_{\sigma,\mathsf{RH},\epsilon} = T_\rightarrow Z_{r-1}^\epsilon (H_{r-1} CZ_{r-1, r-2})(H_{r-2} CZ_{r-2, r-3})\cdots(H_{r+1}CZ_{r+1, r})(H_r)Z_r^\epsilon
\end{equation}

Verification:

\begin{equation}
    \begin{aligned}
        T_\rightarrow &Z_{r-1}^\epsilon (H_{r-1} CZ_{r-1, r-2})(H_{r-2} CZ_{r-2, r-3})\cdots(H_{r+1}CZ_{r+1, r})(H_r)Z_r^\epsilon|h_1 h_2\cdots h_L\ket_\text{TP} \\
        &= T_\rightarrow(-1)^{\epsilon h_{r}} \frac{1}{\sqrt{2}^L}\sum_{h'}(-1)^{h_r h'_r + h'_r h_{r+1}+ h_{r+1}h'_{r+1} + \cdots + h'_{r-2}h_{r-1} + h_{r-1}h'_{r-1}}(-1)^{\epsilon h'_{r-1}}  \\
        &\qquad \times |h'_1 h'_2\cdots h'_L\ket_\text{TP}  \\
        &= \frac{1}{\sqrt{2}^L}\sum_{h'}(-1)^{\sum_{j=1;j\neq r}^L h'_{j}(h_{j-1} + h_{j})}(-1)^{h'_{r}h_{r-1}}(-1)^{\epsilon(h_{r}+h'_{r})} |h'_1 h'_2\cdots h'_L\ket_\text{TP} 
    \end{aligned}
\end{equation}

Thus we conclude:

\begin{equation}
    \sigma^b_{\sigma,\mathsf{RH},\epsilon} = T_\rightarrow Z_{r-1}^\epsilon (H_{r-1} CZ_{r-1, r-2})(H_{r-2} CZ_{r-2, r-3})\cdots(H_{r+1}CZ_{r+1, r})(H_r)Z_r^\epsilon \, .
\end{equation}

\subsection{Derivation of $\sigma_{\sigma,\mathsf{RH},\epsilon}$ in $\mathcal{H}_\sigma^d$}

Now consider
\begin{equation}
    \begin{aligned}
        \sigma_{\sigma,\mathsf{RH},\epsilon}^d|\phi\ket_\sigma^d &= 
        \diagramcenter
        {
            \def\x{15mm}
            \def\y{7.5mm}
            \draw[very thick, dotted] (-0.25*\x,0) -- (0*\x, 0);
            \draw[very thick] (0*\x,0) -- (1*\x,0) node[midway, above] {$h_{2r-2}$};
            \draw[very thick] (1*\x,0) -- (1*\x,1*\y);
            \draw[very thick] (1*\x,0) -- (2*\x,0) node[midway, above] {$\sigma$};
            \draw[very thick] (2*\x,0) -- (2*\x,1*\y);
            \draw[very thick] (2*\x,0) -- (3*\x,0) node[midway, above] {$h_{2r}$};
            \draw[very thick] (3*\x,0) -- (4*\x,0) node[midway, above] {$\sigma$};
            \draw[very thick] (4*\x,0) -- (4*\x,1*\y);
            \draw[very thick] (4*\x,0) -- (5*\x,0) node[midway, above] {$h_{2r+2}$};
            \draw[very thick, dotted] (5*\x,0) -- (5.25*\x,0);
            \draw[very thick, blue] (3*\x,0) -- (3*\x,-0.5*\y);
            \draw[very thick, brown] (3*\x,-0.5*\y) -- (3*\x,-1*\y) node[midway, right] {$\epsilon$};
            \draw[very thick, blue] (3*\x,-1*\y) -- (3*\x,-1.5*\y) node[near end, right] {$\sigma$};
            \draw[very thick, blue] (3*\x,-0.5*\y) -- (5*\x,-0.5*\y) node[midway, below] {$\sigma$};
            \draw[very thick, dotted, blue] (5*\x,-0.5*\y) -- (5.25*\x,-0.5*\y);
            \draw[very thick, blue] (0*\x,-1*\y) -- (3*\x,-1*\y) node[midway, below] {$\sigma$};
            \draw[very thick, dotted, blue] (-0.25*\x,-1*\y) -- (0*\x,-1*\y);
        } \\
        &= \frac{1}{\sqrt{2}^{L-1}}\sum_{\substack{h_\text{odd}; \\ h_{2r+1}=\epsilon+h_{2r}}}(-1)^{\sum_{j=1;j\neq r}^{L} h_{2j+1}(h_{2j}+h_{2j+2})}(-1)^{h_{2r+2}(\epsilon+h_{2r})}  \\
        &\qquad \quad \times 
        \diagrambase
        {
            \def\x{15mm}
            \def\y{7.5mm}
            \draw[very thick, dotted] (-0.25*\x,0) -- (0*\x, 0);
            \draw[very thick] (0*\x,0) -- (1*\x,0) node[midway, above] {$\sigma$};
            \draw[very thick] (1*\x,0) -- (1*\x,1*\y);
            \draw[very thick] (1*\x,0) -- (2*\x,0) node[midway, above] {$h_{2r-1}$};
            \draw[very thick] (2*\x,0) -- (2*\x,1*\y);
            \draw[very thick] (2*\x,0) -- (3*\x,0) node[midway, above] {$\sigma$};
            \draw[very thick] (3*\x,0) -- (4*\x,0) node[midway, above] {\scriptsize $\epsilon + h_{2r}$};
            \draw[very thick] (4*\x,0) -- (4*\x,1*\y);
            \draw[very thick] (4*\x,0) -- (5*\x,0) node[midway, above] {$\sigma$};
            \draw[very thick, dotted] (5*\x,0) -- (5.25*\x,0);
            \draw[very thick, blue] (3*\x,0) -- (3*\x,-1*\y) node[midway, left] {$\sigma$};
        } 
    \end{aligned}
\end{equation}

We shift the summed-over odd degrees of freedom as $h_{2j+1}\to h'_{2j}$:

\begin{equation}
    \begin{aligned}
        \sigma_{\sigma,\mathsf{RH},\epsilon}^d|\phi\ket_\sigma^d &\to \frac{1}{\sqrt{2}^{L-1}}\sum_{\substack{h'; \\ h'_{2r}=\epsilon+h_{2r}}}(-1)^{\sum_{j=1;j\neq r}^{L} h'_{2j}(h_{2j}+h_{2j+2})}(-1)^{h_{2r+2}(\epsilon+h_{2r})} \\
        &\quad \quad \times \diagrambase
        {
            \def\x{15mm}
            \def\y{7.5mm}
            \draw[very thick, dotted] (-0.25*\x,0) -- (0*\x, 0);
            \draw[very thick] (0*\x,0) -- (1*\x,0) node[midway, above] {$h'_{2r-2}$};
            \draw[very thick] (1*\x,0) -- (1*\x,1*\y);
            \draw[very thick] (1*\x,0) -- (2*\x,0) node[midway, above] {$\sigma$};
            \draw[very thick] (2*\x,0) -- (2*\x,1*\y);
            \draw[very thick] (2*\x,0) -- (3*\x,0) node[midway, above] {$\epsilon + h_{2r}$};
            \draw[very thick] (3*\x,0) -- (4*\x,0) node[midway, above] {$\sigma$};
            \draw[very thick] (4*\x,0) -- (4*\x,1*\y);
            \draw[very thick] (4*\x,0) -- (5*\x,0) node[midway, above] {$h'_{2r+2}$};
            \draw[very thick, dotted] (5*\x,0) -- (5.25*\x,0);
            \draw[very thick, blue] (3*\x,0) -- (3*\x,-1*\y) node[midway, left] {$\sigma$};
        }
    \end{aligned}
\end{equation}

The qubits on the lattice with $L$ sites are identified as $h_{2j}\to h_j$ everywhere:

\begin{equation}
    \begin{aligned}
        \sigma_{\sigma,\mathsf{RH},\epsilon}^d|\phi\ket_\sigma^d &\to \frac{1}{\sqrt{2}^{L-1}}\sum_{\substack{h'; \\ h'_{r}=\epsilon+h_{r}}}(-1)^{\sum_{j=1;j\neq r}^{L} h'_{j}(h_{j}+h_{j+1})}(-1)^{h_{r+1}(\epsilon+h_{r})} \\
        &\qquad \times |h'_1 \cdots h'_{r-1} (\epsilon+h_r) h'_{r+1}\cdots h'_L\ket_\text{TP} 
    \end{aligned}
\end{equation}

The following sequential circuit reproduces the same matrix elements:

\begin{equation}
    \sigma_{\sigma,\mathsf{RH},\epsilon}^d = Z_{r-1}^\epsilon(CZ_{r,r-1})(H_{r-1}CZ_{r-1,r-2})\cdots(H_{r+2}CZ_{r+2,r+1})(H_{r+1}CZ_{r+1,r})X_r^\epsilon
\end{equation}

Verification:

\begin{equation}
    \begin{aligned}
        Z_{r-1}^\epsilon&(CZ_{r,r-1})(H_{r-1}CZ_{r-1,r-2})\cdots(H_{r+2}CZ_{r+2,r+1})(H_{r+1}CZ_{r+1,r})X_r^\epsilon |h_1 h_2 \cdots h_L\ket_\text{TP} \\
        &=\frac{1}{\sqrt{2}^{L-1}}\sum_{h'}(-1)^{(h_r+\epsilon)h_{r+1}}(-1)^{h_{r+1}h'_{r+1} + h'_{r+1}h_{r+2}+\cdots +h'_{r-2}h_{r-1}+h_{r-1}h'_{r-1}+h'_{r-1}(h_r+\epsilon)}(-1)^{\epsilon h'_{r-1}} \\
        &\qquad\qquad \times |h'_1 \cdots h'_{r-1} (\epsilon+h_r)h'_{r+1}\cdots h'_L\ket_\text{TP} \\
        &= \frac{1}{\sqrt{2}^{L-1}}\sum_{\substack{h'; \\ h'_{r}=\epsilon+h_{r}}}(-1)^{\sum_{j=1;j\neq r}^{L} h'_{j}(h_{j}+h_{j+1})}(-1)^{h_{r+1}(\epsilon+h_{r})} |h'_1 \cdots h'_{r-1} (\epsilon+h_r) h'_{r+1}\cdots h'_L\ket_\text{TP}
    \end{aligned}
\end{equation}

Thus we conclude:

\begin{equation}
    \sigma_{\sigma,\mathsf{RH},\epsilon}^d = Z_{r-1}^\epsilon(CZ_{r,r-1})(H_{r-1}CZ_{r-1,r-2})\cdots(H_{r+2}CZ_{r+2,r+1})(H_{r+1}CZ_{r+1,r})X_r^\epsilon
\end{equation}

\subsection{Relation between $\sigma_{\sigma,\mathsf{RH}}$ and $\sigma_{\sigma,\mathsf{LH}}$ in $\mathcal{H}_\sigma$}

We now derive an equation relating operators of opposite handedness in the duality-twisted sector $\mathcal{H}_\sigma$. We have that

\begin{equation}
    \sigma^b_{\sigma,\mathsf{RH},\epsilon}|\phi\ket^b_\sigma = \frac{1}{\sqrt{2}^L}\sum_{h_\text{even}}(-1)^{\sum_{j=1;j\neq r}^L h_{2j}(h_{2j-1} + h_{2j+1})}(-1)^{h_{2r}h_{2r-1}}(-1)^{\epsilon(h_{2r+1}+h_{2r})} |\phi\ket^d_\sigma.
\end{equation}

The sum on $h_{2r}$ can be expressed as summing over two terms, one with $h_{2r}=h_{2r+1}$ and the other with $h_{2r}=1+h_{2r+1}$. Thus

\begin{equation}
    \begin{aligned}
        \sigma^b_{\sigma,\mathsf{RH},\epsilon}|\phi\ket^b_\sigma &= \frac{1}{\sqrt{2}^L}\sum_{\substack{h_\text{even}; \\ h_{2j}\neq h_{2r}}}(-1)^{\sum_{j=1;j\neq r}^L h_{2j}(h_{2j-1} + h_{2j+1})} \\
        &\qquad \times\Bigg[(-1)^{h_{2r+1}h_{2r-1}} 
        \scalebox{0.85}{\diagrambase
        {
            \def\x{15mm}
            \def\y{7.5mm}
            \draw[very thick, dotted] (-0.25*\x,0) -- (0*\x, 0);
            \draw[very thick] (0*\x,0) -- (1*\x,0) node[midway, above] {$h_{2r-2}$};
            \draw[very thick] (1*\x,0) -- (1*\x,1*\y);
            \draw[very thick] (1*\x,0) -- (2*\x,0) node[midway, above] {$\sigma$};
            \draw[very thick] (2*\x,0) -- (2*\x,1*\y);
            \draw[very thick] (2*\x,0) -- (3*\x,0) node[midway, above] {$h_{2r+1}$};
            \draw[very thick] (3*\x,0) -- (4*\x,0) node[midway, above] {$\sigma$};
            \draw[very thick] (4*\x,0) -- (4*\x,1*\y);
            \draw[very thick] (4*\x,0) -- (5*\x,0) node[midway, above] {$h_{2r+2}$};
            \draw[very thick, dotted] (5*\x,0) -- (5.25*\x,0);
            \draw[very thick, blue] (3*\x,0) -- (3*\x,-1*\y) node[midway, left] {$\sigma$};
        }}  \\
        & \qquad \qquad + (-1)^{(1+h_{2r+1})h_{2r-1}}(-1)^\epsilon
        \scalebox{0.85}{\diagrambase
        {
            \def\x{15mm}
            \def\y{7.5mm}
            \draw[very thick, dotted] (-0.25*\x,0) -- (0*\x, 0);
            \draw[very thick] (0*\x,0) -- (1*\x,0) node[midway, above] {$h_{2r-2}$};
            \draw[very thick] (1*\x,0) -- (1*\x,1*\y);
            \draw[very thick] (1*\x,0) -- (2*\x,0) node[midway, above] {$\sigma$};
            \draw[very thick] (2*\x,0) -- (2*\x,1*\y);
            \draw[very thick] (2*\x,0) -- (3*\x,0) node[midway, above] {\scriptsize $1+h_{2r+1}$};
            \draw[very thick] (3*\x,0) -- (4*\x,0) node[midway, above] {$\sigma$};
            \draw[very thick] (4*\x,0) -- (4*\x,1*\y);
            \draw[very thick] (4*\x,0) -- (5*\x,0) node[midway, above] {$h_{2r+2}$};
            \draw[very thick, dotted] (5*\x,0) -- (5.25*\x,0);
            \draw[very thick, blue] (3*\x,0) -- (3*\x,-1*\y) node[midway, left] {$\sigma$};
        }} \Bigg]. 
    \end{aligned}
\end{equation}

This can be expressed in terms of the action of $\sigma^b_{\sigma,\mathsf{LH},\epsilon'}$ (see \eqref{eq:anyon_sigma-sigmalhb}):

\begin{equation}
    \begin{aligned}
        \sigma^b_{\sigma,\mathsf{RH},\epsilon}|\phi\ket^b_\sigma &=\frac{1}{\sqrt{2}}\lp[\sigma^b_{\sigma,\mathsf{LH},0} + (-1)^\epsilon \sigma^b_{\sigma,\mathsf{LH},1}\rp]|\phi\ket^b_{\sigma} \\
        &= \frac{1}{\sqrt{2}}\sum_{\epsilon'\in\{0,1\}}(-1)^{\epsilon \epsilon'}\sigma^b_{\sigma,\mathsf{LH},\epsilon'}|\phi\ket^b_\sigma \, .
    \end{aligned}
\end{equation}

We now demonstrate the above relation in the tensor-product Hilbert space. Using the sequential circuit form of our operators, we have

\begin{equation} \label{eq:int} 
    \begin{aligned}
        \sigma^b_{\sigma,\mathsf{RH},\epsilon}|h_1 h_2\cdots h_L \ket_\text{TP} &= T_\rightarrow Z_{r-1}^\epsilon D_\mathsf{RH}(r) H_r Z_r^\epsilon |h_1 h_2\cdots h_L \ket_\text{TP} \\
        &= \frac{1}{\sqrt{2}^L} \sum_{h'} (-1)^{\sum_{j=1;j\neq r}^L h'_j(h_{j-1} + h_j)} (-1)^{h_{r-1}h'_r}(-1)^{\epsilon(h_r + h'_r)} |h'_1 h'_2\cdots h'_L \ket_\text{TP}
    \end{aligned}
\end{equation}

and 

\begin{equation}
    \begin{aligned}
        \sigma^b_{\sigma,\mathsf{LH},\epsilon'}|h_1 h_2\cdots h_L \ket_\text{TP} &= Z_{r+1}^{\epsilon'} CZ_{r,r+1} D_\mathsf{LH}(r) X_r^{\epsilon'} |h_1 h_2\cdots h_L \ket_\text{TP} \\
         &= \frac{1}{\sqrt{2}^{L-1}} \sum_{\substack{h' \\ h'\neq h'_r}} (-1)^{\sum_{j=1;j\neq r}^L h'_j(h_{j-1} + h_j)} (-1)^{h_{r-1}(\epsilon'+h_r)} |h'_1 \cdots h'_{r-1} (\epsilon'+h_r)h_{r+2}\cdots h'_L \ket_\text{TP} \, .
    \end{aligned}
\end{equation}

As in the anyon-chain case, we expand the sum over $h'_r$ in \eqref{eq:int} into a sum of two terms, one where $h'_r=h_r$ and another where $h'_r=1+h_r$:

\begin{equation}
    \begin{aligned}
        \sigma^b_{\sigma,\mathsf{RH},\epsilon}|h_1 h_2\cdots h_L \ket_\text{TP} &= \frac{1}{\sqrt{2}^L} \sum_{h'\neq h'_r} (-1)^{\sum_{j=1;j\neq r}^L h'_j(h_{j-1} + h_j)} \Big[(-1)^{h_{r-1}h_r}|h'_1\cdots h'_{r-1} (h_r) h'_{r+1}\cdots h'_L\ket_\text{TP} \\
        &\qquad \qquad \qquad  + (-1)^{h_{r-1}(1+h_r)}(-1)^{\epsilon} |h'_1\cdots h'_{r-1} (1+h_r) h'_{r+1}\cdots h'_L\ket_\text{TP} \Big] \, .
    \end{aligned}
\end{equation}

As before, we recognize that this is simply expressed as a sum of two $\sigma^b_{\sigma,\mathsf{LH},\epsilon'}$ operators acting on the state:

\begin{equation}
    \begin{aligned}
        \sigma^b_{\sigma,\mathsf{RH},\epsilon}|h_1 h_2\cdots h_L \ket_\text{TP} &= \frac{1}{\sqrt{2}}\lp[ \sigma^b_{\sigma,\mathsf{LH},0}|h_1 h_2\cdots h_L \ket_\text{TP} + (-1)^\epsilon \sigma^b_{\sigma,\mathsf{LH},1}|h_1 h_2\cdots h_L \ket_\text{TP} \rp] \\
        &= \frac{1}{\sqrt{2}}\sum_{\epsilon'\in\{0,1\}}(-1)^{\epsilon \epsilon'}\sigma^b_{\sigma,\mathsf{LH},\epsilon'}|h_1 h_2 \cdots h_L\ket_\text{TP} \, .
    \end{aligned}
\end{equation}

\subsection{Fusion of two same-handed duality defects in $\mathcal{H}_\sigma$}

We now present the the full simplification of the product of two $\sigma_\sigma$ operators with the same handedness in $\mathcal{H}_\sigma$ on the anyon chain. 

Consider

\begin{equation}
    \begin{aligned}
        \sigma^d_{\sigma,\mathsf{RH},\epsilon_2}\sigma^b_{\sigma,\mathsf{RH},\epsilon_1}|\phi\ket^b_\sigma &= 
        \diagrambase
        {
            \def\x{15mm}
            \def\y{7.5mm}
            \draw[very thick, dotted] (-0.25*\x,0) -- (0*\x, 0);
            \draw[very thick] (0*\x,0) -- (1*\x,0) node[midway, above] {$\sigma$};
            \draw[very thick] (1*\x,0) -- (1*\x,1*\y);
            \draw[very thick] (1*\x,0) -- (2*\x,0) node[midway, above] {$h_{2r-1}$};
            \draw[very thick] (2*\x,0) -- (2*\x,1*\y);
            \draw[very thick] (2*\x,0) -- (3*\x,0) node[midway, above] {$\sigma$};
            \draw[very thick] (3*\x,0) -- (4*\x,0) node[midway, above] {$h_{2r+1}$};
            \draw[very thick] (4*\x,0) -- (4*\x,1*\y);
            \draw[very thick] (4*\x,0) -- (5*\x,0) node[midway, above] {$\sigma$};
            \draw[very thick, dotted] (5*\x,0) -- (5.25*\x,0);
            \draw[very thick, blue] (3*\x,0) -- (3*\x,-0.5*\y);
            \draw[very thick, brown] (3*\x,-0.5*\y) -- (3*\x,-1*\y) node[midway, left] {\scriptsize $\epsilon_1$};
            \draw[very thick, blue] (3*\x,-1*\y) -- (3*\x,-1.5*\y) node[midway, right] {\scriptsize $\sigma$};
            \draw[very thick, blue] (3*\x,-0.5*\y) -- (5*\x,-0.5*\y) node[midway, below] {$\sigma$};
            \draw[very thick, dotted, blue] (5*\x,-0.5*\y) -- (5.25*\x,-0.5*\y);
            \draw[very thick, blue] (0*\x,-1*\y) -- (3*\x,-1*\y) node[midway, below] {$\sigma$};
            \draw[very thick, dotted, blue] (-0.25*\x,-1*\y) -- (0*\x,-1*\y);
            \draw[very thick, blue] (3*\x,-1.5*\y) -- (5*\x,-1.5*\y) node[midway, below] {$\sigma$};
            \draw[very thick, dotted, blue] (5*\x,-1.5*\y) -- (5.25*\x,-1.5*\y);
            \draw[very thick, blue] (0,-2*\y) -- (3*\x,-2*\y) node[midway, below] {$\sigma$};
            \draw[very thick, dotted, blue] (-0.25*\x,-2*\y) -- (0*\x,-2*\y);
            \draw[very thick, brown] (3*\x,-1.5*\y) -- (3*\x,-2*\y) node[midway, left] {\scriptsize $\epsilon_2$};
            \draw[very thick, blue] (3*\x,-2*\y) -- (3*\x,-2.5*\y);
        } \, .
    \end{aligned}
\end{equation}

First simplify the two $\sigma$ operators as 

\begin{equation}
    \begin{aligned}
        \sigma^d_{\sigma,\mathsf{RH},\epsilon_2}\sigma^b_{\sigma,\mathsf{RH},\epsilon_1}|\phi\ket^b_\sigma &= \frac{1}{\sqrt{2}^L}\sum_{h_\text{even}}(-1)^{\sum_{j=1;j\neq r}^L h_{2j}(h_{2j-1} + h_{2j+1})}(-1)^{h_{2r}h_{2r-1}}(-1)^{\epsilon_1(h_{2r+1}+h_{2r})} \\
        & \qquad \times 
        \diagrambase
        {
            \def\x{15mm}
            \def\y{7.5mm}
            \draw[very thick, dotted] (-0.25*\x,0) -- (0*\x, 0);
            \draw[very thick] (0*\x,0) -- (1*\x,0) node[midway, above] {$h_{2r-2}$};
            \draw[very thick] (1*\x,0) -- (1*\x,1*\y);
            \draw[very thick] (1*\x,0) -- (2*\x,0) node[midway, above] {$\sigma$};
            \draw[very thick] (2*\x,0) -- (2*\x,1*\y);
            \draw[very thick] (2*\x,0) -- (3*\x,0) node[midway, above] {$h_{2r}$};
            \draw[very thick] (3*\x,0) -- (4*\x,0) node[midway, above] {$\sigma$};
            \draw[very thick] (4*\x,0) -- (4*\x,1*\y);
            \draw[very thick] (4*\x,0) -- (5*\x,0) node[midway, above] {$h_{2r+2}$};
            \draw[very thick, dotted] (5*\x,0) -- (5.25*\x,0);
            \draw[very thick, blue] (3*\x,0) -- (3*\x,-0.5*\y);
            \draw[very thick, brown] (3*\x,-0.5*\y) -- (3*\x,-1*\y) node[midway, left] {\scriptsize $\epsilon_2$};
            \draw[very thick, blue] (3*\x,-1*\y) -- (3*\x,-1.5*\y) node[near end, right] {$\sigma$};
            \draw[very thick, blue] (3*\x,-0.5*\y) -- (5*\x,-0.5*\y) node[midway, below] {$\sigma$};
            \draw[very thick, dotted, blue] (5*\x,-0.5*\y) -- (5.25*\x,-0.5*\y);
            \draw[very thick, blue] (0*\x,-1*\y) -- (3*\x,-1*\y) node[midway, below] {$\sigma$};
            \draw[very thick, dotted, blue] (-0.25*\x,-1*\y) -- (0*\x,-1*\y);
        }  \\[2 em]
        &= \frac{1}{\sqrt{2}^L}\sum_{h_\text{even}}(-1)^{\sum_{j=1;j\neq r}^L h_{2j}(h_{2j-1} + h_{2j+1})}(-1)^{h_{2r}h_{2r-1}}(-1)^{\epsilon_1(h_{2r+1}+h_{2r})}  \\
        & \qquad \times \frac{1}{\sqrt{2}^{L-1}}\sum_{\substack{h'_\text{odd}; \\ h'_{2r+1}=\epsilon_2+h_{2r}}}(-1)^{\sum_{j=1;j\neq r}^{L} h'_{2j+1}(h_{2j}+h_{2j+2})}(-1)^{h_{2r+2}(\epsilon_2+h_{2r})}  \\
        &\qquad \times 
        \diagrambase
        {
            \def\x{15mm}
            \def\y{7.5mm}
            \draw[very thick, dotted] (-0.25*\x,0) -- (0*\x, 0);
            \draw[very thick] (0*\x,0) -- (1*\x,0) node[midway, above] {$\sigma$};
            \draw[very thick] (1*\x,0) -- (1*\x,1*\y);
            \draw[very thick] (1*\x,0) -- (2*\x,0) node[midway, above] {$h'_{2r-1}$};
            \draw[very thick] (2*\x,0) -- (2*\x,1*\y);
            \draw[very thick] (2*\x,0) -- (3*\x,0) node[midway, above] {$\sigma$};
            \draw[very thick] (3*\x,0) -- (4*\x,0) node[midway, above] {\scriptsize $\epsilon_2 + h_{2r}$};
            \draw[very thick] (4*\x,0) -- (4*\x,1*\y);
            \draw[very thick] (4*\x,0) -- (5*\x,0) node[midway, above] {$\sigma$};
            \draw[very thick, dotted] (5*\x,0) -- (5.25*\x,0);
            \draw[very thick, blue] (3*\x,0) -- (3*\x,-1*\y) node[midway, left] {$\sigma$};
        } 
    \end{aligned}
\end{equation}

Rewrite this as 

\begin{equation}
    \begin{aligned}
        \sigma^d_{\sigma,\mathsf{RH},\epsilon_2}\sigma^b_{\sigma,\mathsf{RH},\epsilon_1}|\phi\ket^b_\sigma &= \frac{1}{\sqrt{2}^{2L-1}}\sum^L_{\substack{h_\text{even} \\ h'_\text{odd}}} (-1)^{\sum^L_{j=1;j\neq r, r+1} h_{2j}(h_{2j-1}+h_{2j+1}+h'_{2j-1}+h'_{2j+1})}\\
        &\qquad \times (-1)^{h_{2r+2}(h_{2r+1}+h_{2r+3}+\epsilon_2+h_{2r}+h'_{2r+3})}(-1)^{h_{2r}(h_{2r-1}+h'_{2r-1})} (-1)^{\epsilon_1(h_{2r+1}+h_{2r})}  \\
        &\qquad \times \diagrambase
        {
            \def\x{15mm}
            \def\y{7.5mm}
            \draw[very thick, dotted] (-0.25*\x,0) -- (0*\x, 0);
            \draw[very thick] (0*\x,0) -- (1*\x,0) node[midway, above] {$\sigma$};
            \draw[very thick] (1*\x,0) -- (1*\x,1*\y);
            \draw[very thick] (1*\x,0) -- (2*\x,0) node[midway, above] {$h'_{2r-1}$};
            \draw[very thick] (2*\x,0) -- (2*\x,1*\y);
            \draw[very thick] (2*\x,0) -- (3*\x,0) node[midway, above] {$\sigma$};
            \draw[very thick] (3*\x,0) -- (4*\x,0) node[midway, above] {\scriptsize $\epsilon_2 + h_{2r}$};
            \draw[very thick] (4*\x,0) -- (4*\x,1*\y);
            \draw[very thick] (4*\x,0) -- (5*\x,0) node[midway, above] {$\sigma$};
            \draw[very thick, dotted] (5*\x,0) -- (5.25*\x,0);
            \draw[very thick, blue] (3*\x,0) -- (3*\x,-1*\y) node[midway, left] {$\sigma$};
        } \, .
    \end{aligned}
\end{equation}

The terms grouped by $h_{2j}$ for $j\neq r,r+1$ enforce the constraint that 

\begin{equation}
    h_{2r+3}+h'_{2r+3} = \cdots=h_{2L-1}+h'_{2L-1} = h_1+h'_1 = \cdots = h_{2r-1}+h'_{2r-1}.
\end{equation}

The $h_{2r+2}$ term requires that

\begin{equation}
    h_{2r+1}+\epsilon_2+h_{2r}=h_{2r+3}+h'_{2r+3} \quad \to \quad h_{2r}=(h_{2r+3}+h'_{2r+3})+\epsilon_2+h_{2r+1}.
\end{equation}

Thus if $h_{2r+3}+h'_{2r+3}=0$, then $h_{2r}=\epsilon_2+h_{2r+1}$ and
\begin{equation}
    \begin{aligned}
        \sigma^d_{\sigma,\mathsf{RH},\epsilon_2}\sigma^b_{\sigma,\mathsf{RH},\epsilon_1}|\phi\ket^b_\sigma &=  \frac{1}{\sqrt{2}^{2L-1}}2^{L-1}(-1)^{\epsilon_1(h_{2r+1}+\epsilon_2+h_{2r+1})} \\
        &\qquad \times \diagrambase
        {
            \def\x{15mm}
            \def\y{7.5mm}
            \draw[very thick, dotted] (-0.25*\x,0) -- (0*\x, 0);
            \draw[very thick] (0*\x,0) -- (1*\x,0) node[midway, above] {$\sigma$};
            \draw[very thick] (1*\x,0) -- (1*\x,1*\y);
            \draw[very thick] (1*\x,0) -- (2*\x,0) node[midway, above] {$h_{2r-1}$};
            \draw[very thick] (2*\x,0) -- (2*\x,1*\y);
            \draw[very thick] (2*\x,0) -- (3*\x,0) node[midway, above] {$\sigma$};
            \draw[very thick] (3*\x,0) -- (4*\x,0) node[midway, above] {$h_{2r+1}$};
            \draw[very thick] (4*\x,0) -- (4*\x,1*\y);
            \draw[very thick] (4*\x,0) -- (5*\x,0) node[midway, above] {$\sigma$};
            \draw[very thick, dotted] (5*\x,0) -- (5.25*\x,0);
            \draw[very thick, blue] (3*\x,0) -- (3*\x,-1*\y) node[midway, left] {$\sigma$};
        }  \\[2em]
        &= \frac{1}{\sqrt{2}}(-1)^{\epsilon_1\epsilon_2} 
        \diagrambase
        {
            \def\x{15mm}
            \def\y{7.5mm}
            \draw[very thick, dotted] (-0.25*\x,0) -- (0*\x, 0);
            \draw[very thick] (0*\x,0) -- (1*\x,0) node[midway, above] {$\sigma$};
            \draw[very thick] (1*\x,0) -- (1*\x,1*\y);
            \draw[very thick] (1*\x,0) -- (2*\x,0) node[midway, above] {$h_{2r-1}$};
            \draw[very thick] (2*\x,0) -- (2*\x,1*\y);
            \draw[very thick] (2*\x,0) -- (3*\x,0) node[midway, above] {$\sigma$};
            \draw[very thick] (3*\x,0) -- (4*\x,0) node[midway, above] {$h_{2r+1}$};
            \draw[very thick] (4*\x,0) -- (4*\x,1*\y);
            \draw[very thick] (4*\x,0) -- (5*\x,0) node[midway, above] {$\sigma$};
            \draw[very thick, dotted] (5*\x,0) -- (5.25*\x,0);
            \draw[very thick, blue] (3*\x,0) -- (3*\x,-1*\y) node[midway, left] {$\sigma$};
        }  \\[2em]
        &= \frac{1}{\sqrt{2}}(-1)^{\epsilon_1\epsilon_2}|\phi\ket^b_\sigma,
    \end{aligned}
\end{equation}

while if $h_{2r+3}+h'_{2r+3}=1$, then $h_{2r}=1+\epsilon_2+h_{2r+1}$ and 

\begin{equation}
    \begin{aligned}
        \sigma^d_{\sigma,\mathsf{RH},\epsilon_2}\sigma^b_{\sigma,\mathsf{RH},\epsilon_1}|\phi\ket^b_\sigma &=  \frac{1}{\sqrt{2}^{2L-1}}2^{L-1}(-1)^{1+\epsilon_2+h_{2r+1}}(-1)^{\epsilon_1(1+\epsilon_2)} \\
        &\qquad \times \diagrambase
        {
            \def\x{15mm}
            \def\y{7.5mm}
            \draw[very thick, dotted] (-0.25*\x,0) -- (0*\x, 0);
            \draw[very thick] (0*\x,0) -- (1*\x,0) node[midway, above] {$\sigma$};
            \draw[very thick] (1*\x,0) -- (1*\x,1*\y);
            \draw[very thick] (1*\x,0) -- (2*\x,0) node[midway, above] {\scriptsize $1+h_{2r-1}$};
            \draw[very thick] (2*\x,0) -- (2*\x,1*\y);
            \draw[very thick] (2*\x,0) -- (3*\x,0) node[midway, above] {$\sigma$};
            \draw[very thick] (3*\x,0) -- (4*\x,0) node[midway, above] {\scriptsize $1+h_{2r+1}$};
            \draw[very thick] (4*\x,0) -- (4*\x,1*\y);
            \draw[very thick] (4*\x,0) -- (5*\x,0) node[midway, above] {$\sigma$};
            \draw[very thick, dotted] (5*\x,0) -- (5.25*\x,0);
            \draw[very thick, blue] (3*\x,0) -- (3*\x,-1*\y) node[midway, left] {$\sigma$};
        } \\[2em]
        &= \frac{1}{\sqrt{2}}(-1)^{\epsilon_1+\epsilon_2+\epsilon_1\epsilon_2}(-1)^{1+h_{2r+1}} \\
        & \qquad \times 
        \diagrambase
        {
            \def\x{15mm}
            \def\y{7.5mm}
            \draw[very thick, dotted] (-0.25*\x,0) -- (0*\x, 0);
            \draw[very thick] (0*\x,0) -- (1*\x,0) node[midway, above] {$\sigma$};
            \draw[very thick] (1*\x,0) -- (1*\x,1*\y);
            \draw[very thick] (1*\x,0) -- (2*\x,0) node[midway, above] {\scriptsize $1+h_{2r-1}$};
            \draw[very thick] (2*\x,0) -- (2*\x,1*\y);
            \draw[very thick] (2*\x,0) -- (3*\x,0) node[midway, above] {$\sigma$};
            \draw[very thick] (3*\x,0) -- (4*\x,0) node[midway, above] {\scriptsize $1+h_{2r+1}$};
            \draw[very thick] (4*\x,0) -- (4*\x,1*\y);
            \draw[very thick] (4*\x,0) -- (5*\x,0) node[midway, above] {$\sigma$};
            \draw[very thick, dotted] (5*\x,0) -- (5.25*\x,0);
            \draw[very thick, blue] (3*\x,0) -- (3*\x,-1*\y) node[midway, left] {$\sigma$};
        }  \\[2em]
        &= \frac{1}{\sqrt{2}}(-1)^{\epsilon_1+\epsilon_2+\epsilon_1\epsilon_2}\psi^b_{\sigma,\mathsf{RH}}|\phi\ket^b_\sigma \, .
    \end{aligned}
\end{equation}

Thus

\begin{equation}
    \sigma^d_{\sigma,\mathsf{RH},\epsilon_2}\sigma^b_{\sigma,\mathsf{RH},\epsilon_1} = \frac{1}{\sqrt{2}}(-1)^{\epsilon_1\epsilon_2}\lp[ \mathbbm{1} + (-1)^{\epsilon_1+\epsilon_2} \psi^b_{\sigma,\mathsf{RH}} \rp].
\end{equation}

\subsection{Fusion of two mixed-handed duality defects in $\mathcal{H}_\sigma$}

We now present the the full simplification of the product of two $\sigma_\sigma$ operators with the opposite handedness in $\mathcal{H}_\sigma$ on the anyon chain. 

Consider
\begin{equation}
    \begin{aligned}
        \sigma^d_{\sigma,\mathsf{RH},\epsilon_2}\sigma^b_{\sigma,\mathsf{LH},\epsilon_1}|\phi\ket^b_\sigma &= 
        \diagrambase
        {
            \def\x{15mm}
            \def\y{7.5mm}
            \draw[very thick, dotted] (-0.25*\x,0) -- (0*\x, 0);
            \draw[very thick] (0*\x,0) -- (1*\x,0) node[midway, above] {$\sigma$};
            \draw[very thick] (1*\x,0) -- (1*\x,1*\y);
            \draw[very thick] (1*\x,0) -- (2*\x,0) node[midway, above] {$h_{2r-1}$};
            \draw[very thick] (2*\x,0) -- (2*\x,1*\y);
            \draw[very thick] (2*\x,0) -- (3*\x,0) node[midway, above] {$\sigma$};
            \draw[very thick] (3*\x,0) -- (4*\x,0) node[midway, above] {$h_{2r+1}$};
            \draw[very thick] (4*\x,0) -- (4*\x,1*\y);
            \draw[very thick] (4*\x,0) -- (5*\x,0) node[midway, above] {$\sigma$};
            \draw[very thick, dotted] (5*\x,0) -- (5.25*\x,0);
            \draw[very thick, blue] (3*\x,0) -- (3*\x,-0.5*\y);
            \draw[very thick, brown] (3*\x,-0.5*\y) -- (3*\x,-1*\y) node[midway, left] {\scriptsize $\epsilon_1$};
            \draw[very thick, blue] (3*\x,-1*\y) -- (3*\x,-1.5*\y) node[midway, right] {\scriptsize $\sigma$};
            \draw[very thick, blue] (0*\x,-0.5*\y) -- (3*\x,-0.5*\y) node[midway, below] {$\sigma$};
            \draw[very thick, dotted, blue] (-0.25*\x,-0.5*\y) -- (0*\x,-0.5*\y);
            \draw[very thick, blue] (3*\x,-1*\y) -- (5*\x,-1*\y) node[midway, above] {$\sigma$};
            \draw[very thick, dotted, blue] (5*\x,-1*\y) -- (5.25*\x,-1*\y);
            \draw[very thick, blue] (3*\x,-1.5*\y) -- (5*\x,-1.5*\y) node[midway, below] {$\sigma$};
            \draw[very thick, dotted, blue] (5*\x,-1.5*\y) -- (5.25*\x,-1.5*\y);
            \draw[very thick, blue] (0,-2*\y) -- (3*\x,-2*\y) node[midway, below] {$\sigma$};
            \draw[very thick, dotted, blue] (-0.25*\x,-2*\y) -- (0*\x,-2*\y);
            \draw[very thick, brown] (3*\x,-1.5*\y) -- (3*\x,-2*\y) node[midway, left] {\scriptsize $\epsilon_2$};
            \draw[very thick, blue] (3*\x,-2*\y) -- (3*\x,-2.5*\y);
        }
    \end{aligned}
\end{equation}

Simplify the two $\sigma$ operators as 

\begin{equation}
    \begin{aligned}
        \sigma^d_{\sigma,\mathsf{RH},\epsilon_2}\sigma^b_{\sigma,\mathsf{LH},\epsilon_1}|\phi\ket^b_\sigma &= \frac{1}{\sqrt{2}^{L-1}}\sum_{\substack{h_\text{even}; \\ h_{2r}=\epsilon_1+h_{2r+1}}}(-1)^{\sum_{j=1;j\neq r}^L h_{2j}(h_{2j-1} + h_{2j+1})}(-1)^{h_{2r-1}(\epsilon_1+h_{2r+1})} \\
        &\qquad \times 
        \diagrambase
        {
            \def\x{15mm}
            \def\y{7.5mm}
            \draw[very thick, dotted] (-0.25*\x,0) -- (0*\x, 0);
            \draw[very thick] (0*\x,0) -- (1*\x,0) node[midway, above] {$h_{2r-2}$};
            \draw[very thick] (1*\x,0) -- (1*\x,1*\y);
            \draw[very thick] (1*\x,0) -- (2*\x,0) node[midway, above] {$\sigma$};
            \draw[very thick] (2*\x,0) -- (2*\x,1*\y);
            \draw[very thick] (2*\x,0) -- (3*\x,0) node[midway, above] {\scriptsize $\epsilon_1+h_{2r+1}$};
            \draw[very thick] (3*\x,0) -- (4*\x,0) node[midway, above] {$\sigma$};
            \draw[very thick] (4*\x,0) -- (4*\x,1*\y);
            \draw[very thick] (4*\x,0) -- (5*\x,0) node[midway, above] {$h_{2r+2}$};
            \draw[very thick, dotted] (5*\x,0) -- (5.25*\x,0);
            \draw[very thick, blue] (3*\x,0) -- (3*\x,-0.5*\y);
            \draw[very thick, brown] (3*\x,-0.5*\y) -- (3*\x,-1*\y) node[midway, left] {\scriptsize $\epsilon_2$};
            \draw[very thick, blue] (3*\x,-1*\y) -- (3*\x,-1.5*\y) node[near end, right] {$\sigma$};
            \draw[very thick, blue] (3*\x,-0.5*\y) -- (5*\x,-0.5*\y) node[midway, below] {$\sigma$};
            \draw[very thick, dotted, blue] (5*\x,-0.5*\y) -- (5.25*\x,-0.5*\y);
            \draw[very thick, blue] (0*\x,-1*\y) -- (3*\x,-1*\y) node[midway, below] {$\sigma$};
            \draw[very thick, dotted, blue] (-0.25*\x,-1*\y) -- (0*\x,-1*\y);
        }  \\[2 em]
        &= \frac{1}{\sqrt{2}^{L-1}}\sum_{\substack{h_\text{even}; \\ h_{2r}=\epsilon_1+h_{2r+1}}}(-1)^{\sum_{j=1;j\neq r}^L h_{2j}(h_{2j-1} + h_{2j+1})}(-1)^{h_{2r-1}(\epsilon_1+h_{2r+1})} \\
        &\qquad \times \frac{1}{\sqrt{2}^{L-1}}\sum_{\substack{h'_\text{odd} \\ h'_{2r+1}=\epsilon_2+h_{2r}}}(-1)^{\sum^L_{j=1;j\neq r, r+1} h_{2j}(h'_{2j-1}+h'_{2j+1})}(-1)^{(\epsilon_1+h_{2r+1})h'_{2r-1}}  \\
        &\qquad \times (-1)^{h_{2r+2}(\epsilon_1+\epsilon_2+h_{2r+1}+h'_{2r+3})} 
        \scalebox{0.85}{\diagrambase
        {
            \def\x{15mm}
            \def\y{7.5mm}
            \draw[very thick, dotted] (-0.25*\x,0) -- (0*\x, 0);
            \draw[very thick] (0*\x,0) -- (1*\x,0) node[midway, above] {$\sigma$};
            \draw[very thick] (1*\x,0) -- (1*\x,1*\y);
            \draw[very thick] (1*\x,0) -- (2*\x,0) node[midway, above] {\scriptsize $h'_{2r-1}$};
            \draw[very thick] (2*\x,0) -- (2*\x,1*\y);
            \draw[very thick] (2*\x,0) -- (3*\x,0) node[midway, above] {$\sigma$};
            \draw[very thick] (3*\x,0) -- (4*\x,0);
            \node at (3.5*\x,1.25*\y) {\scriptsize $\epsilon_1+\epsilon_2+h_{2r+1}$};
            \draw[->, gray] (3.5*\x,1*\y) -- (3.5*\x,0.2*\y);
            \draw[very thick] (4*\x,0) -- (4*\x,1*\y);
            \draw[very thick] (4*\x,0) -- (5*\x,0) node[midway, above] {$\sigma$};
            \draw[very thick, dotted] (5*\x,0) -- (5.25*\x,0);
            \draw[very thick, blue] (3*\x,0) -- (3*\x,-1*\y) node[midway, left] {$\sigma$};
        }} \\[2em]
        &= \frac{1}{\sqrt{2}^{2L-2}}\sum_{\substack{h_\text{even}, \, h'_\text{odd} \\ h'_{2r+1} = \epsilon_1+\epsilon_2 + h_{2r+1}}}(-1)^{\sum_{j=1;j\neq r, r+1} h_{2j}(h_{2j-1}+h_{2j+1}+h'_{2j-1}+h'_{2j+1})} \\
        &\qquad \times (-1)^{h_{2r+2}(h_{2r+3}+h'_{2r+3}+\epsilon_1+\epsilon_2)} (-1)^{(\epsilon_1+h_{2r+1})(h_{2r-1}+h'_{2r-1})} \\
        &\qquad \times 
        \diagrambase
        {
            \def\x{15mm}
            \def\y{7.5mm}
            \draw[very thick, dotted] (-0.25*\x,0) -- (0*\x, 0);
            \draw[very thick] (0*\x,0) -- (1*\x,0) node[midway, above] {$\sigma$};
            \draw[very thick] (1*\x,0) -- (1*\x,1*\y);
            \draw[very thick] (1*\x,0) -- (2*\x,0) node[midway, above] {\scriptsize $h'_{2r-1}$};
            \draw[very thick] (2*\x,0) -- (2*\x,1*\y);
            \draw[very thick] (2*\x,0) -- (3*\x,0) node[midway, above] {$\sigma$};
            \draw[very thick] (3*\x,0) -- (4*\x,0);
            \node at (3.5*\x,1.25*\y) {\scriptsize $\epsilon_1+\epsilon_2+h_{2r+1}$};
            \draw[->, gray] (3.5*\x,1*\y) -- (3.5*\x,0.2*\y);
            \draw[very thick] (4*\x,0) -- (4*\x,1*\y);
            \draw[very thick] (4*\x,0) -- (5*\x,0) node[midway, above] {$\sigma$};
            \draw[very thick, dotted] (5*\x,0) -- (5.25*\x,0);
            \draw[very thick, blue] (3*\x,0) -- (3*\x,-1*\y) node[midway, left] {$\sigma$};
        } \, .
    \end{aligned}
\end{equation}

The terms grouped by $h_{2j}$ for $j\neq r, r+1$ enforce the constraint that

\begin{equation}
    h_{2r+3}+h'_{2r+3} = \cdots =h_{2L-1}+h'_{2L-1} = h_1+h'_1 = \cdots h_{2r-1}+h'_{2r-1}\, .
\end{equation}

The $h_{2r+2}$ term enforces the constraint that 

\begin{equation}
    h'_{2r+3}+\epsilon_1+\epsilon_2=h_{2r+3}\, .
\end{equation}

Together these enforce the constraint that

\begin{equation}
    h'_{2j+1} +\epsilon_1 + \epsilon_2 = h_{2j+1} \, ,
\end{equation}

for all $j\neq r$. Then

\begin{equation}
    \begin{aligned}
        \sigma^d_{\sigma,\mathsf{RH},\epsilon_2}\sigma^b_{\sigma,\mathsf{LH},\epsilon_1}|\phi\ket^b_\sigma &= \frac{1}{\sqrt{2}^{2L-2}}2^{L-1} (-1)^{(\epsilon_1+h_{2r+1})(\epsilon_1+\epsilon_2)} \\
        &\qquad \times 
        \diagrambase
        {
            \def\x{15mm}
            \def\y{7.5mm}
            \draw[very thick, dotted] (-0.25*\x,0) -- (0*\x, 0);
            \draw[very thick] (0*\x,0) -- (1*\x,0) node[midway, above] {$\sigma$};
            \draw[very thick] (1*\x,0) -- (1*\x,1*\y);
            \draw[very thick] (1*\x,0) -- (2*\x,0);
            \node at (1.5*\x,1.25*\y) {\scriptsize $\epsilon_1+\epsilon_2+h_{2r-1}$};
            \draw[->, gray] (1.5*\x,1*\y) -- (1.5*\x,0.2*\y);
            \draw[very thick] (2*\x,0) -- (2*\x,1*\y);
            \draw[very thick] (2*\x,0) -- (3*\x,0) node[midway, above] {$\sigma$};
            \draw[very thick] (3*\x,0) -- (4*\x,0);
            \node at (3.5*\x,1.25*\y) {\scriptsize $\epsilon_1+\epsilon_2+h_{2r+1}$};
            \draw[->, gray] (3.5*\x,1*\y) -- (3.5*\x,0.2*\y);
            \draw[very thick] (4*\x,0) -- (4*\x,1*\y);
            \draw[very thick] (4*\x,0) -- (5*\x,0) node[midway, above] {$\sigma$};
            \draw[very thick, dotted] (5*\x,0) -- (5.25*\x,0);
            \draw[very thick, blue] (3*\x,0) -- (3*\x,-1*\y) node[midway, left] {$\sigma$};
        } \\[2em]
        &= (-1)^{\epsilon_1 \epsilon_1 + \epsilon_1 \epsilon_2 + \epsilon_1 h_{2r+1} + \epsilon_2 h_{2r+1}}
        \scalebox{0.85}{\diagrambase
        {
            \def\x{15mm}
            \def\y{7.5mm}
            \draw[very thick, dotted] (-0.25*\x,0) -- (0*\x, 0);
            \draw[very thick] (0*\x,0) -- (1*\x,0) node[midway, above] {$\sigma$};
            \draw[very thick] (1*\x,0) -- (1*\x,1*\y);
            \draw[very thick] (1*\x,0) -- (2*\x,0);
            \node at (1.5*\x,1.25*\y) {\scriptsize $\epsilon_1+\epsilon_2+h_{2r-1}$};
            \draw[->, gray] (1.5*\x,1*\y) -- (1.5*\x,0.2*\y);
            \draw[very thick] (2*\x,0) -- (2*\x,1*\y);
            \draw[very thick] (2*\x,0) -- (3*\x,0) node[midway, above] {$\sigma$};
            \draw[very thick] (3*\x,0) -- (4*\x,0);
            \node at (3.5*\x,1.25*\y) {\scriptsize $\epsilon_1+\epsilon_2+h_{2r+1}$};
            \draw[->, gray] (3.5*\x,1*\y) -- (3.5*\x,0.2*\y);
            \draw[very thick] (4*\x,0) -- (4*\x,1*\y);
            \draw[very thick] (4*\x,0) -- (5*\x,0) node[midway, above] {$\sigma$};
            \draw[very thick, dotted] (5*\x,0) -- (5.25*\x,0);
            \draw[very thick, blue] (3*\x,0) -- (3*\x,-1*\y) node[midway, left] {$\sigma$};
        }} 
    \end{aligned}
\end{equation}

Consider the four possible cases:
\begin{itemize}
    \item $(\epsilon_1 , \epsilon_2) = (0,0):$ 
    \begin{equation}
        \begin{aligned}
            \sigma^d_{\sigma,\mathsf{RH},\epsilon_2}\sigma^b_{\sigma,\mathsf{LH},\epsilon_1}|\phi\ket^b_\sigma &=
            \diagrambase
            {
                \def\x{15mm}
                \def\y{7.5mm}
                \draw[very thick, dotted] (-0.25*\x,0) -- (0*\x, 0);
                \draw[very thick] (0*\x,0) -- (1*\x,0) node[midway, above] {$\sigma$};
                \draw[very thick] (1*\x,0) -- (1*\x,1*\y);
                \draw[very thick] (1*\x,0) -- (2*\x,0) node[midway, above] {$h_{2r-1}$};
                \draw[very thick] (2*\x,0) -- (2*\x,1*\y);
                \draw[very thick] (2*\x,0) -- (3*\x,0) node[midway, above] {$\sigma$};
                \draw[very thick] (3*\x,0) -- (4*\x,0) node[midway, above] {$h_{2r+1}$};
                \draw[very thick] (4*\x,0) -- (4*\x,1*\y);
                \draw[very thick] (4*\x,0) -- (5*\x,0) node[midway, above] {$\sigma$};
                \draw[very thick, dotted] (5*\x,0) -- (5.25*\x,0);
                \draw[very thick, blue] (3*\x,0) -- (3*\x,-1*\y) node[midway, left] {$\sigma$};
            } \\
            &= |\phi\ket^b_\sigma
        \end{aligned}
    \end{equation}
    
    \item $(\epsilon_1 , \epsilon_2) = (1,0):$
    \begin{equation}
        \begin{aligned}
            \sigma^d_{\sigma,\mathsf{RH},\epsilon_2}\sigma^b_{\sigma,\mathsf{LH},\epsilon_1}|\phi\ket^b_\sigma &= (-1)^{1+h_{2r+1}}
            \diagrambase
            {
                \def\x{15mm}
                \def\y{7.5mm}
                \draw[very thick, dotted] (-0.25*\x,0) -- (0*\x, 0);
                \draw[very thick] (0*\x,0) -- (1*\x,0) node[midway, above] {$\sigma$};
                \draw[very thick] (1*\x,0) -- (1*\x,1*\y);
                \draw[very thick] (1*\x,0) -- (2*\x,0) node[midway, above] {\scriptsize $1+h_{2r-1}$};
                \draw[very thick] (2*\x,0) -- (2*\x,1*\y);
                \draw[very thick] (2*\x,0) -- (3*\x,0) node[midway, above] {$\sigma$};
                \draw[very thick] (3*\x,0) -- (4*\x,0) node[midway, above] {\scriptsize $1+h_{2r+1}$};
                \draw[very thick] (4*\x,0) -- (4*\x,1*\y);
                \draw[very thick] (4*\x,0) -- (5*\x,0) node[midway, above] {$\sigma$};
                \draw[very thick, dotted] (5*\x,0) -- (5.25*\x,0);
                \draw[very thick, blue] (3*\x,0) -- (3*\x,-1*\y) node[midway, left] {$\sigma$};
            } \\
            &= \psi^b_{\sigma,\mathsf{RH}}|\phi\ket^b_\sigma = -\psi^b_{\sigma,\mathsf{LH}} |\phi\ket^b_\sigma
        \end{aligned}
    \end{equation}
    
    \item $(\epsilon_1 , \epsilon_2) = (0,1):$
    
    \begin{equation}
        \begin{aligned}
            \sigma^d_{\sigma,\mathsf{RH},\epsilon_2}\sigma^b_{\sigma,\mathsf{LH},\epsilon_1}|\phi\ket^b_\sigma &= (-1)^{h_{2r+1}}
            \diagrambase
            {
                \def\x{15mm}
                \def\y{7.5mm}
                \draw[very thick, dotted] (-0.25*\x,0) -- (0*\x, 0);
                \draw[very thick] (0*\x,0) -- (1*\x,0) node[midway, above] {$\sigma$};
                \draw[very thick] (1*\x,0) -- (1*\x,1*\y);
                \draw[very thick] (1*\x,0) -- (2*\x,0) node[midway, above] {\scriptsize $1+h_{2r-1}$};
                \draw[very thick] (2*\x,0) -- (2*\x,1*\y);
                \draw[very thick] (2*\x,0) -- (3*\x,0) node[midway, above] {$\sigma$};
                \draw[very thick] (3*\x,0) -- (4*\x,0) node[midway, above] {\scriptsize $1+h_{2r+1}$};
                \draw[very thick] (4*\x,0) -- (4*\x,1*\y);
                \draw[very thick] (4*\x,0) -- (5*\x,0) node[midway, above] {$\sigma$};
                \draw[very thick, dotted] (5*\x,0) -- (5.25*\x,0);
                \draw[very thick, blue] (3*\x,0) -- (3*\x,-1*\y) node[midway, left] {$\sigma$};
            } \\
            &= \psi^b_{\sigma,\mathsf{LH}}|\phi\ket^b_\sigma = -\psi^b_{\sigma,\mathsf{RH}} |\phi\ket^b_\sigma
        \end{aligned}
    \end{equation}
    
    \item $(\epsilon_1 , \epsilon_2) = (1,1):$
    
    \begin{equation}
        \begin{aligned}
            \sigma^d_{\sigma,\mathsf{RH},\epsilon_2}\sigma^b_{\sigma,\mathsf{LH},\epsilon_1}|\phi\ket^b_\sigma &=
            \diagrambase
            {
                \def\x{15mm}
                \def\y{7.5mm}
                \draw[very thick, dotted] (-0.25*\x,0) -- (0*\x, 0);
                \draw[very thick] (0*\x,0) -- (1*\x,0) node[midway, above] {$\sigma$};
                \draw[very thick] (1*\x,0) -- (1*\x,1*\y);
                \draw[very thick] (1*\x,0) -- (2*\x,0) node[midway, above] {$h_{2r-1}$};
                \draw[very thick] (2*\x,0) -- (2*\x,1*\y);
                \draw[very thick] (2*\x,0) -- (3*\x,0) node[midway, above] {$\sigma$};
                \draw[very thick] (3*\x,0) -- (4*\x,0) node[midway, above] { $h_{2r+1}$};
                \draw[very thick] (4*\x,0) -- (4*\x,1*\y);
                \draw[very thick] (4*\x,0) -- (5*\x,0) node[midway, above] {$\sigma$};
                \draw[very thick, dotted] (5*\x,0) -- (5.25*\x,0);
                \draw[very thick, blue] (3*\x,0) -- (3*\x,-1*\y) node[midway, left] {$\sigma$};
            } \\
            &=|\phi\ket^b_\sigma
        \end{aligned}
    \end{equation}
\end{itemize}

Thus 
    \begin{equation}
        \begin{aligned}
            \sigma^d_{\sigma,\mathsf{RH},\epsilon_2} \sigma^b_{\sigma,\mathsf{LH},\epsilon_1} &= 
            \begin{cases}
            \mathbbm{1}_\sigma\, , & (\epsilon_1,\epsilon_2) = (0,0) \text{ or } (1,1) \\
            \psi^b_{\sigma,\mathsf{RH}}\, , & (\epsilon_1,\epsilon_2) = (1,0) \\
            \psi^b_{\sigma,\mathsf{LH}}\, , & (\epsilon_1,\epsilon_2) = (0,1)
            \end{cases} \\
            &=(\psi^b_{\sigma,\mathsf{RH}})^{\epsilon_1 - \epsilon_1 \epsilon_2} + (\psi^b_{\sigma,LH})^{\epsilon_2 - \epsilon_1 \epsilon_2} - \mathbbm{1}_\sigma 
        \end{aligned}
    \end{equation}

\subsection{Fusion of $\psi$ with $\sigma$ in $\mathcal{H}_\sigma$}

In this section we demonstrate the simplification of operator products involving $\psi_\sigma$ and $\sigma_\sigma$ on the anyon chain for several cases, along the way verifying several results from the preceding $\mathcal{H}_\sigma$ operator algebra section. 

Consider 
\begin{equation}
    \begin{aligned}
        \sigma^b_{\sigma,\mathsf{RH},\epsilon}\psi^b_{\sigma,\mathsf{RH}}|\phi\ket^b_\sigma &= 
        \diagrambase
        {
            \def\x{15mm}
            \def\y{7.5mm}
            \draw[very thick, dotted] (-0.25*\x,0) -- (0*\x, 0);
            \draw[very thick] (0*\x,0) -- (1*\x,0) node[midway, above] {$\sigma$};
            \draw[very thick] (1*\x,0) -- (1*\x,1*\y);
            \draw[very thick] (1*\x,0) -- (2*\x,0) node[midway, above] {$h_{2r-1}$};
            \draw[very thick] (2*\x,0) -- (2*\x,1*\y);
            \draw[very thick] (2*\x,0) -- (3*\x,0) node[midway, above] {$\sigma$};
            \draw[very thick] (3*\x,0) -- (4*\x,0) node[midway, above] {$h_{2r+1}$};
            \draw[very thick] (4*\x,0) -- (4*\x,1*\y);
            \draw[very thick] (4*\x,0) -- (5*\x,0) node[midway, above] {$\sigma$};
            \draw[very thick, dotted] (5*\x,0) -- (5.25*\x,0);
            \draw[very thick, blue] (3*\x,0) -- (3*\x,-0.5*\y) node[midway, right] {\scriptsize $\sigma$};
            \draw[very thick, blue] (3*\x,-0.5*\y) -- (3*\x,-1*\y) node[midway, left] {\scriptsize $\sigma$};
            \draw[very thick, blue] (3*\x,-1*\y) -- (3*\x,-1.5*\y) node[midway, right] {\scriptsize $\sigma$};
            \draw[very thick, purple] (3*\x,-0.5*\y) -- (5*\x,-0.5*\y) node[midway, below] {$\psi$};
            \draw[very thick, dotted, purple] (5*\x,-0.5*\y) -- (5.25*\x,-0.5*\y);
            \draw[very thick, purple] (0*\x,-1*\y) -- (3*\x,-1*\y) node[midway, below] {$\psi$};
            \draw[very thick, dotted, purple] (-0.25*\x,-1*\y) -- (0*\x,-1*\y);
            \draw[very thick, blue] (3*\x,-1.5*\y) -- (5*\x,-1.5*\y) node[midway, below] {$\sigma$};
            \draw[very thick, dotted, blue] (5*\x,-1.5*\y) -- (5.25*\x,-1.5*\y);
            \draw[very thick, blue] (0,-2*\y) -- (3*\x,-2*\y) node[midway, below] {$\sigma$};
            \draw[very thick, dotted, blue] (-0.25*\x,-2*\y) -- (0*\x,-2*\y);
            \draw[very thick, brown] (3*\x,-1.5*\y) -- (3*\x,-2*\y) node[midway, left] {\scriptsize $\epsilon$};
            \draw[very thick, blue] (3*\x,-2*\y) -- (3*\x,-2.5*\y) node[midway, right] {\scriptsize $\sigma$};
        } \\[2em]
        &= (-1)^{1+h_{2r+1}}
        \diagrambase
        {
            \def\x{15mm}
            \def\y{7.5mm}
            \draw[very thick, dotted] (-0.25*\x,0) -- (0*\x, 0);
            \draw[very thick] (0*\x,0) -- (1*\x,0) node[midway, above] {$\sigma$};
            \draw[very thick] (1*\x,0) -- (1*\x,1*\y);
            \draw[very thick] (1*\x,0) -- (2*\x,0) node[midway, above] {\scriptsize $1+h_{2r-1}$};
            \draw[very thick] (2*\x,0) -- (2*\x,1*\y);
            \draw[very thick] (2*\x,0) -- (3*\x,0) node[midway, above] {$\sigma$};
            \draw[very thick] (3*\x,0) -- (4*\x,0) node[midway, above] {\scriptsize $1+h_{2r+1}$};
            \draw[very thick] (4*\x,0) -- (4*\x,1*\y);
            \draw[very thick] (4*\x,0) -- (5*\x,0) node[midway, above] {$\sigma$};
            \draw[very thick, dotted] (5*\x,0) -- (5.25*\x,0);
            \draw[very thick, blue] (3*\x,0) -- (3*\x,-0.5*\y) node[midway, right] {\scriptsize $\sigma$};
            \draw[very thick, brown] (3*\x,-0.5*\y) -- (3*\x,-1*\y) node[midway, left] {\scriptsize $\epsilon$};
            \draw[very thick, blue] (3*\x,-1*\y) -- (3*\x,-1.5*\y) node[midway, right] {\scriptsize $\sigma$};
            \draw[very thick, blue] (3*\x,-0.5*\y) -- (5*\x,-0.5*\y) node[midway, below] {$\sigma$};
            \draw[very thick, dotted, blue] (5*\x,-0.5*\y) -- (5.25*\x,-0.5*\y);
            \draw[very thick, blue] (0*\x,-1*\y) -- (3*\x,-1*\y) node[midway, below] {$\sigma$};
            \draw[very thick, dotted, blue] (-0.25*\x,-1*\y) -- (0*\x,-1*\y);
        } \\[2em]
        &= \frac{1}{\sqrt{2}^L}\sum_{h_\text{even}}(-1)^{\sum_{j=1;j\neq r}^L h_{2j}(h_{2j-1} + h_{2j+1})}(-1)^{h_{2r}(1+h_{2r-1})}(-1)^{\epsilon(h_{2r+1}+1+h_{2r})}  \\
        &\qquad \times (-1)^{1+h_{2r+1}} 
        \diagrambase
        {
            \def\x{15mm}
            \def\y{7.5mm}
            \draw[very thick, dotted] (-0.25*\x,0) -- (0*\x, 0);
            \draw[very thick] (0*\x,0) -- (1*\x,0) node[midway, above] {$h_{2r-2}$};
            \draw[very thick] (1*\x,0) -- (1*\x,1*\y);
            \draw[very thick] (1*\x,0) -- (2*\x,0) node[midway, above] {$\sigma$};
            \draw[very thick] (2*\x,0) -- (2*\x,1*\y);
            \draw[very thick] (2*\x,0) -- (3*\x,0) node[midway, above] {$h_{2r}$};
            \draw[very thick] (3*\x,0) -- (4*\x,0) node[midway, above] {$\sigma$};
            \draw[very thick] (4*\x,0) -- (4*\x,1*\y);
            \draw[very thick] (4*\x,0) -- (5*\x,0) node[midway, above] {$h_{2r+2}$};
            \draw[very thick, dotted] (5*\x,0) -- (5.25*\x,0);
            \draw[very thick, blue] (3*\x,0) -- (3*\x,-1*\y) node[midway, left] {$\sigma$};
        }\, .
    \end{aligned}
\end{equation}

Notice that this can be written as

\begin{equation}
    \begin{aligned}
        \sigma^b_{\sigma,\mathsf{RH},\epsilon}\psi^b_{\sigma,\mathsf{RH}}|\phi\ket^b_\sigma &= \frac{1}{\sqrt{2}^L}\sum_{h_\text{even}}(-1)^{\sum_{j=1;j\neq r}^L h_{2j}(h_{2j-1} + h_{2j+1})}(-1)^{h_{2r}h_{2r-1}}(-1)^{(1+\epsilon)(h_{2r+1}+h_{2r})}  \\
        &\qquad \times (-1)^{1+\epsilon} 
        \diagrambase
        {
            \def\x{15mm}
            \def\y{7.5mm}
            \draw[very thick, dotted] (-0.25*\x,0) -- (0*\x, 0);
            \draw[very thick] (0*\x,0) -- (1*\x,0) node[midway, above] {$h_{2r-2}$};
            \draw[very thick] (1*\x,0) -- (1*\x,1*\y);
            \draw[very thick] (1*\x,0) -- (2*\x,0) node[midway, above] {$\sigma$};
            \draw[very thick] (2*\x,0) -- (2*\x,1*\y);
            \draw[very thick] (2*\x,0) -- (3*\x,0) node[midway, above] {$h_{2r}$};
            \draw[very thick] (3*\x,0) -- (4*\x,0) node[midway, above] {$\sigma$};
            \draw[very thick] (4*\x,0) -- (4*\x,1*\y);
            \draw[very thick] (4*\x,0) -- (5*\x,0) node[midway, above] {$h_{2r+2}$};
            \draw[very thick, dotted] (5*\x,0) -- (5.25*\x,0);
            \draw[very thick, blue] (3*\x,0) -- (3*\x,-1*\y) node[midway, left] {$\sigma$};
        } \\
        &= -(-1)^{\epsilon}\sigma^b_{\sigma,\mathsf{RH},1+\epsilon}\, .
    \end{aligned}
\end{equation}

We can go further.
Rewrite the inner sum in the following way:

\begin{equation}
    \begin{aligned}
        \sigma^b_{\sigma,\mathsf{RH},\epsilon}\psi^b_{\sigma,\mathsf{RH}}|\phi\ket^b_\sigma &= \frac{1}{\sqrt{2}^L}\sum_{h_\text{even}}(-1)^{\sum_{j=1;j\neq r}^L h_{2j+1}(h_{2j} + h_{2j+2})}(-1)^{h_{2r-1}h_{2r}}(-1)^{h_{2r+1}h_{2r+2}} \\
        &\qquad \times (-1)^{h_{2r}(1+h_{2r-1})}(-1)^{\epsilon(1+h_{2r+1}+h_{2r})}(-1)^{1+h_{2r+1}} \\
        &\qquad \times 
        \diagrambase
        {
            \def\x{15mm}
            \def\y{7.5mm}
            \draw[very thick, dotted] (-0.25*\x,0) -- (0*\x, 0);
            \draw[very thick] (0*\x,0) -- (1*\x,0) node[midway, above] {$h_{2r-2}$};
            \draw[very thick] (1*\x,0) -- (1*\x,1*\y);
            \draw[very thick] (1*\x,0) -- (2*\x,0) node[midway, above] {$\sigma$};
            \draw[very thick] (2*\x,0) -- (2*\x,1*\y);
            \draw[very thick] (2*\x,0) -- (3*\x,0) node[midway, above] {$h_{2r}$};
            \draw[very thick] (3*\x,0) -- (4*\x,0) node[midway, above] {$\sigma$};
            \draw[very thick] (4*\x,0) -- (4*\x,1*\y);
            \draw[very thick] (4*\x,0) -- (5*\x,0) node[midway, above] {$h_{2r+2}$};
            \draw[very thick, dotted] (5*\x,0) -- (5.25*\x,0);
            \draw[very thick, blue] (3*\x,0) -- (3*\x,-1*\y) node[midway, left] {$\sigma$};
        }  \\
        &= \frac{1}{\sqrt{2}^L}\sum_{h_\text{even}}(-1)^{\sum_{j=1;j\neq r}^L h_{2j+1}(h_{2j} + h_{2j+2})}(-1)^{h_{2r+1}(1+h_{2r+2})}(-1)^{\epsilon(1+h_{2r+1}+h_{2r})}  \\  
        &\qquad \times (-1)^{1+h_{2r}}
        \diagrambase
        {
            \def\x{15mm}
            \def\y{7.5mm}
            \draw[very thick, dotted] (-0.25*\x,0) -- (0*\x, 0);
            \draw[very thick] (0*\x,0) -- (1*\x,0) node[midway, above] {$h_{2r-2}$};
            \draw[very thick] (1*\x,0) -- (1*\x,1*\y);
            \draw[very thick] (1*\x,0) -- (2*\x,0) node[midway, above] {$\sigma$};
            \draw[very thick] (2*\x,0) -- (2*\x,1*\y);
            \draw[very thick] (2*\x,0) -- (3*\x,0) node[midway, above] {$h_{2r}$};
            \draw[very thick] (3*\x,0) -- (4*\x,0) node[midway, above] {$\sigma$};
            \draw[very thick] (4*\x,0) -- (4*\x,1*\y);
            \draw[very thick] (4*\x,0) -- (5*\x,0) node[midway, above] {$h_{2r+2}$};
            \draw[very thick, dotted] (5*\x,0) -- (5.25*\x,0);
            \draw[very thick, blue] (3*\x,0) -- (3*\x,-1*\y) node[midway, left] {$\sigma$};
        } \, .
    \end{aligned}
\end{equation}

We will return to this momentarily. Now consider the reverse of the operator product we began with (shifting from $\psi^b_{\sigma,\mathsf{RH}}$ to $\psi^d_{\sigma,\mathsf{RH}}$): 

\begin{equation}
    \begin{aligned}
        \psi^d_{\sigma,\mathsf{RH}}\sigma^b_{\sigma,\mathsf{RH},\epsilon}|\phi\ket^b_\sigma &= 
        \diagrambase
        {
            \def\x{15mm}
            \def\y{7.5mm}
            \draw[very thick, dotted] (-0.25*\x,0) -- (0*\x, 0);
            \draw[very thick] (0*\x,0) -- (1*\x,0) node[midway, above] {$\sigma$};
            \draw[very thick] (1*\x,0) -- (1*\x,1*\y);
            \draw[very thick] (1*\x,0) -- (2*\x,0) node[midway, above] {$h_{2r-1}$};
            \draw[very thick] (2*\x,0) -- (2*\x,1*\y);
            \draw[very thick] (2*\x,0) -- (3*\x,0) node[midway, above] {$\sigma$};
            \draw[very thick] (3*\x,0) -- (4*\x,0) node[midway, above] {$h_{2r+1}$};
            \draw[very thick] (4*\x,0) -- (4*\x,1*\y);
            \draw[very thick] (4*\x,0) -- (5*\x,0) node[midway, above] {$\sigma$};
            \draw[very thick, dotted] (5*\x,0) -- (5.25*\x,0);
            \draw[very thick, blue] (3*\x,0) -- (3*\x,-0.5*\y);
            \draw[very thick, brown] (3*\x,-0.5*\y) -- (3*\x,-1*\y) node[midway, left] {\scriptsize $\epsilon$};
            \draw[very thick, blue] (3*\x,-1*\y) -- (3*\x,-1.5*\y) node[midway, right] {\scriptsize $\sigma$};
            \draw[very thick, blue] (3*\x,-0.5*\y) -- (5*\x,-0.5*\y) node[midway, below] {$\sigma$};
            \draw[very thick, dotted, blue] (5*\x,-0.5*\y) -- (5.25*\x,-0.5*\y);
            \draw[very thick, blue] (0*\x,-1*\y) -- (3*\x,-1*\y) node[midway, below] {$\sigma$};
            \draw[very thick, dotted, blue] (-0.25*\x,-1*\y) -- (0*\x,-1*\y);
            \draw[very thick, purple] (3*\x,-1.5*\y) -- (5*\x,-1.5*\y) node[midway, below] {$\psi$};
            \draw[very thick, dotted, purple] (5*\x,-1.5*\y) -- (5.25*\x,-1.5*\y);
            \draw[very thick, purple] (0,-2*\y) -- (3*\x,-2*\y) node[midway, below] {$\psi$};
            \draw[very thick, dotted, purple] (-0.25*\x,-2*\y) -- (0*\x,-2*\y);
            \draw[very thick, blue] (3*\x,-1.5*\y) -- (3*\x,-2*\y) node[midway, left] {\scriptsize $\sigma$};
            \draw[very thick, blue] (3*\x,-2*\y) -- (3*\x,-2.5*\y) node[midway, right] {\scriptsize $\sigma$};
        } \\[2em]
        &= \frac{1}{\sqrt{2}^L}\sum_{h_\text{even}}(-1)^{\sum_{j=1;j\neq r}^L h_{2j}(h_{2j-1} + h_{2j+1})}(-1)^{h_{2r}h_{2r-1}}(-1)^{\epsilon(h_{2r+1}+h_{2r})} \\
        & \qquad \times 
        \diagrambase
        {
            \def\x{15mm}
            \def\y{7.5mm}
            \draw[very thick, dotted] (-0.25*\x,0) -- (0*\x, 0);
            \draw[very thick] (0*\x,0) -- (1*\x,0) node[midway, above] {$h_{2r-2}$};
            \draw[very thick] (1*\x,0) -- (1*\x,1*\y);
            \draw[very thick] (1*\x,0) -- (2*\x,0) node[midway, above] {$\sigma$};
            \draw[very thick] (2*\x,0) -- (2*\x,1*\y);
            \draw[very thick] (2*\x,0) -- (3*\x,0) node[midway, above] {$h_{2r}$};
            \draw[very thick] (3*\x,0) -- (4*\x,0) node[midway, above] {$\sigma$};
            \draw[very thick] (4*\x,0) -- (4*\x,1*\y);
            \draw[very thick] (4*\x,0) -- (5*\x,0) node[midway, above] {$h_{2r+2}$};
            \draw[very thick, dotted] (5*\x,0) -- (5.25*\x,0);
            \draw[very thick, blue] (3*\x,0) -- (3*\x,-0.5*\y) node[midway, right] {\scriptsize $\sigma$};
            \draw[very thick, blue] (3*\x,-0.5*\y) -- (3*\x,-1*\y) node[midway, left] {\scriptsize $\sigma$};
            \draw[very thick, blue] (3*\x,-1*\y) -- (3*\x,-1.5*\y) node[near end, right] {\scriptsize $\sigma$};
            \draw[very thick, purple] (3*\x,-0.5*\y) -- (5*\x,-0.5*\y) node[midway, below] {$\psi$};
            \draw[very thick, dotted, purple] (5*\x,-0.5*\y) -- (5.25*\x,-0.5*\y);
            \draw[very thick, purple] (0*\x,-1*\y) -- (3*\x,-1*\y) node[midway, below] {$\psi$};
            \draw[very thick, dotted, purple] (-0.25*\x,-1*\y) -- (0*\x,-1*\y);
        }  \\[2 em]
        &= \frac{1}{\sqrt{2}^L}\sum_{h_\text{even}}(-1)^{\sum_{j=1;j\neq r}^L h_{2j}(h_{2j-1} + h_{2j+1})}(-1)^{h_{2r}h_{2r-1}}(-1)^{\epsilon(h_{2r+1}+h_{2r})}(-1)^{h_{2r}} \\
        &\qquad \times 
        \diagrambase
        {
            \def\x{15mm}
            \def\y{7.5mm}
            \draw[very thick, dotted] (-0.25*\x,0) -- (0*\x, 0);
            \draw[very thick] (0*\x,0) -- (1*\x,0) node[midway, above] {\scriptsize $1+h_{2r-2}$};
            \draw[very thick] (1*\x,0) -- (1*\x,1*\y);
            \draw[very thick] (1*\x,0) -- (2*\x,0) node[midway, above] {$\sigma$};
            \draw[very thick] (2*\x,0) -- (2*\x,1*\y);
            \draw[very thick] (2*\x,0) -- (3*\x,0) node[midway, above] {\scriptsize $1+h_{2r}$};
            \draw[very thick] (3*\x,0) -- (4*\x,0) node[midway, above] {$\sigma$};
            \draw[very thick] (4*\x,0) -- (4*\x,1*\y);
            \draw[very thick] (4*\x,0) -- (5*\x,0) node[midway, above] {\scriptsize $1+h_{2r+2}$};
            \draw[very thick, dotted] (5*\x,0) -- (5.25*\x,0);
            \draw[very thick, blue] (3*\x,0) -- (3*\x,-1*\y) node[midway, left] {$\sigma$};
        } 
    \end{aligned}
\end{equation}

We again rewrite the inner sum as
\begin{equation}
    \begin{aligned}
        \psi^d_{\sigma,\mathsf{RH}}\sigma^b_{\sigma,\mathsf{RH},\epsilon}|\phi\ket^b_\sigma &= \frac{1}{\sqrt{2}^L}\sum_{h_\text{even}}(-1)^{\sum_{j=1;j\neq r}^L h_{2j+1}(h_{2j} + h_{2j+2})}(-1)^{h_{2r+1}h_{2r+2}}(-1)^{\epsilon(h_{2r+1}+h_{2r})}(-1)^{h_{2r}} \\  
        &\qquad \times 
        \diagrambase
        {
            \def\x{15mm}
            \def\y{7.5mm}
            \draw[very thick, dotted] (-0.25*\x,0) -- (0*\x, 0);
            \draw[very thick] (0*\x,0) -- (1*\x,0) node[midway, above] {\scriptsize $1+h_{2r-2}$};
            \draw[very thick] (1*\x,0) -- (1*\x,1*\y);
            \draw[very thick] (1*\x,0) -- (2*\x,0) node[midway, above] {$\sigma$};
            \draw[very thick] (2*\x,0) -- (2*\x,1*\y);
            \draw[very thick] (2*\x,0) -- (3*\x,0) node[midway, above] {\scriptsize $1+h_{2r}$};
            \draw[very thick] (3*\x,0) -- (4*\x,0) node[midway, above] {$\sigma$};
            \draw[very thick] (4*\x,0) -- (4*\x,1*\y);
            \draw[very thick] (4*\x,0) -- (5*\x,0) node[midway, above] {\scriptsize $1+h_{2r+2}$};
            \draw[very thick, dotted] (5*\x,0) -- (5.25*\x,0);
            \draw[very thick, blue] (3*\x,0) -- (3*\x,-1*\y) node[midway, left] {$\sigma$};
        }\, ,
    \end{aligned}
\end{equation}

in order to make shifting the degrees of freedom simpler:

\begin{equation}
    \begin{aligned}
        \psi^d_{\sigma,\mathsf{RH}}\sigma^b_{\sigma,\mathsf{RH},\epsilon}|\phi\ket^b_\sigma &= \frac{1}{\sqrt{2}^L}\sum_{h_\text{even}}(-1)^{\sum_{j=1;j\neq r}^L h_{2j+1}(h_{2j} + h_{2j+2})}(-1)^{h_{2r+1}(1+h_{2r+2})}(-1)^{\epsilon(1+h_{2r+1}+h_{2r})} \\  
        &\qquad \times (-1)^{1+h_{2r}}
        \diagrambase
        {
            \def\x{15mm}
            \def\y{7.5mm}
            \draw[very thick, dotted] (-0.25*\x,0) -- (0*\x, 0);
            \draw[very thick] (0*\x,0) -- (1*\x,0) node[midway, above] {$h_{2r-2}$};
            \draw[very thick] (1*\x,0) -- (1*\x,1*\y);
            \draw[very thick] (1*\x,0) -- (2*\x,0) node[midway, above] {$\sigma$};
            \draw[very thick] (2*\x,0) -- (2*\x,1*\y);
            \draw[very thick] (2*\x,0) -- (3*\x,0) node[midway, above] {$h_{2r}$};
            \draw[very thick] (3*\x,0) -- (4*\x,0) node[midway, above] {$\sigma$};
            \draw[very thick] (4*\x,0) -- (4*\x,1*\y);
            \draw[very thick] (4*\x,0) -- (5*\x,0) node[midway, above] {$h_{2r+2}$};
            \draw[very thick, dotted] (5*\x,0) -- (5.25*\x,0);
            \draw[very thick, blue] (3*\x,0) -- (3*\x,-1*\y) node[midway, left] {$\sigma$};
        }\, .
    \end{aligned}
\end{equation}

But this is exactly where we left the simplification of $\sigma^b_{\sigma,\mathsf{RH},\epsilon}\psi^b_{\sigma,\mathsf{RH}}|\phi\ket^b_\sigma$. Thus we must conclude $\psi^d_{\sigma,\mathsf{RH}}\sigma^b_{\sigma,\mathsf{RH},\epsilon}=\sigma^b_{\sigma,\mathsf{RH},\epsilon}\psi^b_{\sigma,\mathsf{RH}}$. 

To summarize, we have the following result:
\begin{equation}
    \psi^d_{\sigma,\mathsf{RH}}\sigma^b_{\sigma,\mathsf{RH},\epsilon}=\sigma^b_{\sigma,\mathsf{RH},\epsilon}\psi^b_{\sigma,\mathsf{RH}} = -(-1)^\epsilon \sigma^b_{\sigma,\mathsf{RH},1+\epsilon} \, .
\end{equation}

Let's look at a mixed-handedness case. Consider
\begin{equation}
    \begin{aligned}
        \sigma^b_{\sigma,\mathsf{LH},\epsilon}\psi^b_{\sigma,\mathsf{RH}}|\phi\ket^b_\sigma &= 
        \diagrambase
        {
            \def\x{15mm}
            \def\y{7.5mm}
            \draw[very thick, dotted] (-0.25*\x,0) -- (0*\x, 0);
            \draw[very thick] (0*\x,0) -- (1*\x,0) node[midway, above] {$\sigma$};
            \draw[very thick] (1*\x,0) -- (1*\x,1*\y);
            \draw[very thick] (1*\x,0) -- (2*\x,0) node[midway, above] {$h_{2r-1}$};
            \draw[very thick] (2*\x,0) -- (2*\x,1*\y);
            \draw[very thick] (2*\x,0) -- (3*\x,0) node[midway, above] {$\sigma$};
            \draw[very thick] (3*\x,0) -- (4*\x,0) node[midway, above] {$h_{2r+1}$};
            \draw[very thick] (4*\x,0) -- (4*\x,1*\y);
            \draw[very thick] (4*\x,0) -- (5*\x,0) node[midway, above] {$\sigma$};
            \draw[very thick, dotted] (5*\x,0) -- (5.25*\x,0);
            \draw[very thick, blue] (3*\x,0) -- (3*\x,-0.5*\y) node[midway, right] {\scriptsize $\sigma$};
            \draw[very thick, blue] (3*\x,-0.5*\y) -- (3*\x,-1*\y) node[midway, left] {\scriptsize $\sigma$};
            \draw[very thick, blue] (3*\x,-1*\y) -- (3*\x,-1.5*\y) node[midway, right] {\scriptsize $\sigma$};
            \draw[very thick, purple] (3*\x,-0.5*\y) -- (5*\x,-0.5*\y) node[midway, below] {$\psi$};
            \draw[very thick, dotted, purple] (5*\x,-0.5*\y) -- (5.25*\x,-0.5*\y);
            \draw[very thick, purple] (0*\x,-1*\y) -- (3*\x,-1*\y) node[midway, above] {$\psi$};
            \draw[very thick, dotted, purple] (-0.25*\x,-1*\y) -- (0*\x,-1*\y);
            \draw[very thick, blue] (0*\x,-1.5*\y) -- (3*\x,-1.5*\y) node[midway, below] {$\sigma$};
            \draw[very thick, dotted, blue] (-0.25*\x,-1.5*\y) -- (0*\x,-1.5*\y);
            \draw[very thick, blue] (3*\x,-2*\y) -- (5*\x,-2*\y) node[midway, below] {$\sigma$};
            \draw[very thick, dotted, blue] (5*\x,-2*\y) -- (5.25*\x,-2*\y);
            \draw[very thick, brown] (3*\x,-1.5*\y) -- (3*\x,-2*\y) node[midway, left] {\scriptsize $\epsilon$};
            \draw[very thick, blue] (3*\x,-2*\y) -- (3*\x,-2.5*\y) node[midway, right] {\scriptsize $\sigma$};
        } \\[2em]
        &= (-1)^{1+h_{2r+1}}
        \diagrambase
        {
            \def\x{15mm}
            \def\y{7.5mm}
            \draw[very thick, dotted] (-0.25*\x,0) -- (0*\x, 0);
            \draw[very thick] (0*\x,0) -- (1*\x,0) node[midway, above] {$\sigma$};
            \draw[very thick] (1*\x,0) -- (1*\x,1*\y);
            \draw[very thick] (1*\x,0) -- (2*\x,0) node[midway, above] {\scriptsize $1+h_{2r-1}$};
            \draw[very thick] (2*\x,0) -- (2*\x,1*\y);
            \draw[very thick] (2*\x,0) -- (3*\x,0) node[midway, above] {$\sigma$};
            \draw[very thick] (3*\x,0) -- (4*\x,0) node[midway, above] {\scriptsize $1+h_{2r+1}$};
            \draw[very thick] (4*\x,0) -- (4*\x,1*\y);
            \draw[very thick] (4*\x,0) -- (5*\x,0) node[midway, above] {$\sigma$};
            \draw[very thick, dotted] (5*\x,0) -- (5.25*\x,0);
            \draw[very thick, blue] (3*\x,0*\y) -- (3*\x,-0.5*\y) node[midway, right] {\scriptsize $\sigma$};
            \draw[very thick, dotted, blue] (-0.25*\x,-0.5*\y) -- (0*\x,-0.5*\y);
            \draw[very thick, blue] (3*\x,-1*\y) -- (5*\x,-1*\y) node[midway, below] {$\sigma$};
            \draw[very thick, dotted, blue] (5*\x,-1*\y) -- (5.25*\x,-1*\y);
            \draw[very thick, blue] (0*\x,-0.5*\y) -- (3*\x,-0.5*\y) node[midway, below] {$\sigma$};
            \draw[very thick, brown] (3*\x,-0.5*\y) -- (3*\x,-1*\y) node[midway, left] {\scriptsize $\epsilon$};
            \draw[very thick, blue] (3*\x,-1*\y) -- (3*\x,-1.5*\y) node[midway, right] {\scriptsize $\sigma$};
        } \\[2em]
        &= \frac{1}{\sqrt{2}^{L-1}}\sum_{h_\text{even},h_{2r}=1+\epsilon+h_{2r+1}}(-1)^{\sum_{j=1;j\neq r}^L h_{2j}(h_{2j-1} + h_{2j+1})} (-1)^{(1+h_{2r-1})(1+\epsilon+h_{2r+1})}(-1)^{1+h_{2r+1}} \\
        &\qquad \times 
        \diagrambase
        {
            \def\x{15mm}
            \def\y{7.5mm}
            \draw[very thick, dotted] (-0.25*\x,0) -- (0*\x, 0);
            \draw[very thick] (0*\x,0) -- (1*\x,0) node[midway, above] {$h_{2r-2}$};
            \draw[very thick] (1*\x,0) -- (1*\x,1*\y);
            \draw[very thick] (1*\x,0) -- (2*\x,0) node[midway, above] {$\sigma$};
            \draw[very thick] (2*\x,0) -- (2*\x,1*\y);
            \draw[very thick] (2*\x,0) -- (3*\x,0) node[midway, above] {\tiny $1{+}\epsilon{+}h_{2r+1}$};
            \draw[very thick] (3*\x,0) -- (4*\x,0) node[midway, above] {$\sigma$};
            \draw[very thick] (4*\x,0) -- (4*\x,1*\y);
            \draw[very thick] (4*\x,0) -- (5*\x,0) node[midway, above] {$h_{2r+2}$};
            \draw[very thick, dotted] (5*\x,0) -- (5.25*\x,0);
            \draw[very thick, blue] (3*\x,0) -- (3*\x,-1*\y) node[midway, left] {$\sigma$};
        } \, .
    \end{aligned}
\end{equation}

This time, we notice that this is equivalent to

\begin{equation}
    \begin{aligned}
        \sigma^b_{\sigma,\mathsf{LH},\epsilon}\psi^b_{\sigma,\mathsf{RH}}|\phi\ket^b_\sigma &= \frac{1}{\sqrt{2}^{L-1}}\sum_{h_\text{even},h_{2r}=1+\epsilon+h_{2r+1}}(-1)^{\sum_{j=1;j\neq r}^L h_{2j}(h_{2j-1} + h_{2j+1})} (-1)^{h_{2r-1}(1+\epsilon+h_{2r+1})}(-1)^\epsilon  \\
        &\qquad \times 
        \diagrambase
        {
            \def\x{15mm}
            \def\y{7.5mm}
            \draw[very thick, dotted] (-0.25*\x,0) -- (0*\x, 0);
            \draw[very thick] (0*\x,0) -- (1*\x,0) node[midway, above] {$h_{2r-2}$};
            \draw[very thick] (1*\x,0) -- (1*\x,1*\y);
            \draw[very thick] (1*\x,0) -- (2*\x,0) node[midway, above] {$\sigma$};
            \draw[very thick] (2*\x,0) -- (2*\x,1*\y);
            \draw[very thick] (2*\x,0) -- (3*\x,0) node[midway, above] {\tiny $1{+}\epsilon{+}h_{2r+1}$};
            \draw[very thick] (3*\x,0) -- (4*\x,0) node[midway, above] {$\sigma$};
            \draw[very thick] (4*\x,0) -- (4*\x,1*\y);
            \draw[very thick] (4*\x,0) -- (5*\x,0) node[midway, above] {$h_{2r+2}$};
            \draw[very thick, dotted] (5*\x,0) -- (5.25*\x,0);
            \draw[very thick, blue] (3*\x,0) -- (3*\x,-1*\y) node[midway, left] {$\sigma$};
        } \\
        &= (-1)^\epsilon \sigma^b_{\sigma,\mathsf{LH},1+\epsilon}|\phi\ket^b_\sigma \, .
    \end{aligned}
\end{equation}

Continuing on, we rework the inner sum as 
\begin{equation}
    \begin{aligned}
        \sigma^b_{\sigma,\mathsf{LH},\epsilon}\psi^b_{\sigma,\mathsf{RH}}|\phi\ket^b_\sigma &= \frac{1}{\sqrt{2}^{L-1}}\sum_{\substack{h_\text{even} \\ h_{2r}=1+\epsilon+h_{2r+1}}}(-1)^{\sum_{j=1;j\neq r,r-1}^L h_{2j+1}(h_{2j} + h_{2j+2})} (-1)^{h_{2r-1}h_{2r-2}}  \\
        &\qquad \times (-1)^{h_{2r+1}h_{2r+2}}(-1)^{h_{2r-1}(\epsilon+h_{2r+1})}(-1)^{\epsilon+h_{2r-1}} \\
        &\qquad \times 
        \diagrambase
        {
            \def\x{15mm}
            \def\y{7.5mm}
            \draw[very thick, dotted] (-0.25*\x,0) -- (0*\x, 0);
            \draw[very thick] (0*\x,0) -- (1*\x,0) node[midway, above] {$h_{2r-2}$};
            \draw[very thick] (1*\x,0) -- (1*\x,1*\y);
            \draw[very thick] (1*\x,0) -- (2*\x,0) node[midway, above] {$\sigma$};
            \draw[very thick] (2*\x,0) -- (2*\x,1*\y);
            \draw[very thick] (2*\x,0) -- (3*\x,0) node[midway, above] {\tiny $1{+}\epsilon{+}h_{2r+1}$};
            \draw[very thick] (3*\x,0) -- (4*\x,0) node[midway, above] {$\sigma$};
            \draw[very thick] (4*\x,0) -- (4*\x,1*\y);
            \draw[very thick] (4*\x,0) -- (5*\x,0) node[midway, above] {$h_{2r+2}$};
            \draw[very thick, dotted] (5*\x,0) -- (5.25*\x,0);
            \draw[very thick, blue] (3*\x,0) -- (3*\x,-1*\y) node[midway, left] {$\sigma$};
        } \, . 
    \end{aligned}
\end{equation}

Now consider the product
\begin{equation}
    \begin{aligned}
        \psi^d_{\sigma,\mathsf{RH}}\sigma^b_{\sigma,\mathsf{LH},\epsilon}|\phi\ket^b_\sigma &= 
        \diagrambase
        {
            \def\x{15mm}
            \def\y{7.5mm}
            \draw[very thick, dotted] (-0.25*\x,0) -- (0*\x, 0);
            \draw[very thick] (0*\x,0) -- (1*\x,0) node[midway, above] {$\sigma$};
            \draw[very thick] (1*\x,0) -- (1*\x,1*\y);
            \draw[very thick] (1*\x,0) -- (2*\x,0) node[midway, above] {$h_{2r-1}$};
            \draw[very thick] (2*\x,0) -- (2*\x,1*\y);
            \draw[very thick] (2*\x,0) -- (3*\x,0) node[midway, above] {$\sigma$};
            \draw[very thick] (3*\x,0) -- (4*\x,0) node[midway, above] {$h_{2r+1}$};
            \draw[very thick] (4*\x,0) -- (4*\x,1*\y);
            \draw[very thick] (4*\x,0) -- (5*\x,0) node[midway, above] {$\sigma$};
            \draw[very thick, dotted] (5*\x,0) -- (5.25*\x,0);
            \draw[very thick, blue] (3*\x,0) -- (3*\x,-0.5*\y);
            \draw[very thick, brown] (3*\x,-0.5*\y) -- (3*\x,-1*\y) node[midway, left] {\scriptsize $\epsilon$};
            \draw[very thick, blue] (3*\x,-1*\y) -- (3*\x,-1.5*\y) node[midway, right] {\scriptsize $\sigma$};
            \draw[very thick, blue] (0*\x,-0.5*\y) -- (3*\x,-0.5*\y) node[midway, below] {$\sigma$};
            \draw[very thick, dotted, blue] (5*\x,-1*\y) -- (5.25*\x,-1*\y);
            \draw[very thick, blue] (3*\x,-1*\y) -- (5*\x,-1*\y) node[midway, above] {$\sigma$};
            \draw[very thick, dotted, blue] (-0.25*\x,-0.5*\y) -- (0*\x,-0.5*\y);
            \draw[very thick, purple] (3*\x,-1.5*\y) -- (5*\x,-1.5*\y) node[midway, below] {$\psi$};
            \draw[very thick, dotted, purple] (5*\x,-1.5*\y) -- (5.25*\x,-1.5*\y);
            \draw[very thick, purple] (0,-2*\y) -- (3*\x,-2*\y) node[midway, below] {$\psi$};
            \draw[very thick, dotted, purple] (-0.25*\x,-2*\y) -- (0*\x,-2*\y);
            \draw[very thick, blue] (3*\x,-1.5*\y) -- (3*\x,-2*\y) node[midway, left] {\scriptsize $\sigma$};
            \draw[very thick, blue] (3*\x,-2*\y) -- (3*\x,-2.5*\y) node[midway, right] {\scriptsize $\sigma$};
        } \\[2em]
        &= \frac{1}{\sqrt{2}^{L-1}}\sum_{h_\text{even},h_{2r}=\epsilon+h_{2r+1}} (-1)^{\sum_{j=1;j\neq r}^L h_{2j}(h_{2j-1} + h_{2j+1})}(-1)^{h_{2r-1}(\epsilon+h_{2r+1})} \\
        &\qquad \times 
        \diagrambase
        {
            \def\x{15mm}
            \def\y{7.5mm}
            \draw[very thick, dotted] (-0.25*\x,0) -- (0*\x, 0);
            \draw[very thick] (0*\x,0) -- (1*\x,0) node[midway, above] {$h_{2r-2}$};
            \draw[very thick] (1*\x,0) -- (1*\x,1*\y);
            \draw[very thick] (1*\x,0) -- (2*\x,0) node[midway, above] {$\sigma$};
            \draw[very thick] (2*\x,0) -- (2*\x,1*\y);
            \draw[very thick] (2*\x,0) -- (3*\x,0) node[midway, above] {\scriptsize $\epsilon+h_{2r+1}$};
            \draw[very thick] (3*\x,0) -- (4*\x,0) node[midway, above] {$\sigma$};
            \draw[very thick] (4*\x,0) -- (4*\x,1*\y);
            \draw[very thick] (4*\x,0) -- (5*\x,0) node[midway, above] {$h_{2r+2}$};
            \draw[very thick, dotted] (5*\x,0) -- (5.25*\x,0);
            \draw[very thick, blue] (3*\x,0) -- (3*\x,-0.5*\y) node[midway, right] {\scriptsize $\sigma$};
            \draw[very thick, blue] (3*\x,-0.5*\y) -- (3*\x,-1*\y) node[midway, left] {\scriptsize $\sigma$};
            \draw[very thick, blue] (3*\x,-1*\y) -- (3*\x,-1.5*\y) node[near end, right] {\scriptsize $\sigma$};
            \draw[very thick, purple] (3*\x,-0.5*\y) -- (5*\x,-0.5*\y) node[midway, below] {$\psi$};
            \draw[very thick, dotted, purple] (5*\x,-0.5*\y) -- (5.25*\x,-0.5*\y);
            \draw[very thick, purple] (0*\x,-1*\y) -- (3*\x,-1*\y) node[midway, below] {$\psi$};
            \draw[very thick, dotted, purple] (-0.25*\x,-1*\y) -- (0*\x,-1*\y);
        }   \\[2 em]
        &= \frac{1}{\sqrt{2}^{L-1}}\sum_{h_\text{even},h_{2r}=\epsilon+h_{2r+1}} (-1)^{\sum_{j=1;j\neq r}^L h_{2j}(h_{2j-1} + h_{2j+1})}(-1)^{h_{2r-1}(\epsilon+h_{2r+1})}(-1)^{\epsilon+h_{2r+1}} \\
        &\qquad \times 
        \diagrambase
        {
            \def\x{15mm}
            \def\y{7.5mm}
            \draw[very thick, dotted] (-0.25*\x,0) -- (0*\x, 0);
            \draw[very thick] (0*\x,0) -- (1*\x,0) node[midway, above] {\scriptsize $1+h_{2r-2}$};
            \draw[very thick] (1*\x,0) -- (1*\x,1*\y);
            \draw[very thick] (1*\x,0) -- (2*\x,0) node[midway, above] {$\sigma$};
            \draw[very thick] (2*\x,0) -- (2*\x,1*\y);
            \draw[very thick] (2*\x,0) -- (3*\x,0) node[midway, above] {\tiny $1{+}\epsilon{+}h_{2r+1}$};
            \draw[very thick] (3*\x,0) -- (4*\x,0) node[midway, above] {$\sigma$};
            \draw[very thick] (4*\x,0) -- (4*\x,1*\y);
            \draw[very thick] (4*\x,0) -- (5*\x,0) node[midway, above] {\scriptsize $1+h_{2r+2}$};
            \draw[very thick, dotted] (5*\x,0) -- (5.25*\x,0);
            \draw[very thick, blue] (3*\x,0) -- (3*\x,-1*\y) node[midway, left] { $\sigma$};
        } \, .  
    \end{aligned}
\end{equation}

We again rewrite the inner terms to make shifting the degrees of freedom more natural:
\begin{equation}
    \begin{aligned}
        \psi^d_{\sigma,\mathsf{RH}}\sigma^b_{\sigma,\mathsf{LH},\epsilon}|\phi\ket^b_\sigma &= \frac{1}{\sqrt{2}^{L-1}}\sum_{h_\text{even},h_{2r}=\epsilon+h_{2r+1}} (-1)^{\sum_{j=1;j\neq r,r-1}^L h_{2j+1}(h_{2j} + h_{2j+2})}(-1)^{h_{2r-1}h_{2r-2}} \\
        &\qquad\times (-1)^{h_{2r+1}h_{2r+2}}(-1)^{h_{2r-1}(\epsilon+h_{2r+1})}(-1)^{\epsilon+h_{2r+1}} \\
        &\qquad \times 
        \diagrambase
        {
            \def\x{15mm}
            \def\y{7.5mm}
            \draw[very thick, dotted] (-0.25*\x,0) -- (0*\x, 0);
            \draw[very thick] (0*\x,0) -- (1*\x,0) node[midway, above] {\scriptsize $1+h_{2r-2}$};
            \draw[very thick] (1*\x,0) -- (1*\x,1*\y);
            \draw[very thick] (1*\x,0) -- (2*\x,0) node[midway, above] {$\sigma$};
            \draw[very thick] (2*\x,0) -- (2*\x,1*\y);
            \draw[very thick] (2*\x,0) -- (3*\x,0) node[midway, above] {\tiny $1{+}\epsilon{+}h_{2r+1}$};
            \draw[very thick] (3*\x,0) -- (4*\x,0) node[midway, above] {$\sigma$};
            \draw[very thick] (4*\x,0) -- (4*\x,1*\y);
            \draw[very thick] (4*\x,0) -- (5*\x,0) node[midway, above] {\scriptsize $1+h_{2r+2}$};
            \draw[very thick, dotted] (5*\x,0) -- (5.25*\x,0);
            \draw[very thick, blue] (3*\x,0) -- (3*\x,-1*\y) node[midway, left] { $\sigma$};
        }  \\[2em]
        &= \frac{1}{\sqrt{2}^{L-1}}\sum_{h_\text{even},h_{2r}=\epsilon+h_{2r+1}} (-1)^{\sum_{j=1;j\neq r,r-1}^L h_{2j+1}(h_{2j} + h_{2j+2})}(-1)^{h_{2r-1}(1+h_{2r-2})}  \\
        &\qquad\times (-1)^{h_{2r+1}(1+h_{2r+2})}(-1)^{h_{2r-1}(\epsilon+h_{2r+1})}(-1)^{\epsilon+h_{2r+1}} \\
        &\qquad \times 
        \diagrambase
        {
            \def\x{15mm}
            \def\y{7.5mm}
            \draw[very thick, dotted] (-0.25*\x,0) -- (0*\x, 0);
            \draw[very thick] (0*\x,0) -- (1*\x,0) node[midway, above] {$h_{2r-2}$};
            \draw[very thick] (1*\x,0) -- (1*\x,1*\y);
            \draw[very thick] (1*\x,0) -- (2*\x,0) node[midway, above] {$\sigma$};
            \draw[very thick] (2*\x,0) -- (2*\x,1*\y);
            \draw[very thick] (2*\x,0) -- (3*\x,0) node[midway, above] {\tiny $1{+}\epsilon{+}h_{2r+1}$};
            \draw[very thick] (3*\x,0) -- (4*\x,0) node[midway, above] {$\sigma$};
            \draw[very thick] (4*\x,0) -- (4*\x,1*\y);
            \draw[very thick] (4*\x,0) -- (5*\x,0) node[midway, above] {$h_{2r+2}$};
            \draw[very thick, dotted] (5*\x,0) -- (5.25*\x,0);
            \draw[very thick, blue] (3*\x,0) -- (3*\x,-1*\y) node[midway, left] { $\sigma$};
        }  \\[2em]
        &= \frac{1}{\sqrt{2}^{L-1}}\sum_{h_\text{even},h_{2r}=\epsilon+h_{2r+1}} (-1)^{\sum_{j=1;j\neq r,r-1}^L h_{2j+1}(h_{2j} + h_{2j+2})}(-1)^{h_{2r-1}h_{2r-2}}  \\
        &\qquad\times (-1)^{h_{2r+1}h_{2r+2}}(-1)^{h_{2r-1}(\epsilon+h_{2r+1})}(-1)^{\epsilon+h_{2r-1}} \\
        &\qquad \times 
        \diagrambase
        {
            \def\x{15mm}
            \def\y{7.5mm}
            \draw[very thick, dotted] (-0.25*\x,0) -- (0*\x, 0);
            \draw[very thick] (0*\x,0) -- (1*\x,0) node[midway, above] {$h_{2r-2}$};
            \draw[very thick] (1*\x,0) -- (1*\x,1*\y);
            \draw[very thick] (1*\x,0) -- (2*\x,0) node[midway, above] {$\sigma$};
            \draw[very thick] (2*\x,0) -- (2*\x,1*\y);
            \draw[very thick] (2*\x,0) -- (3*\x,0) node[midway, above] {\tiny $1{+}\epsilon{+}h_{2r+1}$};
            \draw[very thick] (3*\x,0) -- (4*\x,0) node[midway, above] {$\sigma$};
            \draw[very thick] (4*\x,0) -- (4*\x,1*\y);
            \draw[very thick] (4*\x,0) -- (5*\x,0) node[midway, above] {$h_{2r+2}$};
            \draw[very thick, dotted] (5*\x,0) -- (5.25*\x,0);
            \draw[very thick, blue] (3*\x,0) -- (3*\x,-1*\y) node[midway, left] { $\sigma$};
        }  \, .
    \end{aligned}
\end{equation}

But this is the same as $\sigma^b_{\sigma,\mathsf{LH},\epsilon}\psi^b_{\sigma,\mathsf{RH}}|\phi\ket^b_\sigma$. Thus

\begin{equation}
    \psi^d_{\sigma,\mathsf{RH}} \sigma^b_{\sigma,\mathsf{LH},\epsilon} = \sigma^b_{\sigma,\mathsf{LH},\epsilon}\psi^b_{\sigma,\mathsf{RH}} = (-1)^\epsilon \sigma^b_{\sigma,\mathsf{LH},1+\epsilon} \, .
\end{equation}

Similar arguments for the remaining two cases (one additional same-handedness and mixed-handedness case each) let us conclude that 

\begin{equation}
    \begin{aligned}
        \psi^d_{\sigma,\mathsf{H}_2} \sigma^b_{\sigma,\mathsf{H}_1,\epsilon} &= \sigma^b_{\sigma,\mathsf{H}_1,\epsilon} \psi^b_{\sigma,\mathsf{H}_2} = 
        \begin{cases}
            -(-1)^\epsilon \sigma^b_{\sigma,\mathsf{H}_1,1+\epsilon}\, , & \text{same handedness} \\
            +(-1)^\epsilon \sigma^b_{\sigma,\mathsf{H}_1,1+\epsilon}\, , & \text{mixed handedness}
        \end{cases} \, .
    \end{aligned}
\end{equation}

We can derive the same result by first simplifying the topological line operators beneath the anyon chain using $F$-moves, rather than directly applying them to the state. For example, we see that 
\begin{align}
    \psi^d_{\sigma,\mathsf{RH}}\sigma^b_{\sigma,\mathsf{RH},\epsilon}|\phi\ket^b_\sigma &= 
    \diagramcenter
    {
        \def\x{15mm}
        \def\y{7.5mm}
        \draw[very thick, dotted] (-0.25*\x,0) -- (0*\x, 0);
        \draw[very thick] (0*\x,0) -- (1*\x,0) node[midway, above] {$\sigma$};
        \draw[very thick] (1*\x,0) -- (1*\x,1*\y);
        \draw[very thick] (1*\x,0) -- (2*\x,0) node[midway, above] {$h_{2r-1}$};
        \draw[very thick] (2*\x,0) -- (2*\x,1*\y);
        \draw[very thick] (2*\x,0) -- (3*\x,0) node[midway, above] {$\sigma$};
        \draw[very thick] (3*\x,0) -- (4*\x,0) node[midway, above] {$h_{2r+1}$};
        \draw[very thick] (4*\x,0) -- (4*\x,1*\y);
        \draw[very thick] (4*\x,0) -- (5*\x,0) node[midway, above] {$\sigma$};
        \draw[very thick, dotted] (5*\x,0) -- (5.25*\x,0);
        \draw[very thick, blue] (3*\x,0) -- (3*\x,-0.5*\y);
        \draw[very thick, brown] (3*\x,-0.5*\y) -- (3*\x,-1*\y) node[midway, left] {\scriptsize $\epsilon$};
        \draw[very thick, blue] (3*\x,-1*\y) -- (3*\x,-1.5*\y) node[midway, right] {\scriptsize $\sigma$};
        \draw[very thick, blue] (3*\x,-0.5*\y) -- (5*\x,-0.5*\y) node[midway, below] {$\sigma$};
        \draw[very thick, dotted, blue] (5*\x,-0.5*\y) -- (5.25*\x,-0.5*\y);
        \draw[very thick, blue] (0*\x,-1*\y) -- (3*\x,-1*\y) node[midway, below] {$\sigma$};
        \draw[very thick, dotted, blue] (-0.25*\x,-1*\y) -- (0*\x,-1*\y);
        \draw[very thick, purple] (3*\x,-1.5*\y) -- (5*\x,-1.5*\y) node[midway, below] {$\psi$};
        \draw[very thick, dotted, purple] (5*\x,-1.5*\y) -- (5.25*\x,-1.5*\y);
        \draw[very thick, purple] (0,-2*\y) -- (3*\x,-2*\y) node[midway, below] {$\psi$};
        \draw[very thick, dotted, purple] (-0.25*\x,-2*\y) -- (0*\x,-2*\y);
        \draw[very thick, blue] (3*\x,-1.5*\y) -- (3*\x,-2*\y) node[midway, left] {\scriptsize $\sigma$};
        \draw[very thick, blue] (3*\x,-2*\y) -- (3*\x,-2.5*\y) node[midway, right] {\scriptsize $\sigma$};
    } \\[2em]
    &= \diagrambase
    {
        \def\x{15mm}
        \def\y{7.5mm}
        \draw[very thick, dotted] (-0.25*\x,0) -- (0*\x, 0);
        \draw[very thick] (0*\x,0) -- (1*\x,0) node[midway, above] {$\sigma$};
        \draw[very thick] (1*\x,0) -- (1*\x,1*\y);
        \draw[very thick] (1*\x,0) -- (2*\x,0) node[midway, above] {$h_{2r-1}$};
        \draw[very thick] (2*\x,0) -- (2*\x,1*\y);
        \draw[very thick] (2*\x,0) -- (3*\x,0) node[midway, above] {$\sigma$};
        \draw[very thick] (3*\x,0) -- (4*\x,0) node[midway, above] {$h_{2r+1}$};
        \draw[very thick] (4*\x,0) -- (4*\x,1*\y);
        \draw[very thick] (4*\x,0) -- (5*\x,0) node[midway, above] {$\sigma$};
        \draw[very thick, dotted] (5*\x,0) -- (5.25*\x,0);
        \draw[very thick, blue] (3*\x,0) -- (3*\x,-0.5*\y);
        \draw[very thick, brown] (3*\x,-0.5*\y) -- (3*\x,-1*\y) node[midway, left] {\scriptsize $\epsilon$};
        \draw[very thick, blue] (3*\x,-1*\y) -- (3*\x,-1.5*\y) node[midway, right] {\scriptsize $\sigma$};
        \draw[very thick, blue] (3*\x,-0.5*\y) -- (5*\x,-0.5*\y) node[near end, below] {$\sigma$};
        \draw[very thick, dotted, blue] (5*\x,-0.5*\y) -- (5.25*\x,-0.5*\y);
        \draw[very thick, blue] (0*\x,-1*\y) -- (3*\x,-1*\y) node[midway, below] {$\sigma$};
        \draw[very thick, dotted, blue] (-0.25*\x,-1*\y) -- (0*\x,-1*\y);
        \draw[very thick, purple, rounded corners=10pt] (3*\x,-1.5*\y) -- (4*\x,-1.5*\y) -- (4*\x, -0.5*\y) node[near start, below] {$\psi$};
        \draw[very thick, purple, rounded corners=10pt] (2*\x,-1*\y) -- (2*\x,-2*\y) -- (3*\x,-2*\y) node[near start, below] {$\psi$};
        \draw[very thick, blue] (3*\x,-1.5*\y) -- (3*\x,-2*\y) node[midway, left] {\scriptsize $\sigma$};
        \draw[very thick, blue] (3*\x,-2*\y) -- (3*\x,-2.5*\y) node[midway, right] {\scriptsize $\sigma$};
    } \\[2em]
    &= - \diagrambase
    {
        \def\x{15mm}
        \def\y{7.5mm}
        \draw[very thick, dotted] (-0.25*\x,0) -- (0*\x, 0);
        \draw[very thick] (0*\x,0) -- (1*\x,0) node[midway, above] {$\sigma$};
        \draw[very thick] (1*\x,0) -- (1*\x,1*\y);
        \draw[very thick] (1*\x,0) -- (2*\x,0) node[midway, above] {$h_{2r-1}$};
        \draw[very thick] (2*\x,0) -- (2*\x,1*\y);
        \draw[very thick] (2*\x,0) -- (3*\x,0) node[midway, above] {$\sigma$};
        \draw[very thick] (3*\x,0) -- (4*\x,0) node[midway, above] {$h_{2r+1}$};
        \draw[very thick] (4*\x,0) -- (4*\x,1*\y);
        \draw[very thick] (4*\x,0) -- (5*\x,0) node[midway, above] {$\sigma$};
        \draw[very thick, dotted] (5*\x,0) -- (5.25*\x,0);
        \draw[very thick, blue] (3*\x,0) -- (3*\x,-0.5*\y);
        \draw[very thick, brown] (3*\x,-0.5*\y) -- (3*\x,-1*\y) node[midway, left] {\scriptsize $\epsilon$};
        \draw[very thick, blue] (3*\x,-1*\y) -- (3*\x,-1.5*\y) node[midway, right] {\scriptsize $\sigma$};
        \draw[very thick, blue] (3*\x,-0.5*\y) -- (5*\x,-0.5*\y) node[near end, below] {$\sigma$};
        \draw[very thick, dotted, blue] (5*\x,-0.5*\y) -- (5.25*\x,-0.5*\y);
        \draw[very thick, blue] (0*\x,-1*\y) -- (3*\x,-1*\y) node[midway, below] {$\sigma$};
        \draw[very thick, dotted, blue] (-0.25*\x,-1*\y) -- (0*\x,-1*\y);
        \draw[very thick, purple, rounded corners=10pt] (3*\x,-2*\y) -- (4*\x,-2*\y) -- (4*\x, -0.5*\y) node[near start, below] {$\psi$};
        \draw[very thick, purple, rounded corners=10pt] (2*\x,-1*\y) -- (2*\x,-1.5*\y) -- (3*\x,-1.5*\y) node[near start, below] {$\psi$};
        \draw[very thick, blue] (3*\x,-1.5*\y) -- (3*\x,-2*\y) node[midway, left] {\scriptsize $\sigma$};
        \draw[very thick, blue] (3*\x,-2*\y) -- (3*\x,-2.5*\y) node[midway, right] {\scriptsize $\sigma$};
    } \\[2em]
    &= - (-1)^\epsilon 
    \diagrambase
    {
        \def\x{15mm}
        \def\y{7.5mm}
        \draw[very thick, dotted] (-0.25*\x,0) -- (0*\x, 0);
        \draw[very thick] (0*\x,0) -- (1*\x,0) node[midway, above] {$\sigma$};
        \draw[very thick] (1*\x,0) -- (1*\x,1*\y);
        \draw[very thick] (1*\x,0) -- (2*\x,0) node[midway, above] {$h_{2r-1}$};
        \draw[very thick] (2*\x,0) -- (2*\x,1*\y);
        \draw[very thick] (2*\x,0) -- (3*\x,0) node[midway, above] {$\sigma$};
        \draw[very thick] (3*\x,0) -- (4*\x,0) node[midway, above] {$h_{2r+1}$};
        \draw[very thick] (4*\x,0) -- (4*\x,1*\y);
        \draw[very thick] (4*\x,0) -- (5*\x,0) node[midway, above] {$\sigma$};
        \draw[very thick, dotted] (5*\x,0) -- (5.25*\x,0);
        \draw[very thick, blue] (3*\x,0) -- (3*\x,-0.5*\y);
        \draw[very thick, brown] (3*\x,-0.5*\y) -- (3*\x,-1*\y) node[midway, left] {\scriptsize $\epsilon$};
        \draw[very thick, blue] (3*\x,-1*\y) -- (3*\x,-2*\y) node[midway, left] {\scriptsize $\sigma$};
        \draw[very thick, blue] (3*\x,-0.5*\y) -- (5*\x,-0.5*\y) node[near end, below] {$\sigma$};
        \draw[very thick, dotted, blue] (5*\x,-0.5*\y) -- (5.25*\x,-0.5*\y);
        \draw[very thick, blue] (0*\x,-1*\y) -- (3*\x,-1*\y) node[midway, below] {$\sigma$};
        \draw[very thick, dotted, blue] (-0.25*\x,-1*\y) -- (0*\x,-1*\y);
        \draw[very thick, purple, rounded corners=10pt] (3*\x,-2*\y) -- (4*\x,-2*\y) -- (4*\x, -0.5*\y) node[near start, below] {$\psi$};
        \draw[very thick, purple, rounded corners=10pt] (2*\x,-1*\y) -- (2*\x,-1.5*\y) -- (2.5*\x,-1.5*\y) node[midway, below] {$\psi$} -- (2.5*\x,-1*\y);
        \draw[very thick, blue] (3*\x,-2*\y) -- (3*\x,-2.5*\y) node[midway, right] {\scriptsize $\sigma$};
    } \\[2em]
    &= -(-1)^\epsilon
    \diagrambase
    {
        \def\x{15mm}
        \def\y{7.5mm}
        \draw[very thick, dotted] (-0.25*\x,0) -- (0*\x, 0);
        \draw[very thick] (0*\x,0) -- (1*\x,0) node[midway, above] {$\sigma$};
        \draw[very thick] (1*\x,0) -- (1*\x,1*\y);
        \draw[very thick] (1*\x,0) -- (2*\x,0) node[midway, above] {$h_{2r-1}$};
        \draw[very thick] (2*\x,0) -- (2*\x,1*\y);
        \draw[very thick] (2*\x,0) -- (3*\x,0) node[midway, above] {$\sigma$};
        \draw[very thick] (3*\x,0) -- (4*\x,0) node[midway, above] {$h_{2r+1}$};
        \draw[very thick] (4*\x,0) -- (4*\x,1*\y);
        \draw[very thick] (4*\x,0) -- (5*\x,0) node[midway, above] {$\sigma$};
        \draw[very thick, dotted] (5*\x,0) -- (5.25*\x,0);
        \draw[very thick, blue] (3*\x,0) -- (3*\x,-0.5*\y);
        \draw[very thick, brown] (3*\x,-0.5*\y) -- (3*\x,-1*\y) node[midway, left] {\scriptsize $1+\epsilon$};
        \draw[very thick, blue] (3*\x,-1*\y) -- (3*\x,-1.5*\y) node[near end, below] {\scriptsize $\sigma$};
        \draw[very thick, blue] (3*\x,-0.5*\y) -- (5*\x,-0.5*\y) node[near end, below] {$\sigma$};
        \draw[very thick, dotted, blue] (5*\x,-0.5*\y) -- (5.25*\x,-0.5*\y);
        \draw[very thick, blue] (0*\x,-1*\y) -- (3*\x,-1*\y) node[midway, below] {$\sigma$};
        \draw[very thick, dotted, blue] (-0.25*\x,-1*\y) -- (0*\x,-1*\y);
    } \\[2em]
    &= -(-1)^\epsilon \sigma^b_{\sigma,\mathsf{RH},1+\epsilon}|\phi\ket^b_\sigma\, ,
\end{align}
while in a mixed-handedness case, we see that
\begin{align}
    \sigma^b_{\sigma,\mathsf{LH},\epsilon}\psi^b_{\sigma,\mathsf{RH}}|\phi\ket^b_\sigma &= 
    \diagramcenter
    {
        \def\x{15mm}
        \def\y{7.5mm}
        \draw[very thick, dotted] (-0.25*\x,0) -- (0*\x, 0);
        \draw[very thick] (0*\x,0) -- (1*\x,0) node[midway, above] {$\sigma$};
        \draw[very thick] (1*\x,0) -- (1*\x,1*\y);
        \draw[very thick] (1*\x,0) -- (2*\x,0) node[midway, above] {$h_{2r-1}$};
        \draw[very thick] (2*\x,0) -- (2*\x,1*\y);
        \draw[very thick] (2*\x,0) -- (3*\x,0) node[midway, above] {$\sigma$};
        \draw[very thick] (3*\x,0) -- (4*\x,0) node[midway, above] {$h_{2r+1}$};
        \draw[very thick] (4*\x,0) -- (4*\x,1*\y);
        \draw[very thick] (4*\x,0) -- (5*\x,0) node[midway, above] {$\sigma$};
        \draw[very thick, dotted] (5*\x,0) -- (5.25*\x,0);
        \draw[very thick, blue] (3*\x,0) -- (3*\x,-0.5*\y) node[midway, right] {\scriptsize $\sigma$};
        \draw[very thick, blue] (3*\x,-0.5*\y) -- (3*\x,-1*\y) node[midway, left] {\scriptsize $\sigma$};
        \draw[very thick, blue] (3*\x,-1*\y) -- (3*\x,-1.5*\y) node[midway, right] {\scriptsize $\sigma$};
        \draw[very thick, purple] (3*\x,-0.5*\y) -- (5*\x,-0.5*\y) node[midway, below] {$\psi$};
        \draw[very thick, dotted, purple] (5*\x,-0.5*\y) -- (5.25*\x,-0.5*\y);
        \draw[very thick, purple] (0*\x,-1*\y) -- (3*\x,-1*\y) node[midway, above] {$\psi$};
        \draw[very thick, dotted, purple] (-0.25*\x,-1*\y) -- (0*\x,-1*\y);
        \draw[very thick, blue] (0*\x,-1.5*\y) -- (3*\x,-1.5*\y) node[midway, below] {$\sigma$};
        \draw[very thick, dotted, blue] (-0.25*\x,-1.5*\y) -- (0*\x,-1.5*\y);
        \draw[very thick, blue] (3*\x,-2*\y) -- (5*\x,-2*\y) node[midway, below] {$\sigma$};
        \draw[very thick, dotted, blue] (5*\x,-2*\y) -- (5.25*\x,-2*\y);
        \draw[very thick, brown] (3*\x,-1.5*\y) -- (3*\x,-2*\y) node[midway, left] {\scriptsize $\epsilon$};
        \draw[very thick, blue] (3*\x,-2*\y) -- (3*\x,-2.5*\y) node[midway, right] {\scriptsize $\sigma$};
    } \\[2em]
    &= \diagrambase
    {
        \def\x{15mm}
        \def\y{7.5mm}
        \draw[very thick, dotted] (-0.25*\x,0) -- (0*\x, 0);
        \draw[very thick] (0*\x,0) -- (1*\x,0) node[midway, above] {$\sigma$};
        \draw[very thick] (1*\x,0) -- (1*\x,1*\y);
        \draw[very thick] (1*\x,0) -- (2*\x,0) node[midway, above] {$h_{2r-1}$};
        \draw[very thick] (2*\x,0) -- (2*\x,1*\y);
        \draw[very thick] (2*\x,0) -- (3*\x,0) node[midway, above] {$\sigma$};
        \draw[very thick] (3*\x,0) -- (4*\x,0) node[midway, above] {$h_{2r+1}$};
        \draw[very thick] (4*\x,0) -- (4*\x,1*\y);
        \draw[very thick] (4*\x,0) -- (5*\x,0) node[midway, above] {$\sigma$};
        \draw[very thick, dotted] (5*\x,0) -- (5.25*\x,0);
        \draw[very thick, blue] (3*\x,0) -- (3*\x,-0.5*\y) node[midway, right] {\scriptsize $\sigma$};
        \draw[very thick, blue] (3*\x,-0.5*\y) -- (3*\x,-1*\y) node[midway, left] {\scriptsize $\sigma$};
        \draw[very thick, blue] (3*\x,-1*\y) -- (3*\x,-1.5*\y) node[midway, right] {\scriptsize $\sigma$};
        \draw[very thick, purple, rounded corners=10pt] (3*\x,-0.5*\y) -- (4*\x,-0.5*\y) -- (4*\x,-2*\y) node[midway, right] {$\psi$};
        \draw[very thick, purple, rounded corners=10pt] (2*\x,-1.5*\y) -- (2*\x,-1*\y) -- (3*\x,-1*\y) node[near start, above] {$\psi$};
        \draw[very thick, blue] (0*\x,-1.5*\y) -- (3*\x,-1.5*\y) node[midway, below] {$\sigma$};
        \draw[very thick, dotted, blue] (-0.25*\x,-1.5*\y) -- (0*\x,-1.5*\y);
        \draw[very thick, blue] (3*\x,-2*\y) -- (5*\x,-2*\y) node[midway, below] {$\sigma$};
        \draw[very thick, dotted, blue] (5*\x,-2*\y) -- (5.25*\x,-2*\y);
        \draw[very thick, brown] (3*\x,-1.5*\y) -- (3*\x,-2*\y) node[midway, left] {\scriptsize $\epsilon$};
        \draw[very thick, blue] (3*\x,-2*\y) -- (3*\x,-2.5*\y) node[midway, right] {\scriptsize $\sigma$};
    } \\[2em]
    &= (-1)^\epsilon \diagrambase
    {
        \def\x{15mm}
        \def\y{7.5mm}
        \draw[very thick, dotted] (-0.25*\x,0) -- (0*\x, 0);
        \draw[very thick] (0*\x,0) -- (1*\x,0) node[midway, above] {$\sigma$};
        \draw[very thick] (1*\x,0) -- (1*\x,1*\y);
        \draw[very thick] (1*\x,0) -- (2*\x,0) node[midway, above] {$h_{2r-1}$};
        \draw[very thick] (2*\x,0) -- (2*\x,1*\y);
        \draw[very thick] (2*\x,0) -- (3*\x,0) node[midway, above] {$\sigma$};
        \draw[very thick] (3*\x,0) -- (4*\x,0) node[midway, above] {$h_{2r+1}$};
        \draw[very thick] (4*\x,0) -- (4*\x,1*\y);
        \draw[very thick] (4*\x,0) -- (5*\x,0) node[midway, above] {$\sigma$};
        \draw[very thick, dotted] (5*\x,0) -- (5.25*\x,0);
        \draw[very thick, blue] (3*\x,0) -- (3*\x,-0.5*\y) node[midway, right] {\scriptsize $\sigma$};
        \draw[very thick, blue] (3*\x,-0.5*\y) -- (3*\x,-1*\y) node[midway, left] {\scriptsize $\sigma$};
        \draw[very thick, blue] (3*\x,-1*\y) -- (3*\x,-1.5*\y) node[midway, right] {\scriptsize $\sigma$};
        \draw[very thick, purple, rounded corners=10pt] (3*\x,-0.5*\y) -- (4*\x,-0.5*\y) -- (4*\x,-2*\y) node[midway, right] {$\psi$};
        \draw[very thick, purple, rounded corners=10pt] (2*\x,-1.5*\y) -- (2*\x,-1*\y) -- (2.5*\x,-1*\y) node[midway, above] {$\psi$} -- (2.5*\x,-1.5*\y);
        \draw[very thick, blue] (0*\x,-1.5*\y) -- (3*\x,-1.5*\y) node[midway, below] {$\sigma$};
        \draw[very thick, dotted, blue] (-0.25*\x,-1.5*\y) -- (0*\x,-1.5*\y);
        \draw[very thick, blue] (3*\x,-2*\y) -- (5*\x,-2*\y) node[midway, below] {$\sigma$};
        \draw[very thick, dotted, blue] (5*\x,-2*\y) -- (5.25*\x,-2*\y);
        \draw[very thick, brown] (3*\x,-1.5*\y) -- (3*\x,-2*\y) node[midway, left] {\scriptsize $\epsilon$};
        \draw[very thick, blue] (3*\x,-2*\y) -- (3*\x,-2.5*\y) node[midway, right] {\scriptsize $\sigma$};
    } \\[2em]
    &= (-1)^\epsilon \diagrambase
    {
        \def\x{15mm}
        \def\y{7.5mm}
        \draw[very thick, dotted] (-0.25*\x,0) -- (0*\x, 0);
        \draw[very thick] (0*\x,0) -- (1*\x,0) node[midway, above] {$\sigma$};
        \draw[very thick] (1*\x,0) -- (1*\x,1*\y);
        \draw[very thick] (1*\x,0) -- (2*\x,0) node[midway, above] {$h_{2r-1}$};
        \draw[very thick] (2*\x,0) -- (2*\x,1*\y);
        \draw[very thick] (2*\x,0) -- (3*\x,0) node[midway, above] {$\sigma$};
        \draw[very thick] (3*\x,0) -- (4*\x,0) node[midway, above] {$h_{2r+1}$};
        \draw[very thick] (4*\x,0) -- (4*\x,1*\y);
        \draw[very thick] (4*\x,0) -- (5*\x,0) node[midway, above] {$\sigma$};
        \draw[very thick, dotted] (5*\x,0) -- (5.25*\x,0);
        \draw[very thick, blue] (3*\x,0) -- (3*\x,-0.5*\y) node[midway, right] {\scriptsize $\sigma$};
        \draw[very thick, blue] (0*\x,-0.5*\y) -- (3*\x,-0.5*\y) node[midway, below] {$\sigma$};
        \draw[very thick, dotted, blue] (-0.25*\x,-0.5*\y) -- (0*\x,-0.5*\y);
        \draw[very thick, blue] (3*\x,-1*\y) -- (5*\x,-1*\y) node[midway, below] {$\sigma$};
        \draw[very thick, dotted, blue] (5*\x,-1*\y) -- (5.25*\x,-1*\y);
        \draw[very thick, brown] (3*\x,-0.5*\y) -- (3*\x,-1*\y) node[midway, left] {\scriptsize $1+\epsilon$};
        \draw[very thick, blue] (3*\x,-1*\y) -- (3*\x,-1.5*\y) node[midway, right] {\scriptsize $\sigma$};
    } \\[2em]
    &= (-1)^\epsilon \sigma^b_{\sigma, \mathsf{LH}, 1+\epsilon} |\phi\ket^b_\sigma \, .
\end{align}
These results match our earlier conclusion. 

\section{Demonstrating fusion rules in the tensor product Hilbert space $\mathcal{H}_{\sigma}$}

We now demonstrate the operator algebra in the $\mathcal{H}_\sigma$ tensor-product Hilbert space using the sequential-circuit forms of the $\psi^{b/d}_{\sigma,\mathsf{H}}$ and $\sigma^{b/d}_{\sigma,\mathsf{H},\epsilon}$ operators.

The relation 
\begin{equation}
    \psi^b_{\sigma,\mathsf{H}_2} \psi^b_{\sigma,\mathsf{H}_1} = 
    \begin{cases}
        -\mathbbm{1}_\sigma\, , & \mathsf{H}_1=\mathsf{H}_2 \\
        +\mathbbm{1}_\sigma\, , & \mathsf{H}_1\neq\mathsf{H}_2
    \end{cases}
\end{equation}

follows immediately from the definitions $\psi_{\sigma,\mathsf{RH}}^b = \eta_\sigma$ and $\psi_{\sigma,\mathsf{LH}}^b = -\eta_\sigma$.

To demonstrate the relation 
\begin{equation}
    \psi^d_{\sigma,\mathsf{H}_2} \sigma^b_{\sigma,\mathsf{H}_1,\epsilon} = \sigma^b_{\sigma,\mathsf{H}_1,\epsilon} \psi^b_{\sigma,\mathsf{H}_2} = 
    \begin{cases}
        -(-1)^\epsilon \sigma^b_{\sigma,\mathsf{H}_1,1+\epsilon}\, , & \mathsf{H}_1=\mathsf{H}_2 \\
        +(-1)^\epsilon \sigma^b_{\sigma,\mathsf{H}_1,1+\epsilon}\, , & \mathsf{H}_1\neq\mathsf{H}_2 \, ,
    \end{cases}
\end{equation}

first consider the case

\begin{equation}
    \begin{aligned}
        \psi^d_{\sigma,\mathsf{RH}} \sigma^b_{\sigma,\mathsf{RH},\epsilon} &= (-\eta_\sigma) (T_\rightarrow Z_{r-1}^\epsilon H_{r-1} CZ_{r-1, r-2}H_{r-2} CZ_{r-2, r-3}\cdots H_{r+1}CZ_{r+1, r}H_rZ_r^\epsilon) \\
        &= (-Z_r X_r X_{r-1} \cdots X_{r+2}X_{r+1})(T_\rightarrow Z_{r-1}^\epsilon H_{r-1} CZ_{r-1, r-2}H_{r-2} CZ_{r-2, r-3}\cdots H_{r+1}CZ_{r+1, r}H_rZ_r^\epsilon)\, .
    \end{aligned}
\end{equation}

Commuting the $X$ operators through to the right hand side yields

\begin{equation}\begin{aligned}
    \psi^d_{\sigma,\mathsf{RH}} \sigma^b_{\sigma,\mathsf{RH},\epsilon} &= -(-1)^\epsilon Z_r(T_\rightarrow Z_{r-1}^\epsilon H_{r-1} CZ_{r-1, r-2}H_{r-2} CZ_{r-2, r-3}\cdots H_{r+1}CZ_{r+1, r}H_r) \\
    &\qquad \times (Z_{r-1}Z_{r-1}Z_{r-2}Z_{r-2}\cdots Z_{r+1}Z_{r+1}Z_r)
    Z_r^\epsilon  \\
    &= -(-1)^\epsilon (T_\rightarrow Z_{r-1}^{1+\epsilon} H_{r-1} CZ_{r-1, r-2}H_{r-2} CZ_{r-2, r-3}\cdots H_{r+1}CZ_{r+1, r}H_r Z_r^{1+\epsilon})  \\
    &= -(-1)^\epsilon \sigma^b_{\sigma,\mathsf{RH},1+\epsilon}\, .
\end{aligned}\end{equation}

Note also that 

\begin{equation}\begin{aligned}
    \sigma^b_{\sigma,\mathsf{RH},\epsilon} \psi^b_{\sigma,\mathsf{RH}} &= (T_\rightarrow Z_{r-1}^\epsilon H_{r-1} CZ_{r-1, r-2}H_{r-2} CZ_{r-2, r-3}\cdots H_{r+1}CZ_{r+1, r}H_rZ_r^\epsilon)(\eta_\sigma) \\
    &= (T_\rightarrow Z_{r-1}^\epsilon H_{r-1} CZ_{r-1, r-2}H_{r-2} CZ_{r-2, r-3}\cdots H_{r+1}CZ_{r+1, r}H_rZ_r^\epsilon)(Z_r X_r X_{r-1}\cdots X_{r+1}) \\
    &= (-1)^\epsilon(X_{r+1}X_{r+2}\cdots X_r)(T_\rightarrow Z_{r-1}^\epsilon H_{r-1} CZ_{r-1, r-2}H_{r-2} CZ_{r-2, r-3}\cdots H_{r+1}CZ_{r+1, r}H_rZ_r^\epsilon)  \\
    &\qquad \times (X_r X_{r-1}\cdots X_{r+1})  \, .
\end{aligned}\end{equation}

Above we have used that on moving $Z_r$ in the second line from the right to the left, the string $X_{r+1}X_{r+2}\ldots X_r$ is obtained.
Now commute the last string of $X$ operators towards the front of the expression:

\begin{equation}\begin{aligned}
    \sigma^b_{\sigma,\mathsf{RH},\epsilon} \psi^b_{\sigma,\mathsf{RH}} &= (X_{r+1}X_{r+2}\cdots X_r)(Z_{r+1}Z_rZ_{r-1}Z_{r-1}Z_{r-2}\cdots Z_{r+2}Z_{r+1}) \\ 
    &\qquad \times (T_\rightarrow Z_{r-1}^\epsilon H_{r-1} CZ_{r-1, r-2}H_{r-2} CZ_{r-2, r-3}\cdots H_{r+1}CZ_{r+1, r}H_rZ_r^\epsilon) \\
    &= (X_{r+1}X_{r+2}\cdots X_r Z_r)(T_\rightarrow Z_{r-1}^\epsilon H_{r-1} CZ_{r-1, r-2}H_{r-2} CZ_{r-2, r-3}\cdots H_{r+1}CZ_{r+1, r}H_rZ_r^\epsilon) \\
    &= (-\eta_\sigma)(T_\rightarrow Z_{r-1}^\epsilon H_{r-1} CZ_{r-1, r-2}H_{r-2} CZ_{r-2, r-3}\cdots H_{r+1}CZ_{r+1, r}H_rZ_r^\epsilon) \\
    &= \psi^d_{\sigma,\mathsf{RH}}\sigma^b_{\sigma,\mathsf{RH},\epsilon}\, .
\end{aligned}\end{equation}

Thus 

\begin{equation}
    \psi^d_{\sigma,\mathsf{RH}}\sigma^b_{\sigma,\mathsf{RH},\epsilon} = \sigma^b_{\sigma,\mathsf{RH},\epsilon} \psi^b_{\sigma,\mathsf{RH}} = -(-1)^\epsilon \sigma^b_{\sigma,\mathsf{RH},1+\epsilon}\, .
\end{equation}

The other same-handedness case is very similar. Now consider a mixed-handedness example:

\begin{equation}\begin{aligned}
    \psi^d_{\sigma,\mathsf{RH}}\sigma^b_{\sigma,\mathsf{LH},\epsilon} &= (-\eta_\sigma) (Z_{r+1}^\epsilon CZ_{r,r+1}H_{r+1}CZ_{r+1,r+2}H_{r+2}CZ_{r+2,r+3}\cdots H_{r-1}CZ_{r-1,r}X_r^\epsilon)  \\
    &= (-Z_r X_{r-1} X_{r-2} \cdots X_{r+1} X_r)(Z_{r+1}^\epsilon CZ_{r,r+1}H_{r+1}CZ_{r+1,r+2}H_{r+2}\cdots H_{r-1}CZ_{r-1,r}X_r^\epsilon) \\
    &= [-Z_r X_{r-1} X_{r-2} \cdots X_{r+1}][Z_{r+1}^\epsilon CZ_{r,r+1}(Z_{r+1}X_r) H_{r+1}CZ_{r+1,r+2}H_{r+2}\cdots H_{r-1}CZ_{r-1,r}X_r^\epsilon]  \\
    &= -Z_r X_{r-1} X_{r-2} \cdots X_{r+1}\lp(Z_{r+1}^{1+\epsilon} CZ_{r,r+1} H_{r+1}CZ_{r+1,r+2}H_{r+2}\cdots H_{r-1}CZ_{r-1,r}X_r^{1+\epsilon}\rp)Z_{r-1}  \\
    &= -Z_r X_{r-1} X_{r-2}\cdots X_{r+2}\lp(Z_{r+1}^{1+\epsilon} CZ_{r,r+1} H_{r+1}CZ_{r+1,r+2}H_{r+2}\cdots H_{r-1}CZ_{r-1,r}X_r^{1+\epsilon}\rp)  \\
    &\qquad \times Z_{r-1}Z_r Z_{r+1}  \\
    &= -Z_r \lp(Z_{r+1}^{1+\epsilon} CZ_{r,r+1} H_{r+1}CZ_{r+1,r+2}H_{r+2}\cdots H_{r-1}CZ_{r-1,r}X_r^{1+\epsilon}\rp)  \\
    &\qquad \times Z_{r-1}Z_rZ_{r+1}Z_{r+1}Z_{r+2}Z_{r+2}\cdots Z_{r-1}Z_{r-2}Z_{r-1}  \\
    &= -(-1)^{1+\epsilon}\lp(Z_{r+1}^{1+\epsilon} CZ_{r,r+1} H_{r+1}CZ_{r+1,r+2}H_{r+2}\cdots H_{r-1}CZ_{r-1,r}X_r^{1+\epsilon}\rp)  \\
    &= (-1)^\epsilon \lp(Z_{r+1}^{1+\epsilon} CZ_{r,r+1} H_{r+1}CZ_{r+1,r+2}H_{r+2}\cdots H_{r-1}CZ_{r-1,r}X_r^{1+\epsilon}\rp)  \\
    &= (-1)^\epsilon\sigma^b_{\sigma,\mathsf{LH},1+\epsilon}\, ,
\end{aligned}\end{equation}

while 

\begin{equation}\begin{aligned}
    \sigma^b_{\sigma,\mathsf{LH},\epsilon} \psi^b_{\sigma,\mathsf{RH}} &= (Z_{r+1}^\epsilon CZ_{r,r+1}H_{r+1}CZ_{r+1,r+2}H_{r+2}CZ_{r+2,r+3}\cdots H_{r-1}CZ_{r-1,r}X_r^\epsilon)(\eta_\sigma)  \\
    &= (Z_{r+1}^\epsilon CZ_{r,r+1}H_{r+1}CZ_{r+1,r+2}H_{r+2}CZ_{r+2,r+3}\cdots H_{r-1}CZ_{r-1,r}X_r^\epsilon)(Z_r X_r X_{r+1}\cdots X_{r-2}X_{r-1})   \\
    &= (-1)^\epsilon Z_r(Z_{r+1}^\epsilon CZ_{r,r+1}H_{r+1}CZ_{r+1,r+2}H_{r+2}CZ_{r+2,r+3}\cdots H_{r-1}CZ_{r-1,r}X_r^\epsilon)(X_r X_{r+1}\cdots X_{r-1})  \\
    &= (-1)^\epsilon Z_r Z_{r+1}^\epsilon CZ_{r,r+1}(X_r X_{r-1} \cdots X_{r+1})(H_{r+1}CZ_{r+1,r+2}H_{r+2}CZ_{r+2,r+3}\cdots H_{r-1}CZ_{r-1,r}X_r^\epsilon)  \\
    &\qquad \times (X_{r+1}X_{r+2}\cdots X_{r-1})  \\
    &= Z_r (Z_{r+1}X_r)X_{r-1}X_{r-2}\cdots X_{r+2}(X_{r+1}Z_r) (Z_{r+1}^\epsilon CZ_{r,r+1}H_{r+1}CZ_{r+1,r+2}\cdots H_{r-1}CZ_{r-1,r}X_r^\epsilon)  \\
    &\qquad \times (X_{r+1}X_{r+2}\cdots X_{r-1})  \\
    &= Z_r Z_{r+1}(X_r X_{r-1}\cdots X_{r+1})Z_rZ_{r+1}Z_{r+2}Z_{r+2}Z_{r+3}Z_{r+3}\cdots Z_{r-1}Z_{r-1}Z_r  \\
    &\qquad \times (Z_{r+1}^\epsilon CZ_{r,r+1}H_{r+1}CZ_{r+1,r+2}H_{r+2}CZ_{r+2,r+3}\cdots H_{r-1}CZ_{r-1,r}X_r^\epsilon)  \\
    &= -Z_r X_r X_{r-1} \cdots X_{r+1} (Z_{r+1}^\epsilon CZ_{r,r+1}H_{r+1}CZ_{r+1,r+2}H_{r+2}CZ_{r+2,r+3}\cdots H_{r-1}CZ_{r-1,r}X_r^\epsilon)  \\
    &= -\eta_\sigma \sigma^b_{\sigma,\mathsf{LH},\epsilon} = \psi^d_{\sigma,\mathsf{RH}} \sigma^b_{\sigma,\mathsf{LH},\epsilon} \, .
\end{aligned}\end{equation}

Thus $\psi^d_{\sigma,\mathsf{RH}} \sigma^b_{\sigma,\mathsf{LH},\epsilon} = \sigma^b_{\sigma,\mathsf{LH},\epsilon} \psi^b_{\sigma,\mathsf{RH}} = (-1)^\epsilon\sigma^b_{\sigma,\mathsf{LH},1+\epsilon}$. Similar arguments extend to the other mixed-handedness case. Thus

\begin{equation}
    \psi^d_{\sigma,\mathsf{H}_2} \sigma^b_{\sigma,\mathsf{H}_1,\epsilon} = \sigma^b_{\sigma,\mathsf{H}_1,\epsilon} \psi^b_{\sigma,\mathsf{H}_2} = 
    \begin{cases}
        -(-1)^\epsilon \sigma^b_{\sigma,\mathsf{H}_1,1+\epsilon}\, , & \text{same handedness} \\
        +(-1)^\epsilon \sigma^b_{\sigma,\mathsf{H}_1,1+\epsilon}\, , & \text{mixed handedness} \, ,
    \end{cases}
\end{equation}

as desired.

We now demonstrate the same-handedness relation

\begin{equation}
    \sigma^d_{\sigma,\mathsf{H},\epsilon_2} \sigma^b_{\sigma,\mathsf{H},\epsilon_1} = \frac{1}{\sqrt{2}}(-1)^{\epsilon_1 \epsilon_2}\lp[\mathbbm{1} + (-1)^{\epsilon_1 + \epsilon_2} \psi^b_{\sigma,\mathsf{H}}\rp] \, .
\end{equation}

Consider the representative case 

\begin{equation}\begin{aligned}
    \sigma^d_{\sigma,\mathsf{RH},\epsilon_2} \sigma^b_{\sigma,\mathsf{RH},\epsilon_1} &= \big[Z_{r-1}^{\epsilon_2}(CZ_{r,r-1})(H_{r-1}CZ_{r-1,r-2})\cdots(H_{r+2}CZ_{r+2,r+1})(H_{r+1}CZ_{r+1,r})X_r^{\epsilon_2}\big]  \\
    &\qquad \times \big[T_\rightarrow Z_{r-1}^{\epsilon_1} (H_{r-1} CZ_{r-1, r-2})(H_{r-2} CZ_{r-2, r-3})\cdots(H_{r+1}CZ_{r+1, r})(H_r)Z_r^{\epsilon_1} \big] \, .
\end{aligned}\end{equation}

Commuting $X_r^{\epsilon_2}$ to the front of the expression yields

\begin{equation}\begin{aligned}
    \sigma^d_{\sigma,\mathsf{RH},\epsilon_2} \sigma^b_{\sigma,\mathsf{RH},\epsilon_1} &= \big[Z_{r-1}^{\epsilon_2}(CZ_{r,r-1})(X_rX_{r+1}\cdots X_L X_1\cdots X_{r-1})^{\epsilon_2}(H_{r-1}CZ_{r-1,r-2})\cdots (H_{r+1}CZ_{r+1,r})\big]  \\
    &\qquad \times \big[T_\rightarrow Z_{r-1}^{\epsilon_1} (H_{r-1} CZ_{r-1, r-2})(H_{r-2} CZ_{r-2, r-3})\cdots(H_{r+1}CZ_{r+1, r})(H_r)Z_r^{\epsilon_1} \big] \\
    &= \big[(-\eta_\sigma)^{\epsilon_2}(CZ_{r,r-1})(H_{r-1}CZ_{r-1,r-2})\cdots (H_{r+2}CZ_{r+2,r+1})(H_{r+1}CZ_{r+1,r})\big] \\
    &\qquad \times \big[T_\rightarrow Z_{r-1}^{\epsilon_1} (H_{r-1} CZ_{r-1, r-2})(H_{r-2} CZ_{r-2, r-3})\cdots(H_{r+1}CZ_{r+1, r})(H_r)Z_r^{\epsilon_1} \big] \, ,
\end{aligned}\end{equation}

while commuting $Z_{r-1}^{\epsilon_1}$ to the back of the expression similarly yields

\begin{equation}\begin{aligned}
    \sigma^d_{\sigma,\mathsf{RH},\epsilon_2} \sigma^b_{\sigma,\mathsf{RH},\epsilon_1} &= \big[(-\eta_\sigma)^{\epsilon_2}(CZ_{r,r-1})(H_{r-1}CZ_{r-1,r-2})\cdots (H_{r+2}CZ_{r+2,r+1})(H_{r+1}CZ_{r+1,r})\big]  \\
    &\qquad \times \big[T_\rightarrow (H_{r-1} CZ_{r-1, r-2})(H_{r-2} CZ_{r-2, r-3})\cdots(H_{r+1}CZ_{r+1, r})(H_r)(-\eta_\sigma)^{\epsilon_1}\big] \\
    &= \big[(-\eta_\sigma)^{\epsilon_2}(CZ_{r,r-1})(H_{r-1}CZ_{r-1,r-2})\cdots (H_{r+2}CZ_{r+2,r+1})(H_{r+1}CZ_{r+1,r})\big]  \\
    & \quad \times \big[(H_{r} CZ_{r, r-1})\cdots(H_{r+2}CZ_{r+2, r+1})(H_{r+1})T_\rightarrow(-\eta_\sigma)^{\epsilon_1} \big] \, .
\end{aligned}\end{equation}

Using the identities $H_j CZ_{i,j} H_j = CX_{i,j}$ and $CX_{i,j} CZ_{j,k} = CZ_{j,k} CZ_{i,k} CX_{i,j}$ to commute operators from the second factor to the left, we rewrite this as 

\begin{equation}\begin{aligned}
    \sigma^d_{\sigma,\mathsf{RH},\epsilon_2} \sigma^b_{\sigma,\mathsf{RH},\epsilon_1} &= (-\eta_\sigma)^{\epsilon_2}(CZ_{r,r-1} H_r H_{r-1}CZ_{r,r-1})\cdots (CZ_{r+2,r+1}H_{r+2}H_{r+1}CZ_{r+2,r+1})  \\*
    & \qquad \times Z_{r+1}CX_{r+1,r+2}CX_{r+1,r+3}CX_{r+1,r+4}\cdots CX_{r+1,r-1}CX_{r+1,r}(H_{r+1})T_\rightarrow(-\eta_\sigma)^{\epsilon_1}  \\
    &= (-\eta_\sigma)^{\epsilon_2}H_r (CX_{r-1,r} CX_{r,r-1})(CX_{r-2,r-1}CX_{r-1,r-2})\cdots(CX_{r+1,r+2}CX_{r+2,r+1})H_{r+1}  \\
    &\qquad \times Z_{r+1}CX_{r+1,r+2}CX_{r+1,r+3}\cdots CX_{r+1,r}H_{r+1}T_\rightarrow (-\eta)^{\epsilon_1} .
\end{aligned}\end{equation}

Now use the identity $CX_{i,j} CX_{j,i} = CX_{j,i} S_{i,j}$ to rewrite these parenthetical factors in terms of swap gates $S_{i,j}$, where 

\begin{equation}
    S_{ij} = \frac{1}{2}(1 + X_i X_j + Y_i Y_j + Z_i Z_j),
\end{equation}

and $S_{i,j}|i,j\ket = |j,i\ket$:

\begin{equation}\begin{aligned}
    \sigma^d_{\sigma,\mathsf{RH},\epsilon_2} \sigma^b_{\sigma,\mathsf{RH},\epsilon_1} &=(-\eta_\sigma)^{\epsilon_2}H_r (CX_{r,r-1}S_{r,r-1})(CX_{r-1,r-2}S_{r-1,r-2})\cdots(CX_{r+2,r+1}S_{r+2,r+1})H_{r+1} \\
    &\qquad \times Z_{r+1}CX_{r+1,r+2}CX_{r+1,r+3}\cdots CX_{r+1,r}H_{r+1}T_\rightarrow (-\eta_\sigma)^{\epsilon_1}  \\
    &=(-\eta_\sigma)^{\epsilon_2}H_r(S_{r,r-1}S_{r-1,r-2}\cdots S_{r+2,r+1})(CX_{r+1,r}CX_{r+1,r-1}\cdots CX_{r+1,r+3}CX_{r+1,r+2}) 
     \\
    &\qquad \times H_{r+1}Z_{r+1}(CX_{r+1,r+2}CX_{r+1,r+3}\cdots CX_{r+1,r}) H_{r+1}T_\rightarrow (-\eta_\sigma)^{\epsilon_1}  \\
    &=(-\eta_\sigma)^{\epsilon_2}H_r(CX_{r,r-1}CX_{r,r-2}\cdots CX_{r,r+1})H_{r} Z_{r}(CX_{r,r+1}CX_{r,r+2}\cdots CX_{r,r-1}) H_{r} (-\eta_\sigma)^{\epsilon_1}\, ,
\end{aligned}\end{equation}

where in the last line we made use of the fact that $S_{r,r-1}S_{r-1,r-2}\cdots S_{r+3,r+2}S_{r+2,r+1} = T_\leftarrow$. Next, use the fact that 

\begin{equation}
    CX_{r,r+1} CX_{r,r+2} \cdots CX_{r,r-1} = \biggl(\frac{1+Z_r}{2}\biggr)+\left(\frac{1-Z_r}{2}\right)X_{r+1}X_{r+2}X_{r+3}\cdots X_{r-1},
\end{equation}

to rewrite our expression as 

\begin{equation}\begin{aligned}
    \sigma^d_{\sigma,\mathsf{RH},\epsilon_2} \sigma^b_{\sigma,\mathsf{RH},\epsilon_1} &=(-\eta_\sigma)^{\epsilon_2}\biggr[\biggl(\frac{1+X_r}{2}\biggr)+\left(\frac{1-X_r}{2}\right)X_{r+1}X_{r+2}X_{r+3}\cdots X_{r-1}\biggr]  \\
    &\qquad \times \biggr[\biggl(\frac{1+Z_r}{2}\biggr)+\left(\frac{1-Z_r}{2}\right)X_{r+1}X_{r+2}X_{r+3}\cdots X_{r-1}\biggr]Z_r H_r(-\eta_\sigma)^{\epsilon_1}  \\
    &= \frac{1}{2}(-\eta_\sigma)^{\epsilon_2}(Z_r+X_r + X_{r+1} X_{r+2}\cdots X_{r-1}Z_r - X_r X_{r+1}\cdots X_{r-1})H_r(-\eta_\sigma)^{\epsilon_1}  \\
    &= \frac{1}{\sqrt{2}}(-\eta_\sigma)^{\epsilon_2}(1+\eta_\sigma)(-\eta_\sigma)^{\epsilon_1}  \\
    &= \frac{1}{\sqrt{2}}(-\eta_\sigma)^{\epsilon_1+\epsilon_2}(1+\eta_\sigma) \, .
\end{aligned}\end{equation}

Recalling that $\psi^b_{\sigma,\mathsf{RH}}=\eta_\sigma$ and considering the four possible combinations for $\epsilon_1$ and $\epsilon_2$ allow us to rewrite the final line as 

\begin{equation}
    \sigma^d_{\sigma,\mathsf{RH},\epsilon_2} \sigma^b_{\sigma,\mathsf{RH},\epsilon_1} = \frac{1}{\sqrt{2}}(-1)^{\epsilon_1 \epsilon_2}[\mathbbm{1} + (-1)^{\epsilon_1+\epsilon_2}\psi^b_{\sigma, \mathsf{RH}}]\, .
\end{equation}

Now consider the other same-handedness case,

\begin{equation}\begin{aligned}
    \sigma^d_{\sigma,\mathsf{LH},\epsilon_2} \sigma^b_{\sigma,\mathsf{LH},\epsilon_1} &= \lp[T_\leftarrow Z_{r+1}^{\epsilon_2} (H_{r+1}CZ_{r+1,r+2})(H_{r+2}CZ_{r+2,r+3})\cdots(H_{r-1}CZ_{r-1,r})(H_r)Z_r^{\epsilon_2}\rp]  \\
    &\qquad \times \lp[ Z_{r+1}^{\epsilon_1}(CZ_{r,r+1})(H_{r+1}CZ_{r+1,r+2})(H_{r+2}CZ_{r+2,r+3})\cdots(H_{r-1}CZ_{r-1,r})X_r^{\epsilon_1} \rp] \, .
\end{aligned}\end{equation}

Begin by moving the factors of $Z_r^{\epsilon_2}$ and $Z_{r+1}^{\epsilon_1}$ near the middle out to the beginning and end, respectively:

\begin{equation}\begin{aligned}
    \sigma^d_{\sigma,\mathsf{LH},\epsilon_2} \sigma^b_{\sigma,\mathsf{LH},\epsilon_1} &= (\eta_\sigma)^{\epsilon_2}\lp(T_\leftarrow H_{r+1}CZ_{r+1,r+2}H_{r+2}CZ_{r+2,r+3}\cdots H_{r-1}CZ_{r-1,r}H_r\rp)  \\
    &\qquad \times \lp(CZ_{r,r+1}H_{r+1}CZ_{r+1,r+2}H_{r+2}CZ_{r+2,r+3}\cdots H_{r-1}CZ_{r-1,r} \rp)(\eta_\sigma)^{\epsilon_1} \, .
\end{aligned}\end{equation}

Now use the same identities as before, this time interweaving terms from the first factor into the second factor: 

\begin{equation}\begin{aligned}
    \sigma^d_{\sigma,\mathsf{LH},\epsilon_2} \sigma^b_{\sigma,\mathsf{LH},\epsilon_1} &= \eta_\sigma^{\epsilon_2}T_\leftarrow H_{r+1} (CX_{r+1,r}CX_{r+1,r-1}\cdots CX_{r+1,r+2})Z_{r+1}(CZ_{r+1,r+2}H_{r+1}H_{r+2}CZ_{r+1,r+2})  \\
    &\qquad \times (CZ_{r+2,r+3}H_{r+2}H_{r+3}CZ_{r+2,r+3})\cdots (CZ_{r-1,r}H_{r-1}H_{r}CZ_{r-1,r})\eta_\sigma^{\epsilon_1}  \\
    &= \eta_\sigma^{\epsilon_2}T_\leftarrow H_{r+1} (CX_{r+1,r}CX_{r+1,r-1}\cdots CX_{r+1,r+2})Z_{r+1}H_{r+1}(CX_{r+2,r+1}CX_{r+1,r+2})  \\
    &\qquad \times (CX_{r+3,r+2}CX_{r+2,r+3})\cdots (CX_{r,r-1}CX_{r-1,r})H_r\eta_\sigma^{\epsilon_1}  \\
    &= \eta_\sigma^{\epsilon_2}T_\leftarrow H_{r+1} (CX_{r+1,r}CX_{r+1,r-1}\cdots CX_{r+1,r+2})Z_{r+1}H_{r+1}(CX_{r+1,r+2}S_{r+1,r+2})  \\
    &\qquad \times (CX_{r+2,r+3}S_{r+2,r+3})\cdots (CX_{r-1,r}S_{r-1,r})H_r\eta_\sigma^{\epsilon_1}  \\
    &= \eta_\sigma^{\epsilon_2} T_\leftarrow H_{r+1} (CX_{r+1,r}CX_{r+1,r-1}\cdots CX_{r+1,r+3}CX_{r+1,r+2})Z_{r+1}H_{r+1}  \\
    &\qquad \times (CX_{r+1,r+2}CX_{r+1,r+3} \cdots CX_{r+1,r})(S_{r+1,r+2}S_{r+2,r+3}\cdots S_{r-1,r})H_r\eta_\sigma^{\epsilon_1} \\
    &= \eta_\sigma^{\epsilon_2} H_{r} (CX_{r,r-1}CX_{r,r-2}\cdots CX_{r,r+2}CX_{r,r+1})Z_{r}H_{r}(CX_{r,r+1}CX_{r,r+2} \cdots CX_{r,r-1})H_r\eta_\sigma^{\epsilon_1} \, ,
\end{aligned}\end{equation}

where in the last line we have used the fact that $S_{r+1,r+2}S_{r+2,r+3}\cdots S_{r-1,r}=T_\rightarrow$. This differs from the previous case by the sign of each $\eta_\sigma$ factor and the order of $Z_r H_r$ in the middle of the expression. Thus

\begin{equation}\begin{aligned}
    \sigma^d_{\sigma,\mathsf{LH},\epsilon_2} \sigma^b_{\sigma,\mathsf{LH},\epsilon_1} &= \eta_\sigma^{\epsilon_2}H_r Z_r\biggr[\biggl(\frac{1+Z_r}{2}\biggr)+\left(\frac{1-Z_r}{2}\right)X_{r+1}X_{r+2}X_{r+3}\cdots X_{r-1}\biggr]  \\
    &\qquad \times \biggr[\biggl(\frac{1+X_r}{2}\biggr)+\left(\frac{1-X_r}{2}\right)X_{r+1}X_{r+2}X_{r+3}\cdots X_{r-1}\biggr]\eta_\sigma^{\epsilon_1}  \\
    &= \frac{1}{\sqrt{2}}\eta_\sigma^{\epsilon_2}(1-\eta_\sigma)\eta_\sigma^{\epsilon_1} = \frac{1}{\sqrt{2}}\eta_\sigma^{\epsilon_1+\epsilon_2}(1-\eta_\sigma) \, .
\end{aligned}\end{equation}

Recalling that in this case $\psi^b_{\sigma,\mathsf{LH}}=-\eta_\sigma$, we see that this also can be expressed as

\begin{equation}
    \sigma^d_{\sigma,\mathsf{LH},\epsilon_2} \sigma^b_{\sigma,\mathsf{LH},\epsilon_1} = \frac{1}{\sqrt{2}}(-1)^{\epsilon_1 \epsilon_2}[\mathbbm{1} + (-1)^{\epsilon_1+\epsilon_2}\psi^b_{\sigma, \mathsf{LH}}]\, .
\end{equation}

We now verify the mixed-handedness formula
\begin{equation}
    \sigma^d_{\sigma,\mathsf{H}_2,\epsilon_2} \sigma^b_{\sigma,\mathsf{H}_1,\epsilon_1} =(\psi^b_{\sigma,\mathsf{H}_2})^{\epsilon_1 - \epsilon_1 \epsilon_2} + (\psi^b_{\sigma,\mathsf{H}_1})^{\epsilon_2 - \epsilon_1 \epsilon_2} - \mathbbm{1}_\sigma\, .
\end{equation}

We see that

\begin{equation}\begin{aligned}   \sigma^d_{\sigma,\mathsf{LH},\epsilon_2}\sigma^b_{\sigma,\mathsf{RH},\epsilon_1} &= T_\leftarrow Z_{r+1}^{\epsilon_2} (H_{r+1}CZ_{r+1,r+2})(H_{r+2}CZ_{r+2,r+3})\cdots(H_{r-1}CZ_{r-1,r})(H_r)Z_r^{\epsilon_2}  \\
    &\qquad \times T_\rightarrow Z_{r-1}^{\epsilon_1} (H_{r-1} CZ_{r-1, r-2})(H_{r-2} CZ_{r-2, r-3})\cdots(H_{r+1}CZ_{r+1, r})(H_r)Z_r^{\epsilon_1}  \\
    &= Z_{r}^{\epsilon_2} (H_{r}CZ_{r,r+1})(H_{r+1}CZ_{r+1,r+2})\cdots(H_{r-2}CZ_{r-2,r-1})(H_{r-1})Z_{r-1}^{\epsilon_2}  \\
    &\qquad \times Z_{r-1}^{\epsilon_1} (H_{r-1} CZ_{r-1, r-2})(H_{r-2} CZ_{r-2, r-3})\cdots(H_{r+1}CZ_{r+1, r})(H_r)Z_r^{\epsilon_1} \\
    &=  Z_{r}^{\epsilon_2}(X_r X_{r-1} \cdots X_1 X_L\cdots X_{r+2} X_{r+1})^{\epsilon_2}(X_r X_{r-1} \cdots X_1 X_L \cdots X_{r+2} X_{r+1})^{\epsilon_1}Z_{r}^{\epsilon_1}, \\ \sigma^d_{\sigma,\mathsf{LH},\epsilon_2}\sigma^b_{\sigma,\mathsf{RH},\epsilon_1}&= (-\eta_\sigma)^{\epsilon_1}\eta_\sigma^{\epsilon_2},
\end{aligned}\end{equation}

which, expressed in terms of $\psi^b_{\sigma,\mathsf{H}}$ operators, is
\begin{equation}  \sigma^d_{\sigma,\mathsf{LH},\epsilon_2}\sigma^b_{\sigma,\mathsf{RH},\epsilon_1} = (\psi^b_{\sigma,\mathsf{LH}})^{\epsilon_1} (\psi^b_{\sigma,\mathsf{RH}})^{\epsilon_2} \, .
\end{equation}

The other mixed-handedness case is similar:

\begin{equation}\begin{aligned}                 \sigma^d_{\sigma,\mathsf{RH},\epsilon_2}\sigma^b_{\sigma,\mathsf{LH},\epsilon_1} &= \big[Z_{r-1}^{\epsilon_2}(CZ_{r,r-1})(H_{r-1}CZ_{r-1,r-2})\cdots(H_{r+2}CZ_{r+2,r+1})(H_{r+1}CZ_{r+1,r})X_r^{\epsilon_2}\big]  \\ 
    &\qquad \times \big[Z_{r+1}^{\epsilon_1}(CZ_{r,r+1})(H_{r+1}CZ_{r+1,r+2})(H_{r+2}CZ_{r+2,r+3})\cdots(H_{r-1}CZ_{r-1,r})X_r^{\epsilon_1}\big]  \\
    &= \big[Z_{r-1}^{\epsilon_2}(CZ_{r,r-1})(X_{r-1}X_{r-2}\cdots X_1 X_L \cdots X_{r+1} X_r)^{\epsilon_2}  \\
    &\qquad \times (H_{r-1}CZ_{r-1,r-2})\cdots(H_{r+2}CZ_{r+2,r+1})(H_{r+1}CZ_{r+1,r})\big]  \\
    &\qquad \times \big[Z_{r+1}^{\epsilon_1}(CZ_{r,r+1})(H_{r+1}CZ_{r+1,r+2})(H_{r+2}CZ_{r+2,r+3})\cdots(H_{r-1}CZ_{r-1,r})X_r^{\epsilon_1}\big]  \\
    &= Z_{r-1}^{\epsilon_2}(CZ_{r,r-1})(X_{r-1}X_{r-2}\cdots X_1 X_L \cdots X_{r+1} X_r)^{\epsilon_2}(CZ_{r-1,r})  \\
    &\qquad \times (X_{r+1} X_{r+2} \cdots X_L X_1 \cdots X_{r-1} Z_r)^{\epsilon_1}X_r^{\epsilon_1}  \\
    &= Z_{r-1}^{\epsilon_2}[(Z_r X_{r-1})X_{r-2}\cdots X_1 X_L \cdots X_{r+1}(X_rZ_{r-1})]^{\epsilon_2} \\
    &\qquad \times (X_{r+1} X_{r+2} \cdots X_L X_1 \cdots X_{r-1} Z_r)^{\epsilon_1}X_r^{\epsilon_1}, \\
    \sigma^d_{\sigma,\mathsf{RH},\epsilon_2}\sigma^b_{\sigma,\mathsf{LH},\epsilon_1} &= \eta_\sigma^{\epsilon_1}(-\eta_\sigma)^{\epsilon_2}\, .
\end{aligned}\end{equation}

Expressing this in terms of $\psi^b_{\sigma,\mathsf{H}}$ operators gives 

\begin{equation}
    \sigma^d_{\sigma,\mathsf{RH},\epsilon_2}\sigma^b_{\sigma,\mathsf{LH},\epsilon_1} = (\psi^b_{\sigma,\mathsf{RH}})^{\epsilon_1} (\psi^b_{\sigma,LH})^{\epsilon_2} \, ,
\end{equation}

and collecting both cases into one expression yields the earlier result:

\begin{equation}
    \sigma^d_{\sigma,\mathsf{H}_2,\epsilon_2}\sigma^b_{\sigma,\mathsf{H}_1,\epsilon_1} = (\psi^b_{\sigma,\mathsf{H}_2})^{\epsilon_1 - \epsilon_1 \epsilon_2} + (\psi^b_{\sigma,\mathsf{H}_1})^{\epsilon_2 - \epsilon_1 \epsilon_2} - \mathbbm{1}_\sigma \nonumber  \, .
\end{equation}
This concludes the verification of the operator algebra in the $\mathcal{H}_\sigma$ Hilbert space. 

\vspace{5mm}
\twocolumngrid

\section{$\mathcal{H}_\sigma$ operator algebra on the cylinder}
Periodic boundary conditions allow us to express the operator algebra relations described in \ref{sm:summary} as drawings wrapped around a cylinder. In this section, we illustrate all possible two-operator combinations of $\psi$ and $\sigma$ operators in the $\mathcal{H}_\sigma$ Hilbert space. 

The interpretation of the drawings is as follows. Time increases in the downward direction, so the rightmost operator in an operator product corresponds to the uppermost junction in the corresponding cylinder diagram. Straight lines correspond to $\sigma$-type simple objects and wavy lines to $\psi$-type simple objects. $1$-type simple objects are not drawn. Solid black lines exist on the front of the cylinder, while gray dashed lines wrap around the back. 

In some cases, the full operator equation is expressed as an equation of cylinder diagrams. Occasionally, intermediate steps in an equality that are made especially apparent by their representation on a cylinder are included. In other cases, only the initial operator product is drawn. 

\subsection{$\psi\text{-}\psi$ algebra}
With each $\psi$ operator having two handedness options, there are four possible $\psi\text{-}\psi$ products:

\subsubsection{same-handedness}
\begin{longtable}{c|c}
    \textsc{operator relation} & \textsc{cylinder diagram(s)} \\
\hline
\end{longtable}


\subsubsection{mixed-handedness}
\begin{longtable}{c|c}
    \textsc{operator relation} & \textsc{cylinder diagram(s)} \\
\hline
\end{longtable}


\subsection{$\psi\text{-}\sigma$ algebra}
Two handedness options and two $\epsilon$ options mean there are four distinct $\sigma^b$ operators, and thus eight possible $\psi\text{-}\sigma$ products:
\subsubsection{same-handedness}
\begin{longtable}{c|c}
    \textsc{operator relation} & \textsc{cylinder diagram(s)} \\
\hline
\end{longtable}

\newpage

\subsubsection{mixed-handedness}
Each mixed-handedness case differs from the corresponding same-handedness case by a factor of $-1$. 

\begin{longtable}{c|c}
    \textsc{operator relation} & \textsc{cylinder diagram(s)} \\
\hline
\end{longtable} 

\subsection{$\sigma\text{-} \sigma$ algebra}
Four different $\sigma$ operators yield 16 possible $\sigma\text{-}\sigma$ products:

\newpage

\subsubsection{same-handedness}
%


\subsubsection{mixed-handedness}

%

\end{document}